\ifdefined\pdfoutput\pdfoutput=1\fi
\documentclass[10pt]{article}
\usepackage{arxiv}
\usepackage{tikz}
\usepackage{amsmath,amssymb}
\usepackage{booktabs}
\usepackage{pdfrender}
\usepackage{tabularx}
\usepackage{array}
\usepackage{multirow}
\usepackage{enumitem}
\usepackage{graphicx}
\usepackage{caption}
\usepackage{subcaption}
\usepackage{listings}
\usepackage{tcolorbox}
\tcbuselibrary{skins}
\usepackage{iftex}
\usepackage{xurl}  % URLs in the references break cleanly across lines
\setlist{nosep}
\setlist[itemize,enumerate]{leftmargin=*}
\newcommand{\system}{Seele}

\IfFileExists{macros.tex}{% Packages and macros for the Seele paper
\usepackage{xspace}
\usepackage{microtype}

\emergencystretch=1.5em

\setlength{\textfloatsep}{10pt plus 2pt minus 2pt}
\setlength{\floatsep}{8pt plus 2pt minus 2pt}
\setlength{\dbltextfloatsep}{10pt plus 2pt minus 2pt}
\setlength{\dblfloatsep}{8pt plus 2pt minus 2pt}
\captionsetup{aboveskip=5pt, belowskip=0pt, font=small, labelfont=bf}

\usetikzlibrary{arrows.meta, positioning, shapes.geometric, calc, fit, backgrounds, decorations.pathreplacing, patterns}

\definecolor{hyink}{HTML}{1F2430}
\definecolor{hyrose}{HTML}{C2477B}
\definecolor{hypink}{HTML}{F4A9C4}
\definecolor{hyblush}{HTML}{FCE6EE}
\definecolor{hyteal}{HTML}{1F7F92}
\definecolor{hysky}{HTML}{8FD3E8}
\definecolor{hymist}{HTML}{E1F3F8}
\definecolor{hygold}{HTML}{E0AE4A}
\definecolor{hycream}{HTML}{FBF2DD}
\definecolor{hypaper}{HTML}{F3F0EC}

\tikzset{
  hf/.style={font=\sffamily\scriptsize, >={Triangle[length=3.6pt,width=3.6pt]}, line cap=butt, line join=miter},
  hfcard/.style={draw=hyink, line width=0.7pt, fill=white, inner sep=2pt, align=center},
  hfblock/.style={fill=hyink, text=white, font=\sffamily\scriptsize\bfseries, inner sep=2.5pt},
  hfnum/.style={circle, fill=hyrose, text=white, font=\sffamily\scriptsize\bfseries, inner sep=0pt, minimum size=3.7mm},
  hfctl/.style={draw=hyink, line width=0.7pt, densely dashed},
  hfdata/.style={draw=hyrose, line width=1.2pt},
  hfaxis/.style={draw=hyink, line width=0.7pt},
  hfgrid/.style={draw=hyink!14, line width=0.3pt},
  hflake/.style={draw=hyink, line width=0.9pt, densely dashed},
  hfseele/.style={draw=hyrose, line width=1.4pt},
  hfhatch/.style={pattern=north east lines, pattern color=hyink!45},
  hfptitle/.style={font=\sffamily\scriptsize\bfseries, anchor=south west, inner sep=0pt},
}
\newcommand{\hfpanel}[6]{%
    \draw[hyink, line width=0.8pt, fill=white] (#1, #2) rectangle (#3, #4);
    \draw[hyink, line width=0.8pt] (#1, #4-0.50) -- (#3, #4-0.50);
    \if\relax\detokenize{#5}\relax
        \node[font=\sffamily\small, anchor=west, inner sep=0pt] at (#1+0.15, #4-0.25) {#6};
    \else
        \draw[hyink, line width=0.8pt, fill=hyrose] (#1, #4-0.50) rectangle (#1+0.50, #4);
        \node[font=\sffamily\small\bfseries, text=white] at (#1+0.25, #4-0.25) {#5};
        \node[font=\sffamily\small, anchor=west, inner sep=0pt] at (#1+0.65, #4-0.25) {#6};
    \fi}
\definecolor{spgain}{HTML}{1B7F4B}
\definecolor{sploss}{HTML}{B8333A}
\newlength{\pmw}
\setlength{\pmw}{2.55em}
\newlength{\spw}
\setlength{\spw}{2.30em}
\newcommand{\pmval}[1]{\makebox[\pmw][l]{\tiny\color{black!65}\,$\pm$#1}}
\newcommand{\pmtag}[1]{\makebox[\pmw][l]{\tiny\color{black!65}\,#1}}
\newcommand{\pmnone}{\makebox[\pmw][l]{}}
\newcommand{\spgain}[1]{\makebox[\spw][l]{\tiny\color{spgain}\,$\times$#1}}
\newcommand{\sploss}[1]{\makebox[\spw][l]{\tiny\color{sploss}\,$\times$#1}}
\newcommand{\spneutral}[1]{\makebox[\spw][l]{\tiny\color{black!75}\,$\times$#1}}
\newcommand{\spnone}{\makebox[\spw][l]{}}

\renewcommand{\system}{Seele\xspace}

\newcommand{\code}[1]{\texttt{#1}}

\newcommand{\file}[1]{\texttt{#1}}
\newcommand{\pathstr}[1]{\nolinkurl{#1}}
\newcommand{\para}[1]{\noindent\textbf{#1.}}
}{}

\ifdefined\isdraft
  \usepackage{todonotes}
  \newcommand{\ligeng}[1]{[{\color{blue} Ligeng: #1}]}
  \newcommand{\haocheng}[1]{{\color{orange} Haocheng: #1}}
  \newcommand{\zhengyang}[1]{{\color{green} Zhengyang: #1}}
  \newcommand{\xw}[1]{{\color{green} Xuan: #1}}
  \ifPDFTeX
    \usepackage{CJKutf8}
    \DeclareRobustCommand{\zijian}[1]{[{\color{red} Zijian: \begin{CJK}{UTF8}{gbsn}#1\end{CJK}}]}
  \else
    \usepackage{xeCJK}
    \DeclareRobustCommand{\zijian}[1]{[{\color{red} Zijian: #1}]}
  \fi
\else
  \newcommand{\todo}[2][]{\ignorespaces}
  \newcommand{\ligeng}[1]{\ignorespaces}
  \newcommand{\haocheng}[1]{\ignorespaces}
  \newcommand{\zhengyang}[1]{\ignorespaces}
  \newcommand{\xw}[1]{\ignorespaces}
  \DeclareRobustCommand{\zijian}[1]{\ignorespaces}
\fi

\hypersetup{pdftitle={Seele: Towards Efficient and Scalable Lean Formalization}, pdfauthor={Zijian Zhang, Changye Li, Ziyang Qin, Sihao Liu, Song Han, Ligeng Zhu}}

\title{\system: Towards Efficient and Scalable Lean Formalization}
\shorttitle{\system: Towards Efficient and Scalable Lean Formalization}
\undertitle{Preprint}
\headeright{Preprint}

\author{%
  Zijian Zhang\textsuperscript{1,2},
  Changye Li\textsuperscript{2},
  Ziyang Qin\textsuperscript{3},
  Sihao Liu\textsuperscript{1},
  Song Han\textsuperscript{1,4},
  Ligeng Zhu\textsuperscript{1} \\[0.5ex]
  \normalfont\small
  \textsuperscript{1}NVIDIA \quad
  \textsuperscript{2}Tsinghua University \quad
  \textsuperscript{3}Cornell University \quad
  \textsuperscript{4}MIT
}
\date{}

\begin{document}
\maketitle

\begin{abstract}
Lean~4 projects in mathematics, software, and hardware verification now span millions of lines. Building them can take days. Lake waits for upstream proofs, repeatedly loads imports, and duplicates setup data across modules. At cluster scale, shared storage and central coordinators further limit throughput.

We present \textbf{\system}, a cluster-scale build system for Lean~4 that preserves the kernel and \file{.olean} format. \textbf{\system} lets dependent modules compile while proofs are checked, then audits interfaces and axioms. It combines a native runtime, shared import states, and proof caching with NUMA-aware scheduling, peer-to-peer transfers, and replicated metadata. Across five Lean~v4.36.0 workloads with up to 175,188 modules, \textbf{\system} speeds up audited cold builds by \textbf{\boldmath 3.0--19.1$\times$} on one 192-core node and \textbf{\boldmath 3.6--57.5$\times$} on four such nodes over single-node \code{lake}. On one node, \code{lake} uses up to \textbf{\boldmath 20.9$\times$} as many core-seconds as \textbf{\system}. With a warm daemon, single-proof edits are up to \textbf{\boldmath 2,204$\times$} faster than audited \code{lake}. On two classic Lean projects, standalone rebuilds are \textbf{\boldmath 109--121$\times$} faster than \code{lake} without its post-build audit.
\end{abstract}

\section{Introduction}
\label{sec:intro}

\input{figures/fig_teaser}

Formalization lets mathematicians independently check AI-assisted proofs that span millions of lines.
In 2026, two proposed solutions to Millennium Prize Problems came with proofs in Lean~4~\cite{lean4}.
OpenAI presented a proof that solutions to the Navier--Stokes equations can develop a singularity in finite time~\cite{openai_navier_stokes}.
At Anthropic, Levent Alp\"oge worked with Claude to prove the Riemann hypothesis~\cite{alpoge_rh}.
The day after Alp\"oge released the proof, the Lean and Mathlib teams reported that dozens of people had rebuilt the 17.4-million-line library and that independent checkers had verified the proof~\cite{lean_rh_verification}.

Lean is central to mathematical theorem proving~\cite{leandojo,leansearch,leanfinder,deepseek_prover_v2,seed_prover_1_5,putnambench} and software verification~\cite{vero,verisoftbench,agentic_verified_opt}.
Yet compiling Lean code can take hours or even days.
On 192 cores, a clean \code{lake} build of Alp\"oge's 175,188-module library (\code{grh\_original}) took nearly 22 hours on local NVMe, including estimated audit time (Table~\ref{tab:eval_cold}A).
On shared NFS, it did not finish within 48 hours (Table~\ref{tab:app_dist_ext}).
Slow builds delay feedback for developers verifying the CompCert compiler core~\cite{compcert4lean}, SymCrypt routines~\cite{symcrypt_lean}, and the FTCertQOS microkernel~\cite{ftcertqos}.

On \code{grh\_compact}, the 794-module version of the proof, Lean's kernel accounts for 7.2\% of CPU time and less than 1\% of the critical path (\S\ref{sec:bg_lean}).
Profiling \code{lake build} reveals four bottlenecks.
(1)~\textbf{Orchestration, runtime, and auditing.} Lake's setup costs grow quadratically with module count. Each process reloads imports and interprets meta code, and we estimate that external auditing adds 465.8\,s on \code{grh\_original}.
(2)~\textbf{DAG serialization and stragglers.} Waiting for upstream proofs leaves 95.5\% of cores idle on \code{grh\_compact}. On larger graphs, scheduling delays critical modules.
(3)~\textbf{Incremental cascades.} One proof edit invalidates 111,375 importers in \code{grh\_original}, triggering a 15.5\,h audited rebuild.
(4)~\textbf{Cluster I/O, hardware, and control plane.} Full socket utilization lowers CPU clock speeds, shared NFS slows builds by 2.0--2.6$\times$, and a central coordinator can consume 1.3\,TB of memory. Large builds can exhaust local storage, and node failures can destroy unreplicated artifacts.

\para{From Diagnosis to Design}
We designed \system to address these bottlenecks while preserving Lean's kernel and the \file{.olean} format (Figure~\ref{fig:teaser}).

First, \emph{share setup work across modules}. We store the module graph once in $O(|V|+|E|)$ space. Workers map a single pack of \file{.olean} files per package and run ahead-of-time compiled meta code on a Lean runtime optimized with PGO and BOLT. Persistent \code{-{}-serve} pools avoid starting a new process per module. The elaborator caches definitional equality and typeclass queries.

Second, \emph{start dependent modules before upstream proofs finish}. Splitting modules into individual declarations repeats costly Mathlib imports. We keep whole modules intact and exploit \emph{proof irrelevance}. A lightweight stub preserves statements and \code{rfl} proofs so importers can run while workers check full proofs. \system uses critical-path and MinStub scheduling to shorten the tail of large builds. Long proofs can also run independent subgoals in parallel with sequential fallback.

Third, \emph{limit the effect of a proof edit}. If the edit leaves the stub unchanged, importers keep their statement keys. They can reuse cached artifacts once the edited module passes verification. Within that module, a proof-term cache saves the cost of elaborating unchanged tactics again. Lean's kernel rechecks each cached term. An import-free verifier compares normalized interfaces and tracks dependencies on \code{sorry} and disallowed axioms.

Fourth, \emph{keep data close to workers}. Workers use local NVMe, cache artifacts in RAM, and transfer missing data directly between peers. To reduce the impact of CPU throttling, \system reserves a lightly loaded socket or worker for critical stubs, recovery, and stragglers. Raft replicates metadata for failover. Workers retain two copies of each artifact and resume work after a leader change.

\begin{table}[t]
\centering
\definecolor{mitred}{HTML}{A31F34}
\definecolor{nvgreen}{HTML}{76B900}
\newcommand{\supportMark}[2]{\textcolor{#1}{%
  \textpdfrender{TextRenderingMode=FillStroke,LineWidth=0.55pt,LineJoinStyle=Round}{$#2$}}}
\newcommand{\supported}{\supportMark{nvgreen}{\checkmark}}
\newcommand{\partialSupport}{\supportMark{black!55}{\circ}}
\newcommand{\absent}{\supportMark{mitred}{\times}}
\caption{Build systems (A) and proof search (B). In A, \supported{} denotes full support, \partialSupport{} partial or single-node support, and \absent{} no support. A check in a paired column requires both capabilities.}
\label{tab:related}
\scriptsize
\renewcommand{\arraystretch}{0.88}
\setlength{\tabcolsep}{3.0pt}
\begin{tabularx}{\linewidth}{@{}>{\raggedright\arraybackslash}Xcccccc@{}}
\toprule
\textbf{A. Verification and build systems} & \shortstack{\textbf{Inter-Mod.}\\\textbf{Speculation}} & \shortstack{\textbf{Import-Free}\\\textbf{Audit}} & \shortstack{\textbf{Native /}\\\textbf{0-Copy}} & \shortstack{\textbf{Lemma}\\\textbf{Cutoff}} & \shortstack{\textbf{P2P /}\\\textbf{Raft}} & \shortstack{\textbf{Untouched}\\\textbf{Kernel}} \\
\midrule
\code{lake} + Module System~\cite{lean4_manual} & \absent & \absent & \absent & \partialSupport & \absent & \supported \\
Isabelle/PIDE, Rocq \code{-vos}/\code{-vok}, iCoq/piCoq~\cite{isabelle_pide,barras2015async,icoq,picoq} & \partialSupport & \absent & \absent & \partialSupport & \partialSupport & n/a \\
Bazel / Buck2 / Rust \file{.rmeta}~\cite{bazel,buck2,rust_rmeta} & \partialSupport & \absent & \absent & \partialSupport & \partialSupport & n/a \\
\code{leanopt} / \code{turbo-lean}~\cite{romik2026leanopt,turbolean} & \absent & \partialSupport & \partialSupport & \absent & \absent & \supported \\
\code{lake} (cache) / \code{leancc}~\cite{lean4_manual,leancc} & \absent & \absent & \absent & \absent & \absent & \supported \\
Lakefleet / \code{rules\_lean}~\cite{lakefleet,rules_lean} & \absent & \absent & \absent & \absent & \partialSupport & \supported \\
\code{DistriLake}~\cite{distrilake} & \absent & \absent & \absent & \absent & \partialSupport & \supported \\
\code{leanchecker} / SafeVerify~\cite{lean4_manual,safeverify} & \absent & \partialSupport & \absent & \absent & \absent & \supported \\
\textbf{\system (build engine)} & \supported & \supported & \supported & \supported & \supported & \supported \\
\bottomrule
\end{tabularx}
\smallskip
\begin{tabularx}{\linewidth}{@{}lX@{}}
\toprule
\textbf{B. Proof search and retrieval} & \textbf{Role in theorem proving} \\
\midrule
LeanDojo~\cite{leandojo}, LeanSearch~\cite{leansearch}, Lean Finder~\cite{leanfinder} & Retrieve relevant premises and library results. \\
DeepSeek-Prover-V2~\cite{deepseek_prover_v2}, Seed-Prover~1.5~\cite{seed_prover_1_5} & Generate candidate proofs for Lean to check. \\
\bottomrule
\end{tabularx}
\end{table}

\para{Contributions}
We characterize five Lean workloads on 192-core servers (\S\ref{sec:motivation}) and evaluate \system at up to 175,188 modules. Our contributions span four parts of the build process.
\begin{enumerate}[leftmargin=*, topsep=1pt, itemsep=0pt]
    \item \textbf{Runtime (\S\ref{sec:algo:intra}, \S\ref{sec:sys:import}).} A shared graph and packed imports reduce setup and import costs across processes.
    \item \textbf{Speculation (\S\ref{sec:algo:inter}--\S\ref{sec:algo:intra}).} Interface checks and recovery let modules cross dependency barriers while proofs run in parallel.
    \item \textbf{Incremental checking (\S\ref{sec:algo:inter}, \S\ref{sec:algo:cache}).} After one proof edit in \code{grh\_original}, \system avoids rebuilding 111,375 importers.
    \item \textbf{Cluster execution (\S\ref{sec:system}).} Peer-to-peer (P2P) transfers keep artifacts off the Raft control plane. Live failover preserves all 80 verdicts in each fault scenario.
\end{enumerate}
Against audited \code{lake} on one 192-core node, \system speeds up cold builds by 3.0--19.1$\times$ on one node and 3.6--57.5$\times$ on four. With a warm daemon, single-proof edits are 6.4--2,204$\times$ faster (\S\ref{sec:results}). We analyze the gains using ablations and a hardware roofline (\S\ref{sec:analysis}).

\section{Related Work}
\label{sec:related}

\para{Cross-Domain Formal Verification at Scale}
Recent work applies Lean~4 beyond mathematics~\cite{mathlib,putnambench} to compilers, cryptography, OS kernels, and synthesis~\cite{compcert4lean,symcrypt_lean,ftcertqos,vero,verisoftbench,agentic_verified_opt}, silicon flows~\cite{theoremv,axilicon,leanhardware,optilean,circuitprover}, and GPU kernels and protocols~\cite{lark,veil_distributed,leandy}. Proof search tools generate candidate proofs (Table~\ref{tab:related}B). \system builds and audits the Lean projects that contain them.

\para{Proof-Assistant Compilation, Acceleration, and Auditing}
Isabelle/PIDE~\cite{isabelle_pide} checks proofs asynchronously in editors. Rocq~\cite{coq} offers async checking~\cite{barras2015async}, \code{-vos}/\code{-vok} skipping, and regression selection (iCoq~\cite{icoq}, piCoq~\cite{picoq}). Lean~4's module system adds \code{Elab.async}, \code{-{}-incr-header-save}, and \code{LAKE\_ARTIFACT\_CACHE}~\cite{lean4_manual}, yet classic repos and exposed interfaces still block on upstream proofs and pay repeated import, $O(M^2)$ setup, and interpreted-meta costs. Several tools address individual costs. \code{leanopt}~\cite{romik2026leanopt} optimizes imports and tactics on one node, while \code{turbo-lean}~\cite{turbolean} adds content-addressed builds. AXLE~\cite{axle}, Kimina~\cite{kimina_server}, Pantograph~\cite{pantograph}, and LeanWarp~\cite{leanwarp} host workspaces or REPLs. Tools such as \code{leanchecker}~\cite{lean4_manual}, SafeVerify~\cite{safeverify}, and \code{lake comparator}~\cite{comparator} audit out of band. \system unifies this stack (Table~\ref{tab:related}) with an untouched kernel and \file{.olean} format.

\para{Distributed and Incremental Build Systems}
Build systems such as distcc~\cite{distcc}, Bazel~\cite{bazel}, Buck2~\cite{buck2}, CloudBuild~\cite{cloudbuild}, Nectar~\cite{nectar}, gg~\cite{gg}, and Pluto~\cite{pluto,bsalc} explore remote execution, caching, and early cutoff. Rust \file{.rmeta}~\cite{rust_rmeta} and Java Turbine~\cite{java_turbine} let dependent builds start from interfaces. Lakefleet~\cite{lakefleet}, \code{DistriLake}~\cite{distrilake}, \code{leancc}~\cite{leancc}, \code{rules\_lean}~\cite{rules_lean}, and \code{lean4-nix}~\cite{lean4nix} adapt build techniques to Lean. \system combines speculation across proofs with linear indexing, peer-to-peer execution, and NUMA isolation.

\section{Background and Workload Characterization}
\label{sec:motivation}

\input{figures/fig_motivation}

\subsection{Lean 4 Compilation, Proof Irrelevance, and CPU Breakdown}
\label{sec:bg_lean}

A Lake workspace defines a module DAG. To compile module $M$, Lake invokes \code{lean} with $M$'s imported \file{.olean} setup descriptor (and module-system companions), elaborating and kernel-checking each command to emit \file{M.olean}. Lean separates data (\code{Type u}) from propositions ($P : \code{Prop}$) inhabited by proofs (\code{theorem}, \code{lemma}); by kernel \emph{proof irrelevance}, any two proofs $p_1, p_2 : P$ are definitionally equal ($p_1 \equiv p_2$), so importers ignore opaque proofs except reflexivity proofs (\code{rfl}/\code{defeq}) inspected by \code{simp}/\code{dsimp}.

\para{Negative Result: The Kernel Is Not the Bottleneck}
In a kernel-bypass experiment on \code{grh\_compact}, disabling kernel type-checking under \code{lake} reduced total CPU time by 7.2\% (14,098 $\to$ 13,080\,CPU-s), wall time by 9.4\%, and the critical path by less than 1\%. CPU goes to \code{simp} (22.7\%), typeclass synthesis (20.2\%), imports (13.2\%), tactics (10.4\%), and other elaboration (26.3\%; Figure~\ref{fig:motivation}a). Scaling Lean~4 requires attacking elaboration serialization, imports, $O(M^2)$ setup, meta interpretation, and runtime contention.

\subsection{Shape- and Scale-Dependent Bottlenecks Across Five Workloads}
\label{sec:bg_dag}
\label{sec:bg_os}
\label{sec:bg_lessons}

Profiling five Lean~v4.36.0 workloads on 192-core nodes reveals two bottlenecks (Figure~\ref{fig:motivation}b--c). For \code{grh\_compact} and \code{tauceti}, we use the local NVMe reference runs in Table~\ref{tab:app_dist_ext}.
(1)~\textbf{Idle cores.} Lake blocks importers on upstream proofs, leaving 95.5\% of cores idle on deep \code{grh\_compact} (8.7/192 busy, 2,099.8\,s) and 62.9\% idle on 8,713-module \code{mathlib} (71.2/192 busy, 560.0\,s).
(2)~\textbf{Redundant work.} On wider graphs, 77.4--98.9\% of cores are busy. On \code{putnam}, repeated imports ($\sim$7,000 Mathlib \file{.olean}s per process) and interpreted meta code contribute to a total of 35,719 core-seconds, 12.9$\times$ that of \system. On larger graphs, Lake repeatedly folds transitive imports and builds setup descriptors. Its CPU cost is 3.09$\times$ that of \system on \code{mathlib}, 7.67$\times$ on \code{tauceti} (4,100.0\,s, 657.5k core-seconds), and 20.9$\times$ on \code{grh\_original} (22.0\,h, 14.66M core-seconds). In classic projects, editing one proof invalidates 63.6--99.7\% of modules and costs 70.2--99.6\% of a cold build.

\para{Hardware, OS, and Storage Ceilings}
Physical ceilings also cap scale (Figure~\ref{fig:motivation}d): full 96-CPU sockets throttle turbo clocks from 4.2 to 3.4\,GHz, slowing a 51-stub chain 1.33$\times$ (252 $\to$ 336\,s; zero I/O wait), while $\sim$192-thread exits stall reaping. Shared NFSv4.1 slows \code{lake} 1.97--2.55$\times$ (\code{grh\_original} times out past 48\,h on NFS and writes 1.79\,TiB to local NVMe, 1.97\,TB \file{/tmp}), and central payload routing bottlenecks managers.

\para{Design Principles}
Per-declaration splitting failed because Mathlib imports cost 4--5\,s solo ($>400\text{k}$ lookups, $\sim$55k \code{mmap}s) and 20--40\,s under concurrency. \system keeps whole-module builds while (1)~breaking DAG chains, $O(M^2)$ setup, and cascades via speculation, import-free auditing, linear setup, state reuse, and subgoal parallelism (\S\ref{sec:algo}); (2)~removing import/meta waste and hardware contention via a native runtime, zero-copy imports, P2P dispatch, and quiet NUMA sockets (\S\ref{sec:sys:import}--\S\ref{sec:sys:numa}); and (3)~keeping consensus payload-free with 2$\times$ replication and task adoption (\S\ref{sec:sys:control}).

\section{Algorithm: Speculative, Audited, and Lemma-Level Proof Checking}
\label{sec:algo}

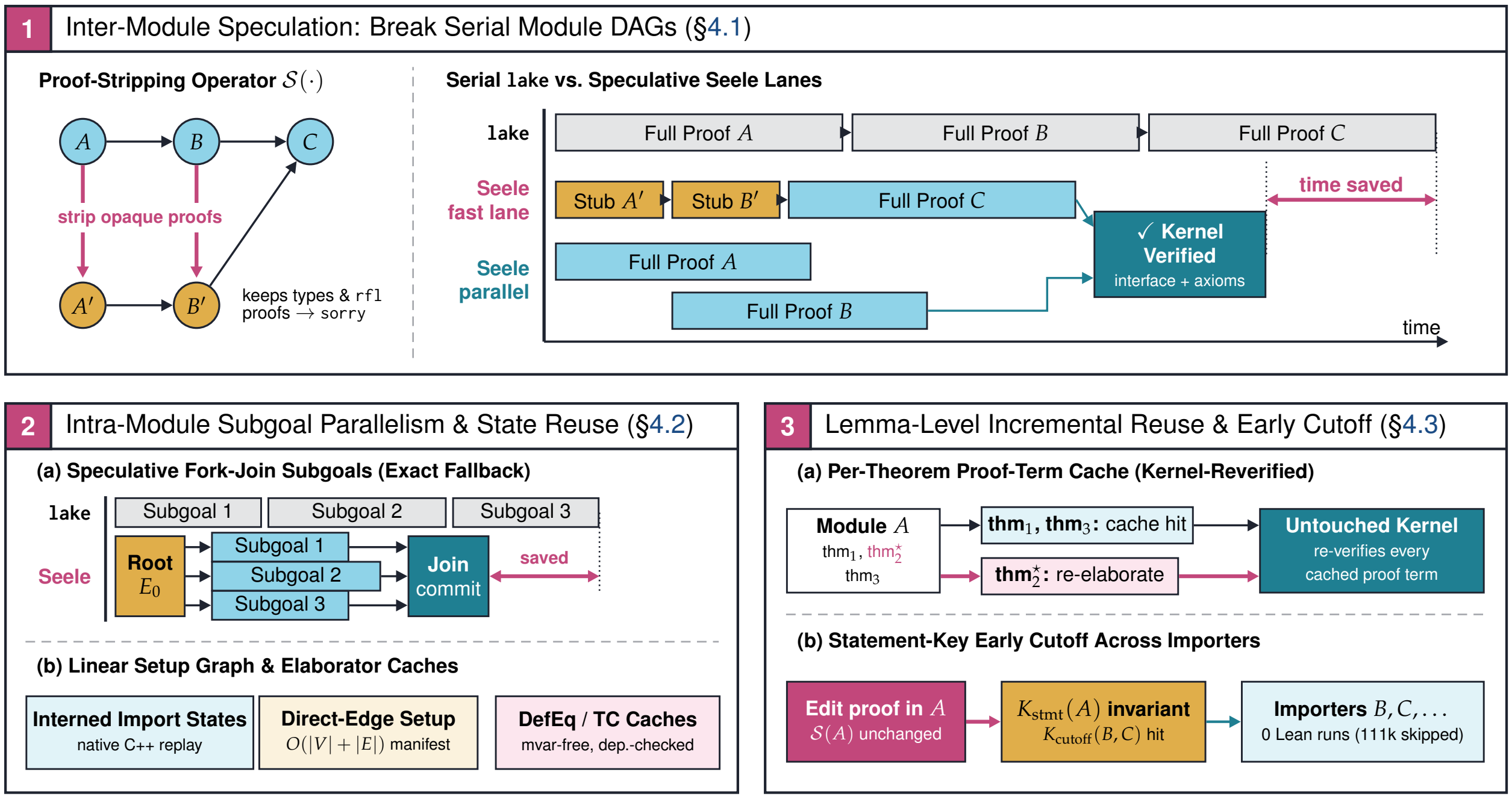
\begin{figure}[t]
\centering
\resizebox{\textwidth}{!}{%
\begin{tikzpicture}[
    hf, x=1cm, y=1cm,
    bar/.style={draw=hyink, line width=0.55pt, minimum height=0.40cm, inner sep=1.5pt, align=center, anchor=west, font=\sffamily\scriptsize},
    lakebar/.style={bar, fill=hyink!12},
    stubbar/.style={bar, fill=hygold},
    realbar/.style={bar, fill=hysky},
    box/.style={draw=hyink, line width=0.55pt, inner sep=2pt, align=center, font=\sffamily\scriptsize},
    nd/.style={circle, draw=hyink, line width=0.6pt, minimum size=0.50cm, inner sep=0pt, font=\sffamily\scriptsize\bfseries},
    rowlbl/.style={font=\sffamily\scriptsize\bfseries, anchor=east, align=right, inner sep=1.5pt},
    dep/.style={->, draw=hyink, line width=0.65pt}
]

% ==================== ROW 1: (1) INTER-MODULE SPECULATION (ZERO PROSE SENTENCES) ====================
\hfpanel{0.00}{4.60}{16.50}{8.65}{1}{Inter-Module Speculation: Break Serial Module DAGs (\S\ref{sec:algo:inter})}

% Left sub-block: DAG -> Proof Stripping -> Stubs (0.24 .. 4.30)
\node[font=\sffamily\scriptsize\bfseries, anchor=west] at (0.24, 7.82) {Proof-Stripping Operator $\mathcal{S}(\cdot)$};

\node[nd, fill=hysky] (da) at (0.85, 7.16) {$A$};
\node[nd, fill=hysky] (db) at (2.10, 7.16) {$B$};
\node[nd, fill=hysky] (dc) at (3.35, 7.16) {$C$};
\draw[dep] (da) -- (db);
\draw[dep] (db) -- (dc);

\draw[->, hfdata] (da.south) -- (0.85, 5.66);
\draw[->, hfdata] (db.south) -- (2.10, 5.66);
\node[font=\sffamily\fontsize{6.1}{6.1}\selectfont\bfseries, text=hyrose, fill=white, inner sep=2pt] at (1.48, 6.32) {strip opaque proofs};

\node[nd, fill=hygold] (sa) at (0.85, 5.36) {$A'$};
\node[nd, fill=hygold] (sb) at (2.10, 5.36) {$B'$};
\draw[dep] (sa) -- (sb);
\draw[dep] (sb) -- (dc);
\node[font=\sffamily\fontsize{6.0}{6.0}\selectfont, anchor=west, align=left] at (2.48, 5.36) {keeps types \& \texttt{rfl}\\[-1pt]proofs $\to$ \texttt{sorry}};

\draw[hyink!40, line width=0.5pt, densely dashed] (4.48, 4.78) -- (4.48, 7.98);

% Right sub-block: Serial lake vs Speculative Seele timeline (4.72 .. 16.25)
\node[font=\sffamily\scriptsize\bfseries, anchor=west] at (4.72, 7.82) {Serial \texttt{lake} vs.\ Speculative \system Lanes};
\draw[hyink, line width=1.0pt] (5.92, 4.96) -- (5.92, 7.52);

\node[rowlbl] at (5.82, 7.26) {\texttt{lake}};
\node[lakebar, minimum width=3.15cm] (lakeA) at (6.04, 7.26) {Full Proof $A$};
\node[lakebar, minimum width=3.15cm] (lakeB) at (9.30, 7.26) {Full Proof $B$};
\node[lakebar, minimum width=3.15cm] (lakeC) at (12.56, 7.26) {Full Proof $C$};
\draw[dep] (lakeA.east) -- (lakeB.west);
\draw[dep] (lakeB.east) -- (lakeC.west);

\node[rowlbl, text=hyrose] at (5.82, 6.52) {\system\\[-1pt]fast lane};
\node[stubbar, minimum width=1.18cm] (stubA) at (6.04, 6.52) {Stub $A'$};
\node[stubbar, minimum width=1.18cm] (stubB) at (7.32, 6.52) {Stub $B'$};
\node[realbar, minimum width=3.15cm] (realC) at (8.60, 6.52) {Full Proof $C$};
\draw[dep] (stubA.east) -- (stubB.west);
\draw[dep] (stubB.east) -- (realC.west);

\node[rowlbl, text=hyteal] at (5.82, 5.62) {\system\\[-1pt]parallel};
\node[realbar, minimum width=2.80cm] (realA) at (6.04, 5.84) {Full Proof $A$};
\node[realbar, minimum width=2.80cm] (realB) at (7.32, 5.30) {Full Proof $B$};
\node[box, fill=hyteal, text=white, minimum width=1.88cm, minimum height=0.94cm, anchor=west] (ok) at (11.96, 5.92) {\textbf{$\checkmark$ Kernel}\\[-1pt]\textbf{Verified}\\[-1pt]{\fontsize{5.6}{5.6}\selectfont interface + axioms}};
\draw[->, draw=hyteal, line width=0.65pt] (realC.east) -- (ok.west |- 0, 6.22);
\draw[->, draw=hyteal, line width=0.65pt] (realB.east) -- (11.45, 5.30) -- (11.45, 5.66) -- (ok.west |- 0, 5.66);

\draw[hyink, line width=0.5pt, densely dotted] (ok.east) -- (ok.east |- 0, 6.96);
\draw[hyink, line width=0.5pt, densely dotted] (lakeC.east) -- (lakeC.east |- 0, 5.92);
\draw[<->, hfdata] (ok.east |- 0, 6.52) -- node[above, font=\sffamily\scriptsize\bfseries, text=hyrose, inner sep=2pt] {time saved} (lakeC.east |- 0, 6.52);

\draw[->, hfaxis] (5.92, 4.96) -- (15.86, 4.96) node[above left, font=\sffamily\scriptsize, inner sep=2pt] {time};

% ==================== ROW 2 LEFT: (2) INTRA-MODULE SUBGOAL PARALLELISM & STATE REUSE ====================
\hfpanel{0.00}{0.00}{8.05}{4.28}{2}{Intra-Module Subgoal Parallelism \& State Reuse (\S\ref{sec:algo:intra})}

\node[font=\sffamily\scriptsize\bfseries, anchor=west] at (0.22, 3.52) {(a) Speculative Fork-Join Subgoals (Exact Fallback)};
\draw[hyink, line width=0.9pt] (1.10, 1.88) -- (1.10, 3.26);
\node[rowlbl] at (1.00, 3.08) {\texttt{lake}};
\node[lakebar, minimum width=1.60cm, minimum height=0.30cm] at (1.20, 3.08) {Subgoal 1};
\node[lakebar, minimum width=1.95cm, minimum height=0.30cm] at (2.88, 3.08) {Subgoal 2};
\node[lakebar, minimum width=1.60cm, minimum height=0.30cm] (sg3) at (4.91, 3.08) {Subgoal 3};

\node[rowlbl, text=hyrose] at (1.00, 2.38) {\system};
\node[box, fill=hygold, minimum width=0.76cm, minimum height=0.88cm, anchor=west] (e0) at (1.20, 2.38) {\textbf{Root}\\[-1pt]$E_0$};
\node[realbar, minimum width=1.50cm, minimum height=0.25cm] (p1) at (2.26, 2.70) {Subgoal 1};
\node[realbar, minimum width=1.85cm, minimum height=0.25cm] (p2) at (2.26, 2.38) {Subgoal 2};
\node[realbar, minimum width=1.50cm, minimum height=0.25cm] (p3) at (2.26, 2.06) {Subgoal 3};
\node[box, fill=hyteal, text=white, minimum width=0.88cm, minimum height=0.88cm, anchor=west] (jn) at (4.42, 2.38) {\textbf{Join}\\[-1pt]commit};
\draw[dep] (e0.east |- 0, 2.70) -- (p1.west);
\draw[dep] (e0.east |- 0, 2.38) -- (p2.west);
\draw[dep] (e0.east |- 0, 2.06) -- (p3.west);
\draw[dep] (p1.east) -- (jn.west |- 0, 2.70);
\draw[dep] (p2.east) -- (jn.west |- 0, 2.38);
\draw[dep] (p3.east) -- (jn.west |- 0, 2.06);

\draw[hyink, line width=0.5pt, densely dotted] (sg3.east) -- (sg3.east |- 0, 2.22);
\draw[<->, hfdata] (jn.east |- 0, 2.38) -- node[above, font=\sffamily\fontsize{6.0}{6.0}\selectfont\bfseries, text=hyrose] {saved} (sg3.east |- 0, 2.38);

\draw[hyink!40, line width=0.5pt, densely dashed] (0.22, 1.66) -- (7.84, 1.66);
\node[font=\sffamily\scriptsize\bfseries, anchor=west] at (0.22, 1.38) {(b) Linear Setup Graph \& Elaborator Caches};

\node[box, fill=hymist, minimum width=2.36cm, minimum height=0.80cm, anchor=west] at (0.22, 0.66) {\textbf{Interned Import States}\\[-1pt]{\fontsize{5.6}{5.6}\selectfont native C++ replay}};
\node[box, fill=hycream, minimum width=2.40cm, minimum height=0.80cm, anchor=west] at (2.78, 0.66) {\textbf{Direct-Edge Setup}\\[-1pt]{\fontsize{5.6}{5.6}\selectfont $O(|V|+|E|)$ manifest}};
\node[box, fill=hyblush, minimum width=2.46cm, minimum height=0.80cm, anchor=west] at (5.38, 0.66) {\textbf{DefEq / TC Caches}\\[-1pt]{\fontsize{5.6}{5.6}\selectfont mvar-free, dep.-checked}};

% ==================== ROW 2 RIGHT: (3) LEMMA PROOF CACHE & STATEMENT-KEY CUTOFF ====================
\hfpanel{8.35}{0.00}{16.50}{4.28}{3}{Lemma-Level Incremental Reuse \& Early Cutoff (\S\ref{sec:algo:cache})}

\node[font=\sffamily\scriptsize\bfseries, anchor=west] at (8.58, 3.52) {(a) Per-Theorem Proof-Term Cache (Kernel-Reverified)};
\node[box, fill=white, minimum width=1.68cm, minimum height=0.92cm, anchor=west] (th) at (8.58, 2.66) {\textbf{Module $A$}\\[-1pt]{\fontsize{5.7}{5.7}\selectfont thm$_1$, \color{hyrose}thm$_2^\star$}\\[-1pt]{\fontsize{5.7}{5.7}\selectfont thm$_3$}};
\node[box, fill=hymist, minimum width=2.16cm, minimum height=0.40cm, anchor=west] (hit) at (10.72, 2.94) {\textbf{thm$_1$, thm$_3$:} cache hit};
\node[box, fill=hyblush, minimum width=2.16cm, minimum height=0.40cm, anchor=west] (mis) at (10.72, 2.38) {\textbf{thm$_2^\star$:} re-elaborate};
\node[box, fill=hyteal, text=white, minimum width=2.46cm, minimum height=0.92cm, anchor=west] (kv) at (13.78, 2.66) {\textbf{Untouched Kernel}\\[-1pt]{\fontsize{5.7}{5.7}\selectfont re-verifies every}\\[-1pt]{\fontsize{5.7}{5.7}\selectfont cached proof term}};
\draw[dep] (th.east |- 0, 2.94) -- (hit.west);
\draw[->, hfdata] (th.east |- 0, 2.38) -- (mis.west);
\draw[dep] (hit.east) -- (kv.west |- 0, 2.94);
\draw[->, hfdata] (mis.east) -- (kv.west |- 0, 2.38);

\draw[hyink!40, line width=0.5pt, densely dashed] (8.58, 1.96) -- (16.28, 1.96);
\node[font=\sffamily\scriptsize\bfseries, anchor=west] at (8.58, 1.66) {(b) Statement-Key Early Cutoff Across Importers};

\node[box, fill=hyrose, text=white, minimum width=1.96cm, minimum height=0.88cm, anchor=west] (mA) at (8.58, 0.78) {\textbf{Edit proof in $A$}\\[-1pt]{\fontsize{5.8}{5.8}\selectfont $\mathcal{S}(A)$ unchanged}};
\node[box, fill=hygold, minimum width=2.24cm, minimum height=0.88cm, anchor=west] (kS) at (10.94, 0.78) {\textbf{$K_{\mathrm{stmt}}(A)$ invariant}\\[-1pt]{\fontsize{5.8}{5.8}\selectfont $K_{\mathrm{cutoff}}(B, C)$ hit}};
\node[box, fill=hymist, minimum width=2.66cm, minimum height=0.88cm, anchor=west] (mBC) at (13.58, 0.78) {\textbf{Importers $B, C, \dots$}\\[-1pt]{\fontsize{5.8}{5.8}\selectfont 0 Lean runs (111k skipped)}};
\draw[->, hfdata] (mA.east) -- (kS.west);
\draw[->, draw=hyteal, line width=0.8pt] (kS.east) -- (mBC.west);

\end{tikzpicture}%
}
\caption{Core verification, elaboration reuse, and incremental-cutoff algorithms in \system (\S\ref{sec:algo}). Every accepted proof passes Lean's unmodified kernel; subgoal parallelism falls back sequentially on error or budget overflow, and statement-key early cutoff skips downstream importers when opaque proof edits leave interfaces invariant.}
\label{fig:algo}
\end{figure}

\system models every submission---standalone files or Lake workspaces with declarative or programmatic configs---as a module DAG built module by module (Figure~\ref{fig:algo}). Programmatic Lake files elaborate in place into the same schema without emitting artifacts, and the planner tracks executables alongside Lean~4's module-system companions (server, private, IR beside \code{.olean}); projects with custom facets, foreign libraries, precompiled hooks, or custom preludes fall back transparently to \code{lake build}. Across four granularities, \system exploits proof irrelevance and deterministic state reuse while leaving Lean's kernel untouched:
(1)~\emph{inter-module} (\S\ref{sec:algo:inter}), proof-stripped stubs, critical-path scheduling, and early cutoff break deep import chains under post-hoc interface checks ($\Phi(\mathcal{S}(d)) \subseteq \Phi(d)$), paired with import-free reverse-graph axiom and \code{sorry} auditing ($\operatorname{Ax}(d) \subseteq \mathcal{A}_{\mathrm{std}}$);
(2)~\emph{intra-module and elaborator} (\S\ref{sec:algo:intra}), optimistic fork-join subgoal parallelism with exact sequential fallback shortens single-file proof tails, while interned import-state replay, $O(|V|+|E|)$ setup graphs, and deterministic defeq/typeclass caches cut transitive folding, $O(M^2)$ setup, and repeated elaboration queries;
(3)~\emph{lemma-level} (\S\ref{sec:algo:cache}), per-theorem kernel-reverified proof caching and statement-key cutoff halt proof-edit rebuild cascades; and
(4)~\emph{system layers} (\S\ref{sec:system}), a compiled native runtime with three-tier zero-copy imports, peer-to-peer producer-direct dispatch, NUMA socket isolation with quiet straggler lanes, and a zero-payload Raft registry scale verification across nodes with linearizable metadata and 2$\times$ durability.

\subsection{Inter-Module Speculation and Strict Soundness Auditing}
\label{sec:algo:inter}

Let $G=(V,E)$ be the module DAG where $(d,m)\in E$ means $m$ imports $d$, with direct imports $\operatorname{Dep}(m)$, transitive imports $\operatorname{Dep}^+(m)$, and importers $\operatorname{Imp}(m)$. \code{lake build} serializes every path behind full proofs, even though proof irrelevance means importers depend on $d$'s statements and definitions rather than opaque proofs.

\para{Proof-Stripping Operator}
For each non-leaf $m\in V$, \system applies a single-pass lexical operator $\mathcal{S}(m)$ without starting Lean (classic and module-system headers), dropping standalone examples/diagnostics and replacing opaque \code{theorem}/\code{lemma} proofs with \code{sorry} under three guards: (1)~direct \code{rfl} and equality/equivalence proofs stay verbatim for \code{simp}/\code{dsimp}; (2)~proofs on mutual local definitions or termination clauses stay intact for the equation compiler; and (3)~output-guarded declarations stay intact. Modules with negligible stripped volume run full builds directly.

\para{Import-Free Normalized Interface Projection}
Because tactics, universe inference, or proof attributes can alter exports, \system verifies speculative builds post-hoc via an import-free projection $\Phi(a)$ over \code{.olean} $a$'s constant DAG. A post-order walk hashes each constant's kind, universe parameters, and normalized type/value under five sound normalizations:
(1)~\emph{$\alpha$-invariant binder erasure} omits binder names (which drift with typeclass caches) and deduplicates DAG nodes;
(2)~\emph{definitional-rewrite marking} records \code{defeq} attributes and \code{rfl} status for \code{simp}/\code{dsimp};
(3)~\emph{reachability pruning} drops internal helpers and keeps compiler auxiliaries iff reachable from exports;
(4)~\emph{intra-module proof erasure} maps same-module opaque theorems to one uniform token; and
(5)~\emph{content-addressed default-tactic syntax} replaces numbered binder-tactic syntax constants with position-stripped digests.

\para{Post-Hoc Soundness Invariant}
Let $\mathcal{A}_{\mathrm{std}} = \{\code{propext}, \code{Classical.choice}, \code{Quot.sound}\}$ be Lean's standard axioms and $\operatorname{Ax}(d)$ the axioms transitively referenced by non-unsafe constants in $d$'s full build. Let $U(m)$ denote the dependencies whose stubs the current build of $m$ uses, directly or transitively. Acceptance requires a successful kernel check and
\begin{equation}
\bigl(\forall d\in U(m),\ \Phi(\mathcal{S}(d))\subseteq\Phi(d)\bigr) \quad\land\quad
\bigl(\forall d\in\{m\}\cup\operatorname{Dep}^+(m),\ \operatorname{Ax}(d)\subseteq\mathcal{A}_{\mathrm{std}}\bigr).
\label{eq:soundness}
\end{equation}
The first check compares each stub interface with the verified artifact. Recovery replaces a failed or mismatched stub with the full artifact, so the rebuilt importer no longer relies on that stub. The second check rules out \code{sorry} and extra axioms in the module and its dependencies.

\begin{tcolorbox}[
  float=t,
  enhanced,
  colback=hypaper!45, colframe=hyink, colbacktitle=hyink, coltitle=white,
  fonttitle=\sffamily\footnotesize\bfseries,
  title={Algorithm 1: Speculative DAG Verification with Early-Cutoff Recovery},
  boxrule=0.7pt, arc=0pt, left=4pt, right=4pt, top=2pt, bottom=2pt, toptitle=1.5pt, bottomtitle=1.5pt
]
\footnotesize
\textbf{Input:} Module DAG $G=(V,E)$, cached dependency axiom summary $T_{\mathrm{ax}}$. \quad
\textbf{Output:} Verified $\{a(m)\}_{m \in V}$ satisfying Eq.~\eqref{eq:soundness}.
\vspace{1.5pt}{\color{hyink!45}\hrule height 0.4pt}\vspace{1.5pt}
\begin{enumerate}[label=\textbf{\arabic*:}, leftmargin=1.6em, itemsep=0pt, topsep=0pt]
    \item Compute $\operatorname{prio}(m) \leftarrow \hat{c}(m) + \max_{u \in \operatorname{Imp}(m)} \operatorname{prio}(u)$; synthesize non-trivial stubs $\mathcal{S}(m)$ in parallel.
    \item Order $Q$ as $\text{recovery} \succ \text{stub / unstubbed} \succ \text{speculative full}$ (speculative builds run at low OS priority).
    \item \textbf{while} unverified modules remain \textbf{do}
    \item \quad Dispatch top-$Q$ jobs across local/peer workers; completed stubs unblock $\operatorname{Imp}(m)$ immediately.
    \item \quad Batch import-free checks $\Phi(\mathcal{S}(d)) \subseteq \Phi(d)$ and reverse-graph audits $\operatorname{Ax}(d) \subseteq \mathcal{A}_{\mathrm{std}}$ via $T_{\mathrm{ax}}$.
    \item \quad \textbf{for each} completed full module $d$ \textbf{do}
    \item \qquad \textbf{if} $\operatorname{Ax}(d) \nsubseteq \mathcal{A}_{\mathrm{std}}$ or \code{sorry} emitted \textbf{then} reject $d$ with declaration span.
    \item \qquad \textbf{if} $\mathcal{S}(d)$ failed or $\Phi(\mathcal{S}(d)) \nsubseteq \Phi(d)$ \textbf{then} install $a(d)$ atomically and enqueue $\operatorname{Imp}(d)$ for recovery.
    \item \qquad \textbf{if} recovery emits $a_{\mathrm{new}}(d) = a_{\mathrm{spec}}(d)$ byte-identically \textbf{then} skip $\operatorname{Imp}^+(d)$ (\emph{early cutoff}).
    \item \textbf{return} $\{a(m)\}_{m \in V}$ once all modules satisfy Eq.~\eqref{eq:soundness}.
\end{enumerate}
\end{tcolorbox}

\para{Scheduling, Recovery, and Transitive Axiom Auditing}
Algorithm~1 prioritizes deep chains via reverse-topological estimates $\hat{c}(m)$, batches \code{.olean} checks per verifier run, and halts cascades via \emph{byte-identical early cutoff}. Strict auditing promotes \code{sorry} warnings to errors and scans all \code{.olean} parts without loading imports. It builds the reverse usage graph, propagates disallowed axioms, and maps offenders to source spans. Dependencies (stdlib, Mathlib) are scanned once per fingerprint into $T_{\mathrm{ax}}$.

\subsection{Intra-Module Speculation and Elaboration State Reuse}
\label{sec:algo:intra}

\para{Optimistic Subgoal Parallelism}
Once inter-module chains collapse, long proofs and per-module elaboration bound makespan (\S\ref{sec:bg_dag}). An elaborator plugin (kernel untouched) intercepts subgoal-closing blocks in an outermost tactic root (cases, local lemmas, bullets, combinators) when the goal is a metavariable-free proposition ($G_i : \code{Prop}$) with sibling goals remaining, bypassing option-mutating, kernel-decidable, or output-guarded blocks (Algorithm~2). Each goal binds to local auxiliary $\tau_i$ elaborated and kernel-checked concurrently on immutable $E_0$. At join, \system enforces strict heartbeat conservation:
\begin{equation}
h_0 + \sum_{i=1}^{k} h_i \le H_{\max}.
\label{eq:heartbeats}
\end{equation}
At a successful join, each $\tau_i$ supplies a kernel-checked proof of its assigned proposition. If the root or a subtask fails, throws an exception, or exceeds the budget, \system discards the parallel work and retries the root sequentially from $(E_0,S_0)$ on the same runtime. Heartbeat costs can differ across runtimes (\S\ref{sec:conclusion}).

\begin{tcolorbox}[
  float=t,
  enhanced,
  colback=hypaper!45, colframe=hyink, colbacktitle=hyink, coltitle=white,
  fonttitle=\sffamily\footnotesize\bfseries,
  title={Algorithm 2: Speculative Fork-Join Tactic Checking with Exact Fallback},
  boxrule=0.7pt, arc=0pt, left=4pt, right=4pt, top=2pt, bottom=2pt, toptitle=1.5pt, bottomtitle=1.5pt
]
\footnotesize
\textbf{Input:} Root tactic block $B$, initial state $(E_0, S_0)$, budget $H_{\max}$. \quad
\textbf{Output:} Joined proof state or the result of sequential replay.
\vspace{1.5pt}{\color{hyink!45}\hrule height 0.4pt}\vspace{1.5pt}
\begin{enumerate}[label=\textbf{\arabic*:}, leftmargin=1.6em, itemsep=0pt, topsep=0pt]
    \item Snapshot untouched $(E_0, S_0)$; set $\mathcal{T} \leftarrow \emptyset$.
    \item \textbf{for each} subgoal-closing step $b_i \in B$ with goal $G_i$ \textbf{do}
    \item \quad \textbf{if} $G_i : \code{Prop}$ is metavariable-free, sibling goals remain, and $b_i$ is fork-safe \textbf{then}
    \item \qquad Bind $G_i$ to local $\tau_i$; spawn task $t_i$ to elaborate $b_i$ and kernel-check $\tau_i$ on $E_0$; $\mathcal{T} \leftarrow \mathcal{T} \cup \{t_i\}$.
    \item \quad \textbf{else} elaborate $b_i$ sequentially, accumulating root heartbeats $h_0$.
    \item Join $\mathcal{T}$ and compute $H_{\mathrm{tot}} \leftarrow h_0 + \sum_{t_i \in \mathcal{T}} h_i$.
    \item \textbf{if} the root and all $t_i \in \mathcal{T}$ succeeded and $H_{\mathrm{tot}} \le H_{\max}$ \textbf{then} commit $\{\tau_i\}$ and diagnostics; \textbf{return} parallel state.
    \item \textbf{else} discard parallel artifacts and re-run $B$ sequentially from $(E_0, S_0)$; \textbf{return} sequential state.
\end{enumerate}
\end{tcolorbox}

\para{Cutting Quadratic Transitive Import and Setup Overhead}
Deep $M$-module libraries expose two $O(M^2)$ costs:
(1)~\emph{Interned import-state replay:} every importer re-folds all transitive \code{simp}/typeclass entries ($\sum_{k=1}^{M} O(k) = O(M^2)$). \system interns dependencies' global entries once, so imports replay those insertions in native C++ (large tables on worker threads) without running Lean code, cutting the constant factor; scoped entries still pass through Lean.
(2)~\emph{Linear setup graphs:} listing transitive paths per setup manifest scales as $O(M^2)$; a shared index storing each direct edge once cuts total setup size to $O(|V|+|E|)$.

\para{Soundness-Guarded Cross-Call Elaboration Caches}
Because defeq and typeclass synthesis dominate elaboration CPU (\S\ref{sec:bg_lean}), \system embeds two deterministic elaborator caches (zero kernel edits; bookkeeping outside heartbeat accounting so misses add zero heartbeats):
(1)~a thread-local \emph{context-keyed defeq cache} stores metavariable-free permanent verdicts with strict FIFO eviction (ASLR-/heap-independent) and clears on environment changes and name-generator rollbacks; and
(2)~a \emph{fine-grained typeclass cache} in the \code{Environment} extends Lean~v4.36.0's cross-command cache, which any instance change empties: recorded discrimination-tree root keys and erased instances let results survive unrelated instance changes.

\subsection{Lemma-Level Incremental Reuse}
\label{sec:algo:lemma}
\label{sec:algo:cache}

\para{Per-Theorem Proof-Term Caching}
To stop single-proof edits from rebuilding import closures, \system hashes cache version, scope $\sigma$, upstream statement keys, proof-stripped prefix, and exact text for candidate single-block \code{theorem}/\code{lemma} declarations (obeying $\mathcal{S}$'s guards). An edit that preserves the stripped prefix leaves later keys unchanged. On a hit, an in-process plugin skips tactic elaboration, replays the cached proof term, auxiliaries, and diagnostics, and re-verifies the term in Lean's unmodified kernel; clean misses are normalized, stored, and shared.

\para{Statement-Key Early Cutoff}
Each module $m$ receives two cryptographic keys over scope $\sigma$, source $\mathrm{src}(m)$, stub $\mathcal{S}(m)$, and direct imports $\operatorname{Dep}(m)$:
\begin{equation}
K_{\mathrm{stmt}}(m) = H\!\left(\sigma,\, m,\, \mathcal{S}(m),\, \{K_{\mathrm{stmt}}(d)\}_{d \in \operatorname{Dep}(m)}\right), \qquad
K_{\mathrm{cutoff}}(m) = H\!\left(\sigma,\, m,\, \mathrm{src}(m),\, \{K_{\mathrm{stmt}}(d)\}_{d \in \operatorname{Dep}(m)}\right).
\label{eq:cutoff}
\end{equation}
For fixed $\sigma$, an opaque proof edit that leaves $\mathcal{S}(d)$ unchanged preserves $K_{\mathrm{stmt}}(d)$. By induction over $G$, unchanged importers keep their cutoff keys. Once the changed dependencies pass verification, importers with valid cache entries can reuse their artifacts without running Lean.

\section{System: Native Runtime, Multi-Node Execution, and Control Plane}
\label{sec:system}

\input{figures/fig_sys}

\subsection{Compiled Native Runtime and Zero-Copy Import Hierarchy}
\label{sec:sys:import}

Official Lean~4 spends 1.4--4\,s loading Mathlib's $\sim$7,000 \code{.olean}s per process and interprets meta code (Figure~\ref{fig:sys}(1)).
On Linux x86-64, \system runs a modified Lean~v4.36.0 built with PGO/CS-PGO, ThinLTO, and BOLT~\cite{bolt} (untouched kernel, format-compatible \code{.olean}s). It caches immutable constant-table lookups per thread and runs dependency meta code from per-package AOT shared libraries. Native execution requires matching packed-file hashes, no \code{@[extern]} functions, and initialization equivalent to interpretation, without extra effects; other modules use Lean's IR interpreter.
Three tiers serve imports:
(1)~\textbf{Packed images (native runtime):} Native preparation reads compiled module headers in parallel. Each dependency package and the stdlib get separate \code{.olean} packs with sibling files, pre-relocated and mapped at reserved, disjoint fixed addresses. Imports replay prebuilt states (\S\ref{sec:algo:intra}); edits or address conflicts trigger disk reads.
(2)~\textbf{Zygote CoW \code{fork} (stubs):} \system pre-imports bases in RAM and forks stubs via CoW, resetting the event-loop mutex and polling thread per child (real modules never fork; failures fall back to fresh processes).
(3)~\textbf{Shared header snapshots (official runtime):} Real modules with matching dependency imports and settings can reuse a lock-saved snapshot. Native libraries make serialized closure pointers ASLR-dependent, so packed images replace snapshots.
On \code{putnam}, native \code{off\_off} cuts core-seconds 1.78$\times$ vs.\ FIFO \code{lean}, and full \system cuts them 12.9$\times$ vs.\ \code{lake} (\S\ref{sec:analysis:ablations}).

\subsection{Peer-to-Peer Multi-Node Scheduling and Pipeline Handoff}
\label{sec:sys:multinode}

\system distributes builds across Workers without Manager payload routing (Figure~\ref{fig:sys}(2)). A home Worker polls free cores every 0.25\,s, dispatches peer-to-peer with unseen hashes when local cores fill or Socket~0 is reserved, keeps outputs lazily on producers with async prefetching, and fails back locally on 20\,s silence or infra errors. Parallel 2\,MiB streaming archives, single-pass scanning, zero-copy handoff, and starvation-free LPT queueing ($t_{\mathrm{virt}} = t_{\mathrm{arr}} - \min(3600\,\text{s},\, \text{size}\cdot\hat{\rho})$) remove archive bottlenecks (424\,MB TauCeti, 112\,MB Mathlib).

\subsection{NUMA-Aware Execution: Socket Partitioning and Quiet Lanes}
\label{sec:sys:numa}

Because turbo throttling is a physical power-coupling effect immune to OS priorities (\S\ref{sec:bg_os}), \system enforces two-level isolation (Figure~\ref{fig:sys}(3)):
(1)~\textbf{Socket partitioning:} On multi-NUMA Workers (smallest node $\ge \frac{1}{4}$ cores), stubbed projects split into a \emph{fast pool} (Socket~0) for stubs, stubless modules, and recovery---sustaining 3.9--4.2\,GHz (179.6\,s on \code{grh\_compact}'s 51-stub chain vs.\ 252\,s solo under \code{lake})---and a \emph{speculative pool} (other sockets/peers) for bulk proofs, whose idle cores recovery steals once proofs drain.
(2)~\textbf{Online straggler isolation:} For concurrent stubless jobs (93\,s \code{putnam} proofs), a 1\,s monitor over the last 512 $(\text{size}, \text{duration})$ pairs ($\ge 8$ completions) computes $t_{\mathrm{med}}$, $t_0$, $\hat{\rho}$, $\hat{r}_p = \max(2 t_{\mathrm{ran}},\, t_0 + |p| \cdot \hat{\rho}) - t_{\mathrm{ran}}$, and $C_{\mathrm{free}} = \max(0,\, N - C_{\mathrm{held}} - C_{\mathrm{run}})$. Jobs with $\hat{r}_p \ge \max(30\,\text{s},\; 5\,t_{\mathrm{med}})$ migrate to a quiet socket ($\le \frac{1}{4}$ cores) while backpressure subtracts $C_{\mathrm{held}}$; single-NUMA clusters (\code{4x48}) use a \emph{quiet Worker}.

\subsection{Fault-Tolerant Zero-Payload Control Plane}
\label{sec:sys:control}

\system separates Raft metadata consensus on Managers from payloads on Workers (Figure~\ref{fig:sys}(4)). Clients connect via JSON-RPC/WebSocket to an entry Worker streaming 8\,MiB source chunks into local CAS and sending compact hashes to the Leader; Workers exchange sources and SHA-256-verified archives peer-to-peer while keeping diagnostics local (reporting hashes, counts, and $\le 4$\,KiB of the first error). Managers run Raft~\cite{raft} via (1)~\emph{two-level group commit} (4,096 ops or 1\,MiB per CRC-32 \code{fsync} backed by WAL SQLite), (2)~\emph{in-memory indexing} (write-through LRUs + $\sim$100\,B/module hot index), and (3)~\emph{background snapshots} every 1,024 entries or 64\,MiB, streamed to followers in 8\,MiB chunks. Four protocols safeguard runs: (1)~\emph{2$\times$ replication}; (2)~\emph{leader-failover task adoption} (Workers buffer verdicts; new Leader waits 5\,s, reaps orphans at 120\,s); (3)~\emph{Worker-loss front-requeuing vs.\ clean drain}; and (4)~\emph{idempotent 128-bit resumption}.

\section{Implementation and Scale Lessons}
\label{sec:impl}

\system spans $\sim$27k LoC of Python~3.12--3.15, Lean~4, and C across build ($\sim$14.6k) and cluster ($\sim$12.5k) subsystems ($\sim$4k tests). Ephemeral \code{0700} nodes self-install Lean~v4.36.0. \system separates \emph{verdicts} (errors, \code{sorry}, bad axioms) from \emph{infra faults} (OOM, signals, timeouts, I/O), retrying faults without commits. Without writable cgroup~v2 on Slurm, process-group kills and a subreaper daemon cut exit-time \code{/proc} contention (\S\ref{sec:bg_os}) via childless skipping and coalesced scans.

\para{Deduplication, Eviction, and Security}
Workers hash toolchain, dependencies, and config so $\sim$7\,GB Mathlib trees and AOT libraries build once under exclusive locks and hardlink immutably under shared locks. Async deletion (4 threads) and an LRU evictor (reclaiming below 10\% free via non-blocking locks and rename-aside) bound scratch; sockets enforce \code{0600} ownership and relays check a secret (60\,s resume).

\para{Scale Lessons (175k Modules) \& Agent Disclosure}
Large builds exposed five bugs. Non-ASCII names broke checks in 394 modules, and glob mismatches affected 12,777. Moving I/O outside locks cleared queues of $\sim$1,700 threads. Normalization and early cutoff prevented rebuilds due to binder drift and \code{Iff} \code{rfl}. Streaming 2\,MiB chunks and zero-copy handoff removed unpacking stalls. Claude Code assisted with code, tests, and benchmarks under human review. Codex assisted with editing, typesetting, and consistency checks. The authors are responsible for the design, analysis, and text.

\section{Results}
\label{sec:results}

We measure cold builds, scaling, and rebuilds on five projects (Figure~\ref{fig:eval_cpu}, Tables~\ref{tab:eval_workloads}--\ref{tab:eval_incr}) and test verdicts against audited \code{lake}. Appendices~\ref{app:builds}--\ref{app:telemetry} give additional baselines, controls, and telemetry.

\begin{table}[t]
\centering
\caption{(A) Lean~v4.36.0 workloads. (B) Fault injection against audited, cache-free \code{lake}. Entries show false accepts/rejects, redos (r), and cutoff hits (h) for 24 warm runs. Table~\ref{tab:app_soundness} includes two additional cold controls.}
\label{tab:eval_workloads}
\label{tab:eval_equiv}
\scriptsize
\renewcommand{\arraystretch}{0.92}
\begin{minipage}[t]{0.575\linewidth}\vspace{0pt}
\setlength{\tabcolsep}{2.0pt}
\begin{tabularx}{\linewidth}{@{}lrrrX@{}}
\toprule
\textbf{A. Workload} & \textbf{Mods} & \textbf{LoC} & \textbf{Span $T_\infty$ (s)} & \textbf{Shape \& Modes} \\
\midrule
\code{putnam} & 671 & 214k & 31.0 & 671 roots (\code{\_stream}: 1/0.1\,s) \\
\code{grh\_compact} & 794 & $\sim$76k & 1,271$\to$348 & 51--55 chain (\code{-reb.}: 792 imp.) \\
\code{mathlib} & 8,713 & 2.38M & 176.3 & cold, mod.\ sys. (\code{-reb.}: 8.3k) \\
\code{tauceti} & 33,901 & $\sim$7.6M & 337$\to$227 & mod.\ sys. (\code{-reb.}: 4.9k imp.) \\
\code{grh\_original} & 175,188 & 17.4M & 857.2 & classic, wide (\code{-reb.}: 111k) \\
\bottomrule
\end{tabularx}
\end{minipage}\hfill
\begin{minipage}[t]{0.405\linewidth}\vspace{0pt}
\setlength{\tabcolsep}{1.8pt}
\begin{tabularx}{\linewidth}{@{}Xccc@{}}
\toprule
\textbf{B. Injected Fault} & \textbf{Stubs} & \textbf{Cutoff} & \textbf{Full} \\
\midrule
Wrong proof (stub OK) & 0/0 (0r) & 0/0 & 0/0 (0r) \\
\code{sorry} / bad axiom & 0/0 (0r) & 0/0 & 0/0 (0r) \\
\code{simp}/defeq attr.\ edit & 0/0 (3r) & 0/0 & 0/0 (3r) \\
Aux.\ decl.\ change & 0/0 (1r) & 0/0 & 0/0 (1r) \\
Proof-body edit (ctrl) & 0/0 (0r) & 0/0 (6h) & 0/0 (6h) \\
\bottomrule
\end{tabularx}
\end{minipage}
\end{table}

\subsection{Experimental Setup, Workloads, and Verdict Equivalence}
\label{sec:results:setup}

\para{Hardware, Controls, and Workloads}
We use exclusive Slurm nodes with two 96-core sockets, 768\,GB--1.5\,TB RAM, and local NVMe (XFS) unless marked NFSv4.1. We write \code{NxC} for $N$ nodes with $C$ cores each. We test seven configurations, omitting \code{1x48} and \code{1x96} for \code{grh\_original}. Table~\ref{tab:eval_workloads}A includes 671 PutnamBench solutions~\cite{putnambench}, Mathlib~\cite{mathlib} and TauCeti at v4.36.0, and two versions of the same proof ported to Lean~v4.36.0. The ports use Alp\"oge's original release~\cite{alpoge_rh,lean_rh_verification} and the compact edition from \code{lsernau/grh-lean}.

Baselines include default, tuned, and cached \code{lake}, FIFO \code{lean}, \code{turbo-lean}~\cite{turbolean}, \code{leancc}~\cite{leancc}, \code{DistriLake}, and Lakefleet.

\para{Timing and Auditing}
After staging dependencies, we time \system from backend arrival (\code{split.start}) to the audited verdict. This includes CAS packing and Raft commit but excludes client archiving and upload. Local baselines add a post-build \code{SeeleAudit} pass, except \code{turbo-lean -{}-audit}, which replays the full kernel closure itself. For default \code{lake} on \code{grh\_original}, we add the mean audit time (465.8\,s) for the same 175,188 artifacts under tuned \code{lake} and FIFO \code{lean}. Baseline core-seconds exclude separate audits. We sample at 1\,Hz and count cores at $\ge 50\%$ utilization as busy. After a cold build, we edit the first theorem in the most-imported module by inserting a no-op tactic.

\para{Verdict Equivalence and Strict Auditing (Table~\ref{tab:eval_workloads}B)}
We inject eight mutations into \code{M1} of an eight-module chain and test each in three warm-cache modes, with two cold controls (Table~\ref{tab:app_soundness}). An early bug allowed reuse before upstream checks finished. After we deferred reuse until those checks passed, all 26 runs matched audited \code{lake} at both project and module level. With cutoff enabled, benign edits retained \textbf{6/6} downstream hits.

\subsection{Cold Builds, Cluster Scaling, and Incremental Rebuilds}
\label{sec:results:main}

\begin{table}[t]
\centering
\caption{Cold builds on Lean~v4.36.0. Times in seconds are medians {\color{black!65}$\pm$ half the observed range} ($n=1$ if no spread is shown for a completed run). Speedups compare with default \code{lake} at matching core counts in A and \code{lake 1x192} in B. Table~\ref{tab:app_cold_matrix} gives sample sizes and extrema for \system, including the long tail on \code{tauceti 1x96} (885.2--1,412.2\,s, $n=3$). $^*$The \code{grh\_original} baseline uses one run and a 465.8\,s audit estimate (\S\ref{sec:results:setup}). The 57.5$\times$ speedup uses two \system runs on \code{4x192}. $^\dagger$\code{turbo-lean} fails in 0.1\,s on a dynamic \file{lakefile.lean}. $^\ddagger$Stalled on one core for $>$1.7\,h with no artifacts. $^\S$\code{DistriLake} v0.2.0 (\code{-{}-no-cost}) fails to parse \code{srcDir}. $^\|$A \file{.setup.json} race causes \code{ENOENT} after 141.1\,s on \code{4x48} and 29.7\,s on \code{4x192}. $^\P$Lakefleet times are the NFSv4.1 wall times in Table~\ref{tab:app_dist_ext}. Its four-node runs use \code{4x192} except on \code{tauceti} (\code{4x48}). Both \code{tauceti 1x192} runs timed out after 6\,h. The \code{grh\_original 4x192} run reached 0.56\% in 1\,h.}
\label{tab:eval_cold}
\scriptsize
\renewcommand{\arraystretch}{0.90}
\setlength{\tabcolsep}{1.5pt}
\setlength{\pmw}{2.95em}
\setlength{\spw}{2.10em}
\newcolumntype{Q}{>{\raggedleft\arraybackslash}p{1.00in}}
\begin{tabularx}{\linewidth}{@{}XQQQQQ@{}}
\toprule
\textbf{A. Single-Node Cold (s)} & \multicolumn{1}{c}{\textbf{\code{putnam}}} & \multicolumn{1}{c}{\textbf{\code{grh\_compact}}} & \multicolumn{1}{c}{\textbf{\code{mathlib}}} & \multicolumn{1}{c}{\textbf{\code{tauceti}}} & \multicolumn{1}{c}{\textbf{\code{grh\_original}}} \\
\midrule
\multicolumn{6}{@{}l@{}}{\emph{\code{1x48}}} \\
\code{lake} (default) & 214.1\pmval{19.4}\spnone & 2,125.7\pmval{2.6}\spnone & 463.7\pmval{1.6}\spnone & 2,587.8\pmval{2.3}\spnone & ---\pmnone\spnone \\
\code{lake} (tuned) & 177.3\pmval{0.2}\spgain{1.21} & 2,169.3\pmval{0.6}\sploss{0.98} & 583.5\pmval{1.3}\sploss{0.79} & 3,101.5\pmval{10.2}\sploss{0.83} & ---\pmnone\spnone \\
\code{lean} (FIFO) & 113.3\pmval{0.1}\spgain{1.89} & 2,113.8\pmval{1.3}\spgain{1.01} & 451.9\pmval{4.5}\spgain{1.03} & 2,258.7\pmval{66.8}\spgain{1.15} & ---\pmnone\spnone \\
\textbf{\system} & \textbf{51.9}\pmval{2.9}\spgain{4.13} & \textbf{473.8}\pmval{98.0}\spgain{4.49} & \textbf{318.4}\pmval{3.5}\spgain{1.46} & \textbf{1,445.3}\pmval{0.5}\spgain{1.79} & ---\pmnone\spnone \\
\midrule
\multicolumn{6}{@{}l@{}}{\emph{\code{1x96}}} \\
\code{lake} (default) & 222.0\pmval{3.7}\spnone & 2,093.2\pmval{2.0}\spnone & 440.4\pmval{5.2}\spnone & 3,067.7\pmval{11.8}\spnone & ---\pmnone\spnone \\
\code{lake} (tuned) & 131.3\pmval{1.1}\spgain{1.69} & 2,160.3\pmval{0.4}\sploss{0.97} & 392.6\pmval{0.7}\spgain{1.12} & 1,945.5\pmval{3.7}\spgain{1.58} & ---\pmnone\spnone \\
\code{lean} (FIFO) & 79.0\pmval{1.7}\spgain{2.81} & 2,090.5\pmval{1.9}\spneutral{1.00} & 402.1\pmval{3.1}\spgain{1.10} & 1,602.3\pmval{1.8}\spgain{1.91} & ---\pmnone\spnone \\
\textbf{\system} & \textbf{43.8}\pmval{3.4}\spgain{5.07} & \textbf{397.0}\pmval{0.6}\spgain{5.27} & \textbf{221.2}\pmval{1.8}\spgain{1.99} & \textbf{886.8}\pmval{263.5}\spgain{3.46} & ---\pmnone\spnone \\
\midrule
\multicolumn{6}{@{}l@{}}{\emph{\code{1x192}}} \\
\code{lake} (default) & 239.6\pmval{1.7}\spnone & 2,100.8\pmval{6.4}\spnone & 560.0\pmval{6.3}\spnone & 4,102.9\pmval{16.5}\spnone & 79,066.8\pmtag{$^*$}\spnone \\
\code{lake} (tuned) & 204.2\pmval{0.4}\spgain{1.17} & 2,161.0\pmval{0.9}\sploss{0.97} & 498.4\pmval{2.4}\spgain{1.12} & 3,381.0\pmval{5.6}\spgain{1.21} & 63,612.4\pmnone\spgain{1.24} \\
\code{lean} (FIFO) & 61.8\pmval{0.2}\spgain{3.88} & 2,089.7\pmval{0.5}\spgain{1.01} & 371.3\pmval{3.3}\spgain{1.51} & 1,201.5\pmval{9.1}\spgain{3.41} & 7,138.3\pmval{92.6}\spgain{11.1} \\
\code{turbo-lean}~\cite{turbolean} & 4,008.4\pmval{8.2}\sploss{0.06} & 5,822.6\pmval{13.4}\sploss{0.36} & fail$^\dagger$\pmnone\spnone & stall$^\ddagger$\pmnone\spnone & stall$^\ddagger$\pmnone\spnone \\
\code{turbo-lean -{}-audit} & 5,863.4\pmval{71.9}\sploss{0.04} & 7,740.9\pmval{25.6}\sploss{0.27} & fail$^\dagger$\pmnone\spnone & stall$^\ddagger$\pmnone\spnone & stall$^\ddagger$\pmnone\spnone \\
\code{Lakefleet} (NFSv4)$^\P$ & ---\pmnone\spnone & 9,662.4\pmnone\sploss{0.22} & ---\pmnone\spnone & $>$21.6k\pmnone\spnone & ---\pmnone\spnone \\
\code{DistriLake} & 88.1\pmval{0.1}\spgain{2.72} & 2,251.8\pmval{1.3}\sploss{0.93} & fail$^\S$\pmnone\spnone & 1,428.1\pmnone\spgain{2.87} & 18,825.1\pmnone\spgain{4.20} \\
\textbf{\system} & \textbf{35.1}\pmval{2.1}\spgain{6.82} & \textbf{351.7}\pmval{2.4}\spgain{5.97} & \textbf{184.0}\pmval{2.1}\spgain{3.04} & \textbf{523.2}\pmval{2.7}\spgain{7.84} & \textbf{4,135.1}\pmval{26.3}\spgain{19.1} \\
\bottomrule
\end{tabularx}

\vspace{4pt}
\begin{tabularx}{\linewidth}{@{}XQQQQQ@{}}
\toprule
\textbf{B. Cold Scaling (s)} & \multicolumn{1}{c}{\textbf{\code{putnam}}} & \multicolumn{1}{c}{\textbf{\code{grh\_compact}}} & \multicolumn{1}{c}{\textbf{\code{mathlib}}} & \multicolumn{1}{c}{\textbf{\code{tauceti}}} & \multicolumn{1}{c}{\textbf{\code{grh\_original}}} \\
\midrule
\code{lake} (\code{1x192}) & 239.6\pmval{1.7}\spnone & 2,100.8\pmval{6.4}\spnone & 560.0\pmval{6.3}\spnone & 4,102.9\pmval{16.5}\spnone & 79,066.8\pmtag{$^*$}\spnone \\
\code{1x48} & 51.9\pmval{2.9}\spgain{4.62} & 473.8\pmval{98.0}\spgain{4.43} & 318.4\pmval{3.5}\spgain{1.76} & 1,445.3\pmval{0.5}\spgain{2.84} & ---\pmnone\spnone \\
\code{1x96} & 43.8\pmval{3.4}\spgain{5.47} & 397.0\pmval{0.6}\spgain{5.29} & 221.2\pmval{1.8}\spgain{2.53} & 886.8\pmval{263.5}\spgain{4.63} & ---\pmnone\spnone \\
\code{1x192} & 35.1\pmval{2.1}\spgain{6.82} & 351.7\pmval{2.4}\spgain{5.97} & 184.0\pmval{2.1}\spgain{3.04} & 523.2\pmval{2.7}\spgain{7.84} & 4,135.1\pmval{26.3}\spgain{19.1} \\
\code{2x96} & 34.7\pmval{1.9}\spgain{6.91} & 347.0\pmval{1.9}\spgain{6.05} & 169.3\pmval{0.7}\spgain{3.31} & 487.0\pmval{5.2}\spgain{8.43} & 3,928.5\pmval{20.9}\spgain{20.1} \\
\code{4x48} & 32.0\pmval{1.2}\spgain{7.48} & \textbf{344.1}\pmval{0.9}\spgain{6.11} & 159.4\pmval{2.8}\spgain{3.51} & 424.9\pmval{1.6}\spgain{9.66} & 3,483.0\pmval{6.6}\spgain{22.7} \\
\code{2x192} & \textbf{28.5}\pmval{0.9}\spgain{8.40} & 350.5\pmval{2.1}\spgain{5.99} & 164.1\pmval{0.7}\spgain{3.41} & 332.7\pmval{2.9}\spgain{12.3} & 2,247.9\pmval{5.4}\spgain{35.2} \\
\code{4x192} & \textbf{28.5}\pmval{1.1}\spgain{8.40} & 346.4\pmval{2.3}\spgain{6.06} & \textbf{156.1}\pmval{0.6}\spgain{3.59} & \textbf{297.1}\pmval{3.4}\spgain{13.8} & \textbf{1,375.4}\pmval{25.8}\spgain{57.5} \\
\specialrule{0.25pt}{1.5pt}{1.5pt}
\code{Lakefleet 4x} (NFSv4)$^\P$ & ---\pmnone\spnone & 4,771.2\pmval{636.0}\sploss{0.44} & ---\pmnone\spnone & 12,147.5\pmval{1,189.5}\sploss{0.34} & $>$3.6k\pmnone\spnone \\
\code{DistriLake 4x48} & 75.2\pmval{0.1}\spgain{3.18} & 2,204.3\pmval{8.3}\sploss{0.95} & fail$^\S$\pmnone\spnone & fail$^\|$\pmnone\spnone & 13,689.0\pmnone\spgain{5.78} \\
\code{DistriLake 2x192} & 68.1\pmval{0.8}\spgain{3.52} & ---\pmnone\spnone & fail$^\S$\pmnone\spnone & ---\pmnone\spnone & ---\pmnone\spnone \\
\code{DistriLake 4x192} & 60.6\pmval{1.5}\spgain{3.95} & 2,241.5\pmval{2.5}\sploss{0.94} & fail$^\S$\pmnone\spnone & fail$^\|$\pmnone\spnone & 5,386.3\pmnone\spgain{14.7} \\
\bottomrule
\end{tabularx}
\end{table}

\para{Cold Builds and Cluster Scaling (Figure~\ref{fig:eval_cpu}a--c; Table~\ref{tab:eval_cold}A--B)}
With 192 cores per node, \system speeds up cold builds over single-node \code{lake} by 3.0--19.1$\times$ on one node and 3.6--57.5$\times$ on four. On one node, \code{lake} uses 1.16--20.9$\times$ as many core-seconds as \system.
Default \code{lake} takes longer on 192 cores than on 48 for \code{putnam}, \code{mathlib}, and \code{tauceti} because of $O(M^2)$ setup and thread oversubscription. Tuning \code{lake} or switching to FIFO \code{lean} reduces orchestration costs. Long proof chains on \code{grh\_compact} and repeated imports on \code{putnam} still limit performance.
With packed imports on wide graphs and NUMA-isolated stubs on deep chains, \system beats FIFO \code{lean} by 1.73--5.94$\times$ on \code{1x192}.
Table~\ref{tab:eval_cold}B covers 33 workload--configuration pairs. At 192 cores in total, four 48-core nodes cut build time by 2--19\% over one node. They provide four times the NVMe bandwidth and turbo speeds up to 4.15\,GHz.

On \code{grh\_original}, scaling \system from one to four 192-core nodes cuts build time from 68.9 to 22.9 minutes (3.01$\times$, 75.2\% efficiency, no lost jobs). Against single-node \code{lake} (22.0\,h), the four-node speedup is 57.5$\times$.

\begin{samepage}
On \code{1x192}, \code{turbo-lean} with its optional \code{-{}-audit} flag disabled takes 16.6$\times$ as long as \system for a cold build of \code{grh\_compact} and 114$\times$ as long for \code{putnam}. Profiling shows that staging, hashing the upstream closure, and materializing outputs run largely on one core, even with a full cache.
\par\end{samepage}

\para{Shared Storage and Distributed Builds}
Moving \code{lake} from local NVMe to shared NFSv4.1 slows completed builds by 1.97--2.55$\times$ (Table~\ref{tab:app_dist_ext}). On \code{grh\_original}, the NFS run exceeds 48\,h. Lakefleet's coordinator reaches 1.3\,TB RSS and finishes less than 1\% of that project in an hour. On \code{tauceti}, Lakefleet takes 28.6$\times$ as long as \system when both use \code{4x48}. \code{DistriLake} uses local storage but encounters a parser failure on \code{mathlib} and staging races on \code{tauceti}. Completed \code{DistriLake} runs take 2.1--6.5$\times$ as long as \system, which stores artifacts locally and transfers them directly between workers.

\input{figures/fig_eval_cpu}

\begin{table}[t]
\centering
\caption{Incremental builds on Lean~v4.36.0 (\S\ref{sec:results:setup}). Median seconds {\color{black!65}$\pm$ half the observed range}. Completed runs without a spread have $n=1$. Speedups compare with audited \code{lake} in the same mode in A and with the \code{lake 1x192} edit in B. Displayed times are rounded to 0.1\,s. $^\dagger$\code{turbo-lean} fails on a dynamic \file{lakefile.lean}. $^\ddagger$Stalled on one core for $>$1.7\,h. $^\P$\code{DistriLake} fails on \code{mathlib}, clean restores on \code{tauceti}, and the indicated multi-node edits. $^\S$Standalone \code{lake} rebuild plus estimated 465.8\,s audit (Table~\ref{tab:app_rebuild}).}
\label{tab:eval_incr}
\label{tab:eval_rebuild}
\scriptsize
\renewcommand{\arraystretch}{0.88}
\setlength{\tabcolsep}{1.5pt}
\setlength{\pmw}{2.95em}
\setlength{\spw}{2.10em}
\newcolumntype{Q}{>{\raggedleft\arraybackslash}p{1.00in}}
\begin{tabularx}{\linewidth}{@{}XQQQQQ@{}}
\toprule
\textbf{A. Single-Node Incr. (s)} & \multicolumn{1}{c}{\textbf{\code{putnam}}} & \multicolumn{1}{c}{\textbf{\code{grh\_compact}}} & \multicolumn{1}{c}{\textbf{\code{mathlib}}} & \multicolumn{1}{c}{\textbf{\code{tauceti}}} & \multicolumn{1}{c}{\textbf{\code{grh\_original}}} \\
\midrule
\multicolumn{6}{@{}l@{}}{\emph{Clean-worktree restore}} \\
\code{lake} & 232.9\pmval{2.6}\spnone & 2,099.6\pmval{5.8}\spnone & 554.4\pmval{2.3}\spnone & 4,155.6\pmval{22.0}\spnone & ---\pmnone\spnone \\
\code{lake} (cache) & 7.3\pmval{0.1}\spgain{31.8} & 15.1\pmval{0.1}\spgain{139} & 31.3\pmval{1.0}\spgain{17.7} & 105.2\pmval{0.3}\spgain{39.5} & ---\pmnone\spnone \\
\code{leancc}~\cite{leancc} & 206.1\pmval{1.7}\spgain{1.13} & 115.0\pmval{2.0}\spgain{18.3} & 502.0\pmval{2.7}\spgain{1.10} & 4,130.9\pmval{125.2}\spgain{1.01} & ---\pmnone\spnone \\
\code{turbo-lean} & 4,063.1\pmval{23.1}\sploss{0.06} & 4,053.0\pmval{34.4}\sploss{0.52} & fail$^\dagger$\pmnone\spnone & stall$^\ddagger$\pmnone\spnone & stall$^\ddagger$\pmnone\spnone \\
\code{turbo-lean -{}-audit} & 4,970.1\pmval{38.4}\sploss{0.05} & 5,040.1\pmval{19.8}\sploss{0.42} & fail$^\dagger$\pmnone\spnone & stall$^\ddagger$\pmnone\spnone & stall$^\ddagger$\pmnone\spnone \\
\code{DistriLake} & 88.7\pmval{0.5}\spgain{2.63} & 2,234.9\pmnone\sploss{0.94} & fail$^\P$\pmnone\spnone & fail$^\P$\pmnone\spnone & ---\pmnone\spnone \\
\textbf{\system} & \textbf{0.1}\pmval{0.0}\spgain{1.7k} & \textbf{0.1}\pmval{0.0}\spgain{15k} & \textbf{1.4}\pmval{0.0}\spgain{388} & \textbf{5.5}\pmval{0.0}\spgain{749} & \textbf{52.9}\pmval{1.9}\spnone \\
\midrule
\multicolumn{6}{@{}l@{}}{\emph{1-proof no-op edit}} \\
\code{lake} & 10.8\pmval{0.4}\spnone & 2,093.7\pmval{3.9}\spnone & 30.5\pmval{1.1}\spnone & 105.2\pmval{2.3}\spnone & 55,644.8\pmtag{$^\S$}\spnone \\
\code{lake} (cache) & 10.6\pmval{0.3}\spgain{1.02} & 2,094.2\pmval{2.2}\spneutral{1.00} & 30.7\pmval{0.2}\sploss{0.99} & 104.1\pmval{0.4}\spgain{1.01} & ---\pmnone\spnone \\
\code{leancc}~\cite{leancc} & 10.6\pmval{0.4}\spgain{1.02} & 2,104.8\pmval{5.5}\sploss{0.99} & 31.4\pmval{0.1}\sploss{0.97} & 107.8\pmval{0.4}\sploss{0.98} & ---\pmnone\spnone \\
\code{turbo-lean} & 3,868.2\pmval{31.3}\sploss{<.01} & 5,784.3\pmval{32.3}\sploss{0.36} & fail$^\dagger$\pmnone\spnone & stall$^\ddagger$\pmnone\spnone & stall$^\ddagger$\pmnone\spnone \\
\code{turbo-lean -{}-audit} & 4,781.5\pmval{3.9}\sploss{<.01} & 5,489.6\pmval{20.6}\sploss{0.38} & fail$^\dagger$\pmnone\spnone & stall$^\ddagger$\pmnone\spnone & stall$^\ddagger$\pmnone\spnone \\
\code{DistriLake} & 12.1\pmval{0.6}\sploss{0.89} & 2,237.3\pmval{3.7}\sploss{0.94} & fail$^\P$\pmnone\spnone & 429.7\pmnone\sploss{0.24} & ---\pmnone\spnone \\
\textbf{\system} & \textbf{1.7}\pmval{0.0}\spgain{6.35} & \textbf{1.0}\pmval{0.1}\spgain{2.1k} & \textbf{4.2}\pmval{0.1}\spgain{7.31} & \textbf{7.1}\pmval{0.0}\spgain{14.8} & \textbf{314.9}\pmval{23.6}\spgain{177} \\
\midrule
\multicolumn{6}{@{}l@{}}{\emph{Revert to saved proof}} \\
\code{lake} & 10.9\pmval{0.1}\spnone & 2,091.1\pmval{0.2}\spnone & 30.6\pmval{0.3}\spnone & 103.5\pmval{0.4}\spnone & ---\pmnone\spnone \\
\code{lake} (cache) & 6.6\pmval{0.2}\spgain{1.66} & 14.7\pmval{0.3}\spgain{142} & 27.8\pmval{0.1}\spgain{1.10} & 103.1\pmval{0.3}\spneutral{1.00} & ---\pmnone\spnone \\
\code{leancc}~\cite{leancc} & 6.8\pmval{0.1}\spgain{1.60} & 117.2\pmval{0.5}\spgain{17.8} & 29.1\pmval{0.9}\spgain{1.05} & 107.2\pmval{0.0}\sploss{0.97} & ---\pmnone\spnone \\
\code{turbo-lean} & 3,898.9\pmval{28.0}\sploss{<.01} & 3,828.6\pmval{21.1}\sploss{0.55} & fail$^\dagger$\pmnone\spnone & stall$^\ddagger$\pmnone\spnone & stall$^\ddagger$\pmnone\spnone \\
\code{turbo-lean -{}-audit} & 4,743.0\pmval{15.5}\sploss{<.01} & 4,897.5\pmval{49.2}\sploss{0.43} & fail$^\dagger$\pmnone\spnone & stall$^\ddagger$\pmnone\spnone & stall$^\ddagger$\pmnone\spnone \\
\code{DistriLake} & 11.9\pmval{0.3}\sploss{0.92} & 2,231.7\pmval{1.7}\sploss{0.94} & fail$^\P$\pmnone\spnone & 417.3\pmnone\sploss{0.25} & ---\pmnone\spnone \\
\textbf{\system} & \textbf{0.1}\pmval{0.0}\spgain{83.5} & \textbf{0.1}\pmval{0.0}\spgain{15k} & \textbf{1.5}\pmval{0.1}\spgain{20.4} & \textbf{5.8}\pmval{0.1}\spgain{17.8} & \textbf{56.4}\pmval{1.1}\spnone \\
\bottomrule
\end{tabularx}

\vspace{4pt}
\begin{tabularx}{\linewidth}{@{}XQQQQQ@{}}
\toprule
\textbf{B. 1-Proof Scaling (s)} & \multicolumn{1}{c}{\textbf{\code{putnam}}} & \multicolumn{1}{c}{\textbf{\code{grh\_compact}}} & \multicolumn{1}{c}{\textbf{\code{mathlib}}} & \multicolumn{1}{c}{\textbf{\code{tauceti}}} & \multicolumn{1}{c}{\textbf{\code{grh\_original}}} \\
\midrule
\code{lake} (\code{1x192}) & 10.8\pmval{0.4}\spnone & 2,093.7\pmval{3.9}\spnone & 30.5\pmval{1.1}\spnone & 105.2\pmval{2.3}\spnone & 55,644.8\pmtag{$^\S$}\spnone \\
\code{1x48} & \textbf{1.6}\pmval{0.0}\spgain{6.71} & \textbf{0.9}\pmval{0.0}\spgain{2.2k} & \textbf{3.8}\pmval{0.1}\spgain{8.13} & 6.5\pmval{0.3}\spgain{16.3} & ---\pmnone\spnone \\
\code{1x96} & 1.6\pmval{0.0}\spgain{6.63} & 1.0\pmval{0.0}\spgain{2.1k} & 3.8\pmval{0.1}\spgain{7.94} & 6.5\pmval{2.4}\spgain{16.2} & ---\pmnone\spnone \\
\code{1x192} & 1.7\pmval{0.0}\spgain{6.35} & 1.0\pmval{0.1}\spgain{2.1k} & 4.2\pmval{0.1}\spgain{7.31} & 7.1\pmval{0.0}\spgain{14.8} & 314.9\pmval{23.6}\spgain{177} \\
\code{2x96} & 1.6\pmval{0.0}\spgain{6.63} & \textbf{0.9}\pmval{0.0}\spgain{2.2k} & 4.0\pmval{0.1}\spgain{7.66} & 7.6\pmval{2.8}\spgain{13.8} & 253.3\pmval{125.0}\spgain{220} \\
\code{4x48} & 1.6\pmval{0.0}\spgain{6.63} & 1.0\pmval{0.0}\spgain{2.2k} & 4.0\pmval{0.1}\spgain{7.70} & \textbf{6.2}\pmval{2.3}\spgain{16.9} & \textbf{123.3}\pmval{118.3}\spgain{451} \\
\code{2x192} & 1.7\pmval{0.1}\spgain{6.35} & 1.0\pmval{0.0}\spgain{2.1k} & 4.1\pmval{0.4}\spgain{7.40} & 9.2\pmval{5.7}\spgain{11.4} & 298.5\pmval{118.8}\spgain{186} \\
\code{4x192} & 1.7\pmval{0.0}\spgain{6.39} & 1.1\pmval{0.0}\spgain{1.9k} & 4.3\pmval{0.1}\spgain{7.04} & 7.3\pmval{4.9}\spgain{14.4} & 137.1\pmval{101.2}\spgain{406} \\
\specialrule{0.25pt}{1.5pt}{1.5pt}
\code{DistriLake 4x48} & 12.0\pmval{0.1}\sploss{0.90} & fail$^\P$\pmnone\spnone & fail$^\P$\pmnone\spnone & fail$^\P$\pmnone\spnone & ---\pmnone\spnone \\
\code{DistriLake 4x192} & 12.1\pmval{0.2}\sploss{0.89} & fail$^\P$\pmnone\spnone & fail$^\P$\pmnone\spnone & fail$^\P$\pmnone\spnone & fail$^\P$\pmnone\spnone \\
\bottomrule
\end{tabularx}
\end{table}

\para{Incremental Builds and Local Content-Addressed Caching (Figure~\ref{fig:eval_cpu}d--e; Table~\ref{tab:eval_incr}A--B)}
Local caches speed up restores to a clean working tree. Lake still pays for setup and a post-build audit, and \code{leancc} must process modules marked \code{bypass\_io} (Table~\ref{tab:app_local_cache}). \system restores audited workspaces \textbf{19--108$\times$} faster than \code{lake} (cache) and \textbf{351--1,472$\times$} faster than \code{leancc}.

On \code{grh\_compact}, \code{lake} (cache) and \code{leancc} rebuild 792 importers after a proof edit, taking 2,094.2 and 2,104.8\,s. Reverting the edit takes 14.7 and 117.2\,s, respectively. On \code{grh\_original}, default \code{lake} rebuilds 111,375 importers. We report no cache-baseline results for this project.

\begin{samepage}
With a warm daemon, \system avoids both classic cascades. Over audited \code{lake 1x192}, single-proof edits are up to 2,204$\times$ faster on \code{grh\_compact} and 6.4--16.9$\times$ faster on the three non-GRH projects (Table~\ref{tab:eval_incr}B).
\par\end{samepage}

In separate standalone tests against raw \code{lake} build time (Table~\ref{tab:app_rebuild}), \system speeds up edits by 109--121$\times$ on the two classic projects. The module system already limits rebuilds on the other two projects tested. \system speeds up \code{mathlib} by 1.25$\times$ but takes 14.6\,s on \code{tauceti} versus 11.5\,s for \code{lake}.

\section{Analysis}
\label{sec:analysis}

\subsection{Ablations and Multi-Resource Verification Roofline}
\label{sec:analysis:ablations}

\begin{table}[t]
\centering
\caption{Ablations and verification roofline. (A) Cumulative gains on \code{grh\_compact} (\code{1x192}) and a separate leave-one-out (LOO) study on \code{grh\_original} (\code{4x192}, same commit) against single-node baselines. (B1--B2) Single-node LOO, the interleaved $2\times 2$ study on \code{putnam}, and the effect of enabling the native runtime on three larger projects. The native LOO and $2\times 2$ tests use identical builds. $^*$ marks unmodified \code{lean}. The flag \code{-{}-ablate -zygote\_all} controls Tier~3 header snapshots. (C) Busy cores, stubs, roofline attainment $\eta_{\mathrm{roof}}$, and four-node telemetry.}
\label{tab:eval_abl}
\scriptsize
\renewcommand{\arraystretch}{0.86}
\setlength{\tabcolsep}{2.2pt}
\begin{tabularx}{\linewidth}{@{}lcrrcrX@{}}
\toprule
\textbf{A. Cumulative and Four-Node Ablations} & \textbf{Topo.} & \textbf{Wall Time} & \textbf{Step / $\Delta$} & \textbf{vs.\ \code{lake}} & \textbf{Core-s} & \textbf{Primary Effect / NVMe Writes} \\
\midrule
\multicolumn{7}{@{}l@{}}{\emph{Layer I: Single-node cumulative ablation on \code{grh\_compact} (\code{1x192}, 0 redo)}} \\
0. \code{lake build} (v4.36.0 baseline) & \code{1x192} & 2,099.8\,s & --- & 1.0$\times$ & 20.3k & Serial deep chain \& Lake setup overhead \\
0b. \code{lean} (FIFO, no Lake) & \code{1x192} & 2,089.7\,s & --- & 1.0$\times$ & 20.1k & Official \code{lean} ref.\ (no Lake, chain-bound) \\
1. + Native Runtime \& Packed Imports & \code{1x192} & 1,002.0\,s & 2.10$\times$ & 2.1$\times$ & 11.5k & PGO/BOLT + AOT meta + single-\code{mmap} pack \\
2. + Speculative Stubs \& Iface Norm. & \code{1x192} & 363.5\,s & 2.76$\times$ & 5.8$\times$ & 15.2k & 649 stubs break 51-deep chain (0 redo) \\
3. + Persistent Audit/Iface Pools & \code{1x192} & 361.7\,s & 1.00$\times$ & 5.8$\times$ & 15.2k & Native \code{-{}-serve} avoids per-module spawns \\
4. + Critical-Path Sched.\ \& NUMA Split & \code{1x192} & 353.3\,s & 1.02$\times$ & 5.9$\times$ & 17.4k & Socket-0 stub chain + critical-path priority \\
5. + RAM-First Hardlink Cache & \code{1x192} & \textbf{352.1\,s} & 1.00$\times$ & \textbf{6.0$\times$} & 17.3k & 6--7\,GB here, avoids NVMe saturation at scale \\
\midrule
\multicolumn{7}{@{}l@{}}{\emph{Layer II: 4-node LOO ablation on \code{grh\_original} (\code{4x192})}} \\
0/0b. \code{lake} / \code{lean} (FIFO) refs & \code{1x192} & 1,318 / 119\,m & --- & 1.0 / 11.1$\times$ & 14.7 / 1.04M & Single-node baselines (Table~\ref{tab:eval_cold}A) \\
\code{-all}$^*$ (\system sched.\ alone) & \code{4x192} & 2,604.8\,s (43.4\,m) & +85.8\% & 30.4$\times$ & 0.99M & Official \code{lean} DAG (0 stubs; 292\,GB net; e2e) \\
\code{-native} (no PGO/BOLT/packs) & \code{4x192} & 2,284.5\,s (38.1\,m) & +62.9\% & 34.6$\times$ & 1.33M & 422.5\,GB NVMe W; 1.75$\times$ core-s vs.\ Full \\
\code{-ram\_first} (\code{NO\_MEMCACHE=1}) & \code{4x192} & 1,417.3\,s (23.6\,m) & +1.1\% & 55.8$\times$ & 0.71M & \textbf{765.2\,GB} NVMe W (\textbf{1.76$\times$} writes vs.\ Full) \\
\code{-sched\_minstub} (no crit./MinStub) & \code{4x192} & 1,907.7\,s (31.8\,m) & +36.0\% & 41.5$\times$ & 0.91M & 400.5\,GB NVMe W; straggler tail growth \\
\code{-stubs} (no speculation) & \code{4x192} & 1,585.0\,s (26.4\,m) & +13.0\% & 49.9$\times$ & 0.59M & 515.5\,GB NVMe W; deeper critical chain \\
\textbf{Full (\code{all})} & \code{4x192} & \textbf{1,402.3\,s} (23.4\,m) & ref. & \textbf{56.4$\times$} & 0.76M & \textbf{434.5\,GB} NVMe W; 0 redo, 0 lost jobs \\
\bottomrule
\end{tabularx}

\vspace{3pt}
\begin{minipage}[t]{0.475\linewidth}\vspace{0pt}
\setlength{\tabcolsep}{1.5pt}
\begin{tabularx}{\linewidth}{@{}>{\raggedright\arraybackslash}Xrr@{}}
\toprule
\textbf{B1. \code{grh\_compact} LOO (\code{1x192})} & \textbf{Core-s / Stubs} & \textbf{Wall (s)} \\
\midrule
\code{lake} / \code{lean} (FIFO) refs & 20.3 / 20.1k (0s) & 2,100 / 2,090 \\
\system bare (\code{-all}$^*$) & --- (0 stubs) & 2,080.5 \\
Native \code{-native} (no packs) & 27.4k (651s, 0r) & 805.7 \\
Native \code{-ram\_first} (\code{NO\_MEMCACHE}) & 17.4k (649s, 0r) & 353.3 \\
Native \code{-sched\_minstub} & 15.2k (773s, 0r) & 364.0 \\
Native \code{-stubs} (no spec.) & 11.9k (0 stubs) & 954.7 \\
\textbf{Native Full (\code{all})} & 17.3k (649s, 0r) & \textbf{352.1} \\
\bottomrule
\end{tabularx}
\end{minipage}\hfill
\begin{minipage}[t]{0.505\linewidth}\vspace{0pt}
\setlength{\tabcolsep}{1.4pt}
\begin{tabularx}{\linewidth}{@{}>{\raggedright\arraybackslash}Xrr@{}}
\toprule
\textbf{B2. \code{putnam} $2\times 2$ \& Repos} & \textbf{Core-s} & \textbf{Wall (s)} \\
\midrule
Official$^*$ (base/hdr/par/both) & 4.6/3.5/4.7/3.6k & 72/62/62/54 \\
\code{lean} (FIFO, \code{putnam}) & 4.70k & 61.8 \\
Native \code{off\_off} (32.3--37.1) & 2.64k & \textbf{32.6} \\
Native \code{zyg\_only} (33.1--36.0) & 2.64k & 33.1 \\
Native \code{par\_only} / \code{both\_on} & 2.72k / 2.70k & 36.5 / 36.8 \\
\code{mathlib} (\code{-native}$\to$full) & 20.8k$\to$\textbf{14.2k} & 298$\to$\textbf{183} \\
\code{tauceti} / \code{grh\_original} & 116$\to$81k / 1.7$\to$0.7M & 1.2k$\to$499 / 12$\to$4.2k \\
\bottomrule
\end{tabularx}
\end{minipage}

\vspace{3pt}
\setlength{\tabcolsep}{2.2pt}
\begin{tabularx}{\linewidth}{@{}lrrrrX@{}}
\toprule
\textbf{C. Roofline \& Telemetry} & \textbf{Busy Cores (1x)} & \textbf{Stubs (Redo)} & \textbf{$\eta_{\mathrm{roof}}$ (lake$\to$1x / 4x)} & \textbf{4-Node Core-s / Net} & \textbf{Scaling, Disk \& Memory Notes} \\
\midrule
\code{putnam} & 148.6 $\to$ 82.5 & 0 (0) & 13.3 $\to$ \textbf{93.5\%} / --- & --- & 12.9$\times$ CPU cut; \code{2x192} trims tail 35.1$\to$28.5\,s \\
\code{grh\_compact} & 8.7 $\to$ \textbf{47.2} & 649 (0) & 16.7 $\to$ \textbf{98.6\%} / --- & \textbf{13.5k} \,|\, \textbf{1.8\,GB} & 5.4$\times$ util.; 179.6\,s stubs; 188.5\,s crit.\ mod. \\
\code{mathlib} & 71.2 $\to$ 79.2 & 1 (0) & 32.2 $\to$ \textbf{96.1\%} / --- & --- & 3.09$\times$ CPU cut; \code{1x96} beats 192c \code{lake} 2.53$\times$ \\
\code{tauceti} & 168.6 $\to$ 167.0 & 501 (0) & 10.6 $\to$ \textbf{84.6\%} / 75.7\% & \textbf{75.1k} \,|\, \textbf{40.6\,GB} & 7.67$\times$ CPU cut; 270 eff.\ cores (span floor) \\
\code{grh\_original} & 189.8 $\to$ 168.4 & 96,578 (0) & 4.7 $\to$ \textbf{87.6\%} / 67.1\% & \textbf{752k} \,|\, \textbf{212\,GB} & 92.0\%/75.2\% eff.; 515c; $\le$23\% RAM; 13.1\% net \\
\bottomrule
\end{tabularx}
\end{table}

\para{Ablations (Figure~\ref{fig:eval_cpu}f and Table~\ref{tab:eval_abl}A--B)}
On \code{grh\_compact 1x192}, the native runtime gives a 2.1$\times$ speedup over \code{lake}. Stubs break the 51-module chain with no redos (5.8$\times$). The full system reaches \textbf{6.0$\times$}.

On \code{grh\_original}, we use a separate four-node run (1,402.3\,s, \textbf{56.4$\times$} over single-node \code{lake}). Disabling the native runtime adds 62.9\% to wall time (1.75$\times$ the CPU work). Disabling critical-path and MinStub scheduling adds 36.0\% and removing stubs adds 13.0\% to wall time. Without RAM caching, NVMe writes rise by 76\%.

\begin{samepage}
The benefit of subgoal parallelism depends on the runtime and available cores. On \code{putnam} with official Lean, header snapshots and subgoal parallelism together cut wall time from 72 to 54\,s (Table~\ref{tab:eval_abl}B2). In the native runtime, packed images replace header snapshots. On the 192-core \code{putnam} workload, forking subgoals adds about 2.5--2.8\% CPU work and 11--12\% wall time. In separate profiles of two costly \code{grh\_original} modules, the native runtime cuts latency from 7.9 to 4.9\,s and from 7.7 to 4.1\,s, reducing peak RSS by 24\%.
\par\end{samepage}

\para{Multi-Resource Verification Roofline (Figure~\ref{fig:eval_cpu}g; Table~\ref{tab:eval_abl}C)}
For $N$ nodes with $C$ cores each, four constraints bound build time~\mbox{\cite{roofline,cilk}}. Let $W_1$ denote useful CPU work and $T_\infty(G)$ the span after speculation. Their ratio $\Pi(G)=W_1/T_\infty(G)$ gives the available parallelism. The compute and span bounds are $T_{\mathrm{cpu}}=W_1/(NC\phi(C))$ and $T_{\mathrm{span}}=T_\infty(G)/\phi(C)$. The clock factor $\phi(C)$ is 1.00 at 192 cores (3.4\,GHz) and 1.22 at 48 cores (4.15\,GHz). We divide disk and network traffic by aggregate bandwidth to obtain $T_{\mathrm{disk}}^{\mathrm{eff}}=V_{\mathrm{disk}}/(N B_{\mathrm{disk}}^{\mathrm{eff}})$ and $T_{\mathrm{net}}=V_{\mathrm{net}}/(N B_{\mathrm{net}})$, where $B_{\mathrm{disk}}^{\mathrm{eff}}\approx136$\,MB/s and $B_{\mathrm{net}}=10$\,Gbps. The lower bound on build time is
\[
T^*=\max(T_{\mathrm{cpu}},T_{\mathrm{span}},T_{\mathrm{disk}}^{\mathrm{eff}},T_{\mathrm{net}}).
\]
Roofline attainment $\eta_{\mathrm{roof}}$ is the ratio of effective throughput to the throughput bound. On \code{1x192}, it rises from 4.7--32.2\% for \code{lake} to \textbf{84.6--98.6\%} for \system. At 768 cores, \code{tauceti} approaches its span limit, while \code{grh\_original} still offers parallelism of about 819. Four-node runs use at most 23\% of RAM and 19.7\% of network capacity at p95.

\subsection{Failover, Unmodified Lean Projects, and Distributed I/O}
\label{sec:analysis:sys}

\para{Raft Throughput and Live Failover (Table~\ref{tab:eval_sys}A)}
With two-level group commit, SQLite write-ahead logging, and a 100\,B/module index, the Leader sustains \textbf{18,709 verdicts/s} on 0.54 cores. A fourth Manager catches up in 7.98\,s.

We stream 80 workspaces through three Managers and two Workers, keeping six requests in flight. In separate runs, we send \code{SIGKILL} to the Leader and to an active Worker. After the Leader fails, the first verdict arrives in 13.63\,s. After the Worker fails, the six in-flight requests recover in 0.82--1.19\,s. Both runs match \textbf{80/80} reference verdicts with no lost results (Appendix~\ref{app:raft}).

\para{Unmodified Lean Projects (Table~\ref{tab:eval_sys}B)}
On unmodified \code{PhysLean}, \system compiles 2.05--2.10$\times$ faster than \code{lake}. The \code{lake} baseline omits the axiom audit. All 773 modules compile. \system's strict audit accepts 771 and flags the module that uses \code{native\_decide} and the root that imports it (Table~\ref{tab:app_upstream}). \code{Aesop} and \code{Batteries} fall back to Lake. The audit accepts \code{Aesop} and flags two meta-DSL declarations in \code{Batteries}.

\para{Distributed I/O (Table~\ref{tab:eval_sys}C)}
On \code{tauceti 2x192}, disabling RAM caching increases disk writes by 38.1\% and mean remote staging time by a factor of 2.65. In the second round, caching reduces peak dirty pages from 17.3 to 6.0\,GB and p95 I/O pressure (PSI) from 33.1\% to 1.0\% (Table~\ref{tab:app_tel_full}).

On \code{grh\_original 4x192}, RAM caching eliminates 47 NVMe failures, but I/O pressure remains high (39.1\%, up from 36.5\%). After we prune prefetches and adjust garbage collection and GIL handling, network traffic falls from 344.1 to 213.1\,GB and I/O pressure drops to \textbf{4.9\%}. This optimization run takes 1,361.8\,s (58.1$\times$ over \code{lake}, Table~\ref{tab:app_io_grh}).

\begin{table}[t]
\centering
\caption{(A) Raft throughput for one million verdicts and live failover with 80 workspaces and six concurrent requests. Fractions give final verdicts matching the reference. (B) Compilation times for unmodified Lean~v4.36.0 projects. The \code{lake} baseline omits the axiom audit (Table~\ref{tab:app_upstream}). (C) RAM caching and distributed I/O. DW denotes disk writes, \code{du} disk utilization, and PSI I/O pressure (Tables~\ref{tab:app_ram_tauceti}--\ref{tab:app_io_grh}).}
\label{tab:eval_sys}
\scriptsize
\renewcommand{\arraystretch}{0.89}
\begin{minipage}[t]{0.475\linewidth}\vspace{0pt}
\setlength{\tabcolsep}{1.8pt}
\begin{tabularx}{\linewidth}{@{}Xl@{}}
\toprule
\textbf{A. Raft, Scale \&} & \textbf{Measured Value} \\
\textbf{Live Failover} & \textbf{(3 Mgrs, 2 Workers)} \\
\midrule
Verdicts / Raft log & 1M in 53.5\,s (\textbf{18,709/s}, 501 entries) \\
Leader CPU / RSS & \textbf{0.54 cores} / 808\,MiB \\
Snap / 4th-Mgr join & 1.85\,s (269\,MiB) / \textbf{7.98\,s} \\
Leader \code{SIGKILL} & 8.14\,s election / \textbf{13.63\,s} first verdict (80/80) \\
Worker \code{SIGKILL} & 17\,ms detection / \textbf{0.82--1.19\,s} recovery (80/80) \\
\bottomrule
\end{tabularx}
\end{minipage}\hfill
\begin{minipage}[t]{0.505\linewidth}\vspace{0pt}
\setlength{\tabcolsep}{1.8pt}
\begin{tabularx}{\linewidth}{@{}Xrrrr@{}}
\toprule
\textbf{B. Upstream Repo} & \textbf{Dispatch} & \textbf{\code{lake}} & \textbf{\system} & \textbf{Gain} \\
\textbf{(Unmodified)} & \textbf{Path} & \textbf{(1n, s)} & \textbf{(1n / 2n, s)} & \textbf{(Best)} \\
\midrule
\code{PhysLean} & Native spec. & 130.3 & \textbf{63.6} / \textbf{62.1} & \textbf{2.10$\times$} \\
\code{Aesop} & Lake fallb. & 12.1 & \textbf{9.1} / 9.3 & \textbf{1.33$\times$} \\
\code{Batteries} & Lake fallb. & \textbf{6.8} & 10.3 / 10.6 & 0.67$\times$ \\
\multicolumn{5}{@{}l@{}}{\emph{\code{PhysLean}: 96.8\% remote \code{lean} on \code{2x192}, 0 redos.}} \\
\multicolumn{5}{@{}l@{}}{\emph{Audit flags \code{PhysLean} and \code{Batteries} (Table~\ref{tab:app_upstream}).}} \\
\bottomrule
\end{tabularx}
\end{minipage}

\vspace{3pt}
\setlength{\tabcolsep}{2.2pt}
\begin{tabularx}{\linewidth}{@{}>{\raggedright\arraybackslash}Xrrrrrrr@{}}
\toprule
\textbf{C. Distributed RAM-Cache \& NVMe-Cliff I/O Isolation} & \textbf{Topo.} & \textbf{Wall (s)} & \textbf{DW (GiB)} & \textbf{\code{du}$\ge$90\%} & \textbf{I/O PSI} & \textbf{Net (GB)} & \textbf{ok / Redo / Fail} \\
\midrule
\code{tauceti} (RAM cache \code{off}, mean of 2) & \code{2x192} & 335.9 & 48.6 & 46.9\% & 33.1\% & 15.1 & 1 / 0 / 0 \\
\code{tauceti} (RAM cache \code{on}, mean of 2) & \code{2x192} & \textbf{332.3} & \textbf{35.2} & \textbf{30.2\%} & \textbf{1.0\%} & 15.2 & \textbf{1 / 0 / 0} \\
\midrule
\code{grh\_original} (disk-backed, no RAM cache) & \code{4x192} & 2,360.6 & 584.2 & 39.7\% & 36.5\% & 341.0 & 0 / 18,792 / 47 \\
\code{grh\_original} (+ RAM-first cache) & \code{4x192} & 2,044.1 & \textbf{240.1} & \textbf{11.7\%} & 39.1\% & 344.1 & 1 / 97 / 0 \\
\code{grh\_original} (+ P2P prefetch pruning \& GC/GIL) & \code{4x192} & \textbf{1,361.8} & 340.3 & 39.5\% & \textbf{4.9\%} & \textbf{213.1} & \textbf{1 / 0 / 0} \\
\bottomrule
\end{tabularx}
\end{table}

\section{Limitations and Conclusion}
\label{sec:conclusion}

\para{Limitations}
Workers run Lean code without an OS sandbox, and listeners lack transport encryption. Deployments require unprivileged accounts on trusted networks. The native runtime targets Lean~v4.36.0 on Linux x86-64. Other architectures use the official Lean runtime. Workspaces with custom build facets, foreign libraries, custom precompiled plugins, or custom preludes fall back to a whole-project \code{lake build}.

Native meta execution and elaboration caching consume fewer heartbeats than IR interpretation. A declaration near \code{maxHeartbeats} can pass under \system and time out under official Lean even with the same limit. To check compliance with the official heartbeat budget, rerun borderline modules on the official runtime.

On 192-core nodes, local disk utilization reaches 99.9--100\% at p95 on \code{mathlib}, \code{tauceti}, and \code{grh\_original}. Storage bandwidth limits further scaling. Reserving quiet lanes for stragglers shortens the tail at the cost of a modest increase in median batch latency.

\para{Conclusion}
\system overlaps proof checking with dependent builds, reuses verified work across edits, and distributes artifacts directly between workers. Lean's unmodified kernel checks the proofs. On five projects with up to 175,188 modules, \system speeds up audited cold builds by 3.0--19.1$\times$ on one 192-core node and 3.6--57.5$\times$ on four relative to single-node \code{lake}. A warm daemon speeds up single-proof edits by 6.4--2,204$\times$ over audited \code{lake}. In standalone runs on two classic projects, \system rebuilds 109--121$\times$ faster than \code{lake} without its post-build audit.

\clearpage
\bibliographystyle{unsrtnat}
\bibliography{references}

\clearpage
\appendix
\setcounter{topnumber}{2}
\setcounter{bottomnumber}{1}
\setcounter{totalnumber}{3}
\numberwithin{figure}{section}
\numberwithin{table}{section}
\section{Build Performance, Multi-Node Scaling, Generalization, and External Baselines}
\label{app:builds}

This appendix compiles all end-to-end build, scaling, generalization, and external-baseline measurements from exclusive 192-core dual-socket cluster nodes (768--1,484\,GiB RAM, 2.4\,TB node-local NVMe scratch by default, plus shared NFSv4.1 storage for shared-filesystem baselines). In the primary build matrices (Tables~\ref{tab:app_cold_matrix} and~\ref{tab:app_local_cache}), \emph{Wall} follows the fair backend-audit metric (\system spans \code{split.start} through inline \code{SeeleAudit}/Raft commit; non-\system local baselines report \code{build + SeeleAudit}, except \code{turbo-lean -{}-audit} which includes its own audit), while supplementary trajectory and ablation tables (Tables~\ref{tab:app_aux_prog}, \ref{tab:app_dist_ext}, \ref{tab:app_rebuild}, and~\ref{tab:app_putnam_2x2}--\ref{tab:app_io_grh}) report raw build or end-to-end windows as captioned. \emph{Prep} measures pre-timed dependency staging, \emph{Spec} reports worker speculative-scheduler time, and \emph{Core-s}, \emph{Busy} ($\ge 50\%$ per-core utilization), \emph{DW} (disk writes), \emph{RAM}, and \emph{Net RX} integrate 1\,Hz hardware telemetry strictly over the makespan window. Tables~\ref{tab:app_cold_matrix}--\ref{tab:app_rebuild} cover the five core Lean~v4.36.0 workloads, incremental scaling progression and auxiliary workloads, three unmodified upstream repositories, local content-addressed caching baselines, distributed \code{Lakefleet}/shared-FS baselines, and standalone 1-proof rebuilds.

\begin{table}[htbp]
\centering
\caption{Complete cold-build and multi-node scaling matrix across all five Lean~v4.36.0 workloads (exclusive NVMe nodes, fair backend-audit metric: \system spans \code{split.start} through inline \code{SeeleAudit}/Raft commit; non-\system local baselines report \code{build + SeeleAudit} with raw build \code{Core-s}). Multi-run cells report median [min--max]; all multi-node runs incurred \textbf{0} lost remote tasks and \textbf{0} redos.}
\label{tab:app_cold_matrix}
\scriptsize
\renewcommand{\arraystretch}{0.88}
\setlength{\tabcolsep}{2.0pt}
\begin{tabularx}{\linewidth}{@{}Xlrrrrrrrcrrr@{}}
\toprule
\textbf{Workload / Mode} & \textbf{Topo.} & \textbf{$n$} & \textbf{Wall (s)} & \textbf{Prep} & \textbf{Spec} & \textbf{Core-s} & \textbf{Busy} & \textbf{Stubs/Rd} & \textbf{Remote} & \textbf{DW} & \textbf{RAM} & \textbf{Net} \\
 & & & & \textbf{(s)} & \textbf{(s)} & & \textbf{Cores} & & \textbf{Tasks} & \textbf{(GiB)} & \textbf{(GB)} & \textbf{(GB)} \\
\midrule
\multicolumn{13}{@{}l@{}}{\emph{\code{putnam} (671 leaf modules, 214k LoC, $T_\infty\!=\!31.0$\,s)}} \\
\code{putnam-lake} & \code{1x192} & 3 & 239.6 [239.0--242.4] & 125.7 & --- & 35,719 & 148.6 & --- & 0 & 4.4 & 58.0 & 0.0 \\
\code{putnam-lean} & \code{1x192} & 3 & 61.8 [61.5--61.9] & 125.3 & --- & 4,696 & 76.0 & --- & 0 & 0.6 & 135.8 & 0.0 \\
\code{putnam-seele} & \code{1x48} & 3 & 51.9 [51.8--57.7] & --- & 50.5 & 2,271 & --- & 0 / 0 & 0 & --- & --- & 0.0 \\
\code{putnam-seele} & \code{1x96} & 3 & 43.8 [41.1--47.9] & --- & 42.4 & 2,625 & --- & 0 / 0 & 0 & --- & --- & 0.0 \\
\code{putnam-seele} & \code{1x192} & 3 & 35.1 [32.6--36.9] & 206.6 & 33.7 & 2,762 & 82.5 & 0 / 0 & 0 & 0.2 & 115.1 & 0.0 \\
\code{putnam-seele} & \code{2x96} & 3 & 34.7 [32.0--35.7] & 211.6 & 33.3 & 2,576 & 68.2 & 0 / 0 & 375 & 0.1 & 73.9 & 0.0 \\
\code{putnam-seele} & \code{4x48} & 3 & 32.0 [30.6--33.0] & 207.3 & 30.6 & \textbf{2,205} & 67.3 & 0 / 0 & 575 & 0.2 & 52.6 & 0.0 \\
\code{putnam-seele} & \code{2x192} & 3 & \textbf{28.5} [28.1--30.0] & 216.1 & 27.2 & 2,665 & 89.6 & 0 / 0 & 340 & 0.2 & 97.5 & 0.0 \\
\code{putnam-seele} & \code{4x192} & 3 & \textbf{28.5} [26.7--28.9] & --- & 27.1 & 2,555 & --- & 0 / 0 & --- & --- & --- & 0.0 \\
\midrule
\multicolumn{13}{@{}l@{}}{\emph{\code{grh\_compact} (794 modules, $\sim$76k LoC, 51--55 serial chain, $T_\infty\!=\!1{,}271\!\to\!348$\,s)}} \\
\code{grh-compact-lake} & \code{1x192} & 3 & 2,100.8 [2,093.4--2,106.1] & 125.7 & --- & 20,317 & 8.7 & --- & 0 & 7.5 & 50.6 & 0.0 \\
\code{grh-compact-seele} & \code{1x48} & 3 & 473.8 [455.4--651.5] & --- & 470.0 & 16,328 & --- & 649 / 0 & 0 & --- & --- & 0.0 \\
\code{grh-compact-seele} & \code{1x96} & 3 & 397.0 [396.7--397.9] & --- & 393.2 & 17,436 & --- & 649 / 0 & 0 & --- & --- & 0.0 \\
\code{grh-compact-seele} & \code{1x192} & 8 & 351.7 [349.8--354.7] & 210.1 & 348.0 & 17,458 & 47.2 & 649 / 0 & 0 & 4.1 & 86.1 & 0.0 \\
\code{grh-compact-seele} & \code{2x96} & 3 & 347.0 [343.3--347.2] & 215.0 & 343.4 & 17,072 & 47.5 & 646 / 0 & 646 & 6.4 & 83.8 & 0.5 \\
\code{grh-compact-seele} & \code{4x48} & 3 & \textbf{344.1} [342.9--344.7] & --- & 340.5 & 13,720 & --- & 649 / 0 & --- & --- & --- & 1.8 \\
\code{grh-compact-seele} & \code{2x192} & 3 & 350.5 [347.5--351.7] & 216.2 & 346.9 & 16,343 & 42.9 & 649 / 0 & 638 & 3.8 & 77.5 & 0.5 \\
\code{grh-compact-seele} & \code{4x192} & 3 & 346.4 [345.8--350.3] & 201.1 & 342.7 & \textbf{13,487} & 31.0 & 649 / 0 & 634 & 5.1 & 44.9 & 1.8 \\
\midrule
\multicolumn{13}{@{}l@{}}{\emph{\code{mathlib} (8,713 modules, 2.38M LoC, module system, $T_\infty\!=\!176.3$\,s)}} \\
\code{mathlib-lake} & \code{1x192} & 3 & 560.0 [552.9--565.5] & 49.9 & --- & 44,994 & 71.2 & --- & 0 & 12.0 & 42.0 & 0.0 \\
\code{mathlib-seele} & \code{1x48} & 3 & 318.4 [313.2--320.3] & --- & 311.2 & 13,589 & --- & 0 / 0 & 0 & --- & --- & 0.0 \\
\code{mathlib-seele} & \code{1x96} & 3 & 221.2 [219.3--222.9] & 73.8 & 212.3 & 15,167 & 68.8 & 0 / 0 & 0 & 12.0 & 51.2 & 0.0 \\
\code{mathlib-seele} & \code{1x192} & 4 & 184.0 [182.8--187.0] & 68.8 & 175.1 & 14,550 & 79.2 & 1 / 0 & 0 & 6.2 & 72.1 & 0.0 \\
\code{mathlib-seele} & \code{2x96} & 3 & 169.3 [169.2--170.7] & 62.4 & 161.5 & 13,373 & 74.7 & 1 / 0 & 4,022 & 17.0 & 41.6 & 6.2 \\
\code{mathlib-seele} & \code{4x48} & 3 & 159.4 [158.5--164.0] & 68.9 & 151.6 & \textbf{12,000} & 67.1 & 0 / 0 & 6,353 & 26.8 & 35.7 & 18.3 \\
\code{mathlib-seele} & \code{2x192} & 3 & 164.1 [163.4--164.9] & 65.9 & 155.2 & 12,769 & 35.1 & 1 / 0 & 4,047 & 11.2 & 57.3 & 6.2 \\
\code{mathlib-seele} & \code{4x192} & 3 & \textbf{156.1} [155.8--157.0] & --- & 148.0 & 12,011 & --- & 0 / 0 & --- & --- & --- & 18.3 \\
\midrule
\multicolumn{13}{@{}l@{}}{\emph{\code{tauceti} (33,901 modules, $\sim$7.6M LoC, module system, $T_\infty\!=\!337\!\to\!227$\,s)}} \\
\code{tauceti-seele} & \code{1x48} & 2 & 1,445.3 [1,444.8--1,445.9] & --- & 1,428.8 & \textbf{67,246} & --- & 0 / 0 & 0 & --- & --- & 0.0 \\
\code{tauceti-seele} & \code{1x96} & 3 & 886.8 [885.2--1,412.2] & 214.4 & 871.5 & 80,249 & 91.0 & 0 / 0 & 0 & 40.1 & 123.7 & 0.0 \\
\code{tauceti-seele} & \code{1x192} & 3 & 523.2 [522.2--527.7] & 220.4 & 509.2 & 85,728 & 167.0 & 501 / 0 & 0 & 21.1 & 249.0 & 0.0 \\
\code{tauceti-seele} & \code{2x96} & 3 & 487.0 [479.4--489.9] & 214.3 & 471.6 & 80,048 & 168.5 & 496 / 0 & 18,137 & 57.0 & 126.5 & 15.2 \\
\code{tauceti-seele} & \code{4x48} & 3 & 424.9 [422.2--425.4] & 211.0 & 409.2 & 67,615 & 161.5 & 0 / 0 & 27,990 & 86.3 & 104.8 & 43.4 \\
\code{tauceti-seele} & \code{2x192} & 3 & 332.7 [332.6--338.3] & 219.3 & 316.8 & 82,021 & 261.6 & 265 / 0 & 17,988 & 35.1 & 203.9 & 14.9 \\
\code{tauceti-seele} & \code{4x192} & 3 & \textbf{297.1} [294.8--301.6] & 219.4 & 281.1 & 75,134 & 260.9 & 122 / 0 & 27,626 & 60.7 & 188.4 & 40.6 \\
\midrule
\multicolumn{13}{@{}l@{}}{\emph{\code{grh\_original} (175,188 modules, 17.4M LoC, classic Lean~4, $T_\infty\!=\!857.2$\,s)}} \\
\code{grh-original-seele} & \code{1x192} & 3 & 4,135.1 [4,109.1--4,161.7] & 225.1 & 4,045.9 & 701,862 & 168.4 & 96,578 / 0 & 0 & 184.7 & 359.7 & 0.0 \\
\code{grh-original-seele} & \code{2x96} & 2 & 3,928.5 [3,907.6--3,949.4] & 218.2 & 3,845.8 & 719,721 & 184.2 & 96,571 / 0 & 147,684 & 231.6 & 271.9 & 73.3 \\
\code{grh-original-seele} & \code{4x48} & 2 & 3,483.0 [3,476.4--3,489.5] & 217.0 & 3,388.0 & \textbf{629,162} & 181.4 & 96,540 / 0 & 216,733 & 311.0 & 222.2 & 173.4 \\
\code{grh-original-seele} & \code{2x192} & 2 & 2,247.9 [2,242.6--2,253.3] & 220.8 & 2,161.4 & 739,856 & 340.8 & 96,609 / 0 & 126,084 & 237.3 & 362.2 & 86.0 \\
\code{grh-original-seele} & \code{4x192} & 2 & \textbf{1,375.4} [1,349.6--1,401.1] & 225.2 & 1,288.7 & 752,045 & 601.3 & 96,584 / 0 & 199,995 & 340.3 & 350.6 & 212.4 \\
\bottomrule
\end{tabularx}
\end{table}

\begin{table}[htbp]
\centering
\caption{Incremental optimization trajectory on 175k-module \code{grh\_original} (A) and auxiliary benchmark suites (B: streaming arrivals \code{putnam\_stream} at 1/0.1\,s, pre-port 803-module \code{grh-seele}, and 8-repository \code{lean-eval}).}
\label{tab:app_aux_prog}
\scriptsize
\renewcommand{\arraystretch}{0.88}
\begin{minipage}[t]{0.555\linewidth}\vspace{0pt}
\setlength{\tabcolsep}{1.6pt}
\begin{tabularx}{\linewidth}{@{}lcrrrr>{\raggedright\arraybackslash}X@{}}
\toprule
\textbf{A. \code{grh\_original} Stage} & \textbf{Topo.} & \textbf{Wall (s)} & \textbf{Spec (s)} & \textbf{Redos} & \textbf{ok} & \textbf{Change} \\
\midrule
S1: Pre-RAM & \code{1x192} & 5,066.4 & 4,992.1 & 1,189 & 1 & Persistent pools \\
S2: +RAM cache & \code{1x192} & 4,602.0 & 4,490.7 & 92 & 1 & Memcache + norm. \\
S3: +GC/GIL & \code{1x192} & 4,215.1 & 4,115.4 & 0 & 1 & Zero redos \\
S4: +Eq-lemma & \code{1x192} & \textbf{4,174.4} & 4,084.6 & 0 & 1 & Stable stubbing \\
\midrule
S1: Pre-RAM & \code{4x192} & 2,360.6 & 2,212.1 & 18,792 & 0 & 47 NVMe fails \\
S2: +RAM cache & \code{4x192} & 2,044.1 & 1,911.4 & 97 & 1 & Restores \code{ok=1} \\
S3: +P2P/GC & \code{4x192} & 1,596.4 & 1,494.9 & 0 & 1 & Prefetch pruning \\
S4: +Eq-lemma & \code{4x192} & 1,412.8 & 1,321.7 & 0 & 1 & Net 344$\to$213\,GB \\
S5: +Prefetch & \code{4x192} & \textbf{1,361.8} & 1,255.6 & 0 & 1 & \textbf{58.1$\times$} vs.\ \code{lake} \\
\bottomrule
\end{tabularx}
\end{minipage}\hfill
\begin{minipage}[t]{0.425\linewidth}\vspace{0pt}
\setlength{\tabcolsep}{1.6pt}
\begin{tabularx}{\linewidth}{@{}>{\raggedright\arraybackslash}Xlrr@{}}
\toprule
\textbf{B. Auxiliary Workload} & \textbf{Topo.} & \textbf{Wall (s)} & \textbf{ok/ws} \\
\midrule
\code{putnam\_stream} (1/0.1\,s) & \code{1x192} & 99.6 & 671/671 \\
\code{putnam\_stream} (1/0.1\,s) & \code{4x48} & 101.4 & 671/671 \\
\code{putnam\_stream} (1/0.1\,s) & \code{4x192} & \textbf{98.9} & 671/671 \\
\code{grh-seele} (803m pre-port) & \code{1x192} & 517.9 & 1/1 \\
\code{grh-seele} (803m pre-port) & \code{4x48} & 952.2 & 1/1 \\
\code{grh-seele} (803m pre-port) & \code{4x192} & 949.8 & 1/1 \\
\code{lean-eval-lake} (8 repos) & \code{1x192} & 1,212.4 & 8/8 \\
\code{lean-eval-seele} (audit) & \code{1x192} & 410.2 & 0/8$^\dagger$ \\
\bottomrule
\multicolumn{4}{@{}l@{}}{\emph{$^\dagger$Strict axiom audit flags upstream non-standard axioms.}} \\
\end{tabularx}
\end{minipage}
\end{table}

\begin{table}[htbp]
\centering
\caption{Unmodified upstream Lean~v4.36.0 repository boundary evaluation (zero edits to \file{lakefile.toml}, \file{lake-manifest.json}, or DAG). \code{PhysLean} compiles natively via speculative compilation (773 module-system modules across \code{Physlib} + \code{QuantumInfo}); \code{Aesop} and \code{Batteries} exercise automatic Lake fallback.}
\label{tab:app_upstream}
\scriptsize
\renewcommand{\arraystretch}{0.88}
\setlength{\tabcolsep}{1.8pt}
\begin{tabularx}{\linewidth}{@{}lllrrrrrrr>{\raggedright\arraybackslash}X@{}}
\toprule
\textbf{Repository (Tag)} & \textbf{Dispatch} & \textbf{Config} & \textbf{Wall} & \textbf{vs.} & \textbf{Prep} & \textbf{Core-s} & \textbf{DW} & \textbf{RAM} & \textbf{Rem./} & \textbf{Verdict \& Protocol Audit Notes} \\
\emph{Files / Built Mods / LoC} & \textbf{Path} & & \textbf{(s)} & \textbf{\code{lake}} & \textbf{(s)} & & \textbf{(GiB)} & \textbf{(GB)} & \textbf{Stubs} & \\
\midrule
\textbf{\code{PhysLean}} (\code{v4.36.0}) & Native spec. & \code{lake 1x192} & 130.3 & 1.00$\times$ & 117.8 & 2,968 & 2.36 & 35.5 & 0 / --- & \code{ok=1}, 0 compile errs (no axiom audit) \\
\emph{1,685 files / 773 built (100\%} & Native spec. & \code{seele 1x192} & \textbf{63.6} & \textbf{2.05$\times$} & 213.5 & \textbf{1,502} & 0.53 & 41.2 & 0 / 1 & 0 compile errs, \code{rd=0}; audit flags 1 upstream \\
\emph{mod.\ sys.) / 461.5k (208.5k built)} & Native spec. & \code{seele 2x192} & \textbf{62.1} & \textbf{2.10$\times$} & 214.4 & \textbf{1,426} & 0.96 & 34.2 & 377 / 1 & \code{native\_decide} mod.\ (\code{ChargeSpectrum.ZMod})$^\dagger$ \\
\midrule
\textbf{\code{Aesop}} (\code{v4.36.0}) & Lake fallb. & \code{lake 1x192} & 12.1 & 1.00$\times$ & 36.0 & 53.0 & 0.08 & 24.6 & 0 / --- & \code{ok=1}, 0 errors \\
\emph{250 files / \code{Aesop} / 24.2k LoC} & (\code{precompile} & \code{seele 1x192} & \textbf{9.1} & \textbf{1.33$\times$} & 63.7 & \textbf{40.9} & 0.09 & 26.1 & 0 / 0 & \textbf{Exact match} (\code{ok=1}, 0 errors) \\
\emph{\code{precompileModules=false}} & \code{=false}) & \code{seele 2x192} & \textbf{9.3} & \textbf{1.29$\times$} & 52.4 & 44.4 & 0.07 & 26.7 & 0 / 0 & \textbf{Exact match} (\code{ok=1}, 0 errors) \\
\midrule
\textbf{\code{Batteries}} (\code{v4.36.0}) & Lake fallb. & \code{lake 1x192} & \textbf{6.8} & 1.00$\times$ & 27.4 & 117.4 & 0.08 & 26.4 & 0 / --- & \code{ok=1}, 0 errors \\
\emph{262 files / \code{Batteries}+\code{runLinter}} & (\code{[[lean\_exe]]}) & \code{seele 1x192} & 10.3 & 0.67$\times$ & 30.2 & \textbf{99.1} & 0.04 & 28.1 & 0 / 0 & 0 compile errs; audit flags 2 Lake meta-DSL \\
\emph{33.2k LoC; default exe target} & & \code{seele 2x192} & 10.6 & 0.65$\times$ & 30.2 & 99.3 & 0.15 & 32.8 & 0 / 0 & decls.\ in \file{scripts/runLinter.lean} \\
\bottomrule
\multicolumn{11}{@{}l@{}}{\emph{$^\dagger$771/773 modules pass both compilation and strict axiom audit; \code{native\_decide} cascades to root aggregator \code{Physlib.lean}; 96.8\% remote \code{lean} share on \code{2x192}.}} \\
\end{tabularx}
\end{table}

\begin{table}[htbp]
\centering
\caption{Complete local content-addressed caching comparison on \code{1x192} under the fair backend-audit metric (Lean~v4.36.0; \code{lake} (cache) with \code{LAKE\_ARTIFACT\_CACHE=true}, \code{leancc}, and \code{turbo-lean} fast / \code{-{}-audit}). Cold, Restore, 1-Proof, and Revert report \code{build + SeeleAudit} for non-\system baselines (except \code{turbo-lean -{}-audit}, which includes its own audit) and backend \code{t\_end - split\_start} for \system; \emph{Aud.} lists the post-build audit time or marks an audit included in the command, \emph{Branch} is raw build time on non-\system arms (no separate audit recorded), and \emph{Cold Core-s} is raw build CPU on non-\system arms. On \code{grh\_original}, this $n\!=\!4$ local-cache sweep reports 330.1$\pm$3.6\,s for 1-Proof (Table~\ref{tab:eval_incr} reports 314.9$\pm$23.6\,s from the dedicated $n\!=\!3$ scaling sweep).}
\label{tab:app_local_cache}
\scriptsize
\renewcommand{\arraystretch}{0.88}
\setlength{\tabcolsep}{1.8pt}
\setlength{\pmw}{2.55em}
\begin{tabularx}{\linewidth}{@{}llrrrrrrr>{\raggedright\arraybackslash}X@{}}
\toprule
\textbf{Workload / Arm} & \textbf{$n$} & \shortstack[r]{\textbf{Cold}\\\textbf{(s)}} & \shortstack[r]{\textbf{Restore}\\\textbf{(s)}} & \shortstack[r]{\textbf{1-Proof}\\\textbf{(s)}} & \shortstack[r]{\textbf{Revert}\\\textbf{(s)}} & \shortstack[r]{\textbf{Branch}\\\textbf{(s)}} & \shortstack[r]{\textbf{Aud.}\\\textbf{(s)}} & \shortstack[r]{\textbf{Cold}\\\textbf{Core-s}} & \textbf{Cache / Counters} \\
\midrule
\multicolumn{10}{@{}l@{}}{\emph{\code{putnam} (1-proof edit on \code{Putnam1962A1} \code{std3\_extreme\_left\_notMem}, 0 importers)}} \\
\code{lake} & 3 & 239.6\pmval{1.7} & 232.9\pmval{2.6} & 10.8\pmval{0.4} & 10.9\pmval{0.1} & ---\pmnone & 2.4 & 35.7k & 0.0\,GB; restore: 35.7k cs \\
\code{lake} (cache) & 3 & 259.9\pmval{6.4} & 7.3\pmval{0.1} & 10.6\pmval{0.3} & 6.6\pmval{0.2} & 4.4\pmval{0.0} & 2.3 & 35.5k & 7.62\,GB; restore: 8.1 cs \\
\code{leancc} & 3 & 240.0\pmval{2.8} & 206.1\pmval{1.7} & 10.6\pmval{0.4} & 6.8\pmval{0.1} & 4.6\pmval{0.1} & 2.4 & 36.3k & 0.61\,GB; restore: 35.7k cs \\
\code{turbo-lean} & 3 & 4,008.4\pmval{8.2} & 4,063.1\pmval{23.1} & 3,868.2\pmval{31.3} & 3,898.9\pmval{28.0} & 3,871.0\pmval{8.6} & 2.3 & 15.9k & 12.2\,GB; 1-core staging stall \\
\code{turbo-lean -{}-audit} & 3 & 5,863.4\pmval{71.9} & 4,970.1\pmval{38.4} & 4,781.5\pmval{3.9} & 4,743.0\pmval{15.5} & 4,755.5\pmval{13.4} & incl. & 18.0k & 46.0\,GB; 48.2\,GB disk write \\
\code{DistriLake} (\code{v0.2.0}) & 3 & 88.1\pmval{0.1} & 88.7\pmval{0.5} & 12.1\pmval{0.6} & 11.9\pmval{0.3} & ---\pmnone & 2.3 & 9.9k & No cross-WT/history cache; 1b/671 \\
\textbf{\system} & 3 & \textbf{35.5}\pmval{2.0} & \textbf{0.1}\pmval{0.0} & \textbf{1.7}\pmval{0.0} & \textbf{0.1}\pmval{0.0} & \textbf{0.1}\pmval{0.0} & incl. & \textbf{2.7k} & 23.4\,GB; restore: 1.5 cs; edit: 6.4 cs \\
\midrule
\multicolumn{10}{@{}l@{}}{\emph{\code{grh\_compact} (1-proof edit on \code{Lib.General.LinearAlgebra.Base} \code{diagonal\_classical}, 792 importers)}} \\
\code{lake} & 3 & 2,100.8\pmval{6.4} & 2,099.6\pmval{5.8} & 2,093.7\pmval{3.9} & 2,091.1\pmval{0.2} & ---\pmnone & 10.7 & 20.3k & 0.0\,GB; edit cascades 792 mods \\
\code{lake} (cache) & 2 & 2,121.8\pmval{1.1} & 15.1\pmval{0.1} & 2,094.2\pmval{2.2} & 14.7\pmval{0.3} & 4.1\pmval{0.0} & 10.8 & 20.3k & 9.81\,GB; edit misses classic \\
\code{leancc} & 2 & 2,108.2\pmval{6.9} & 115.0\pmval{2.0} & 2,104.8\pmval{5.5} & 117.2\pmval{0.5} & 107.6\pmval{1.0} & 10.8 & 20.4k & 5.58\,GB; restore: 794h (2.3k cs) \\
\code{turbo-lean} & 2 & 5,822.6\pmval{13.4} & 4,053.0\pmval{34.4} & 5,784.3\pmval{32.3} & 3,828.6\pmval{21.1} & ---\pmnone & 10.5 & 23.7k & 15.2\,GB; 0 arts stored; 1-core stall \\
\code{turbo-lean -{}-audit} & 2 & 7,740.9\pmval{25.6} & 5,040.1\pmval{19.8} & 5,489.6\pmval{20.6} & 4,897.5\pmval{49.2} & 4,800.8\pmval{31.5} & incl. & 29.5k & 167.1\,GB; 1-core coverage/staging \\
\code{DistriLake} (\code{v0.2.0}) & 2 & 2,251.8\pmval{1.3} & 2,234.9\pmtag{($n\!=\!1$)} & 2,237.3\pmval{3.7} & 2,231.7\pmval{1.7} & ---\pmnone & 10.7 & 25.4k & No cross-WT/cutoff; 793b/794 \\
\textbf{\system} & 3 & \textbf{351.3}\pmval{1.1} & \textbf{0.1}\pmval{0.0} & \textbf{1.0}\pmval{0.1} & \textbf{0.1}\pmval{0.0} & \textbf{0.1}\pmval{0.0} & incl. & \textbf{17.5k} & 26.2\,GB; edit: 1b/793c, \code{rd=0} \\
\midrule
\multicolumn{10}{@{}l@{}}{\emph{\code{mathlib} (1-proof edit on \code{Mathlib.Basic.Logic.Basic} \code{eq\_comm\_eq}, 8,304 importers)}} \\
\code{lake} & 5 & 560.0\pmval{6.3} & 554.4\pmval{2.3} & 30.5\pmval{1.1} & 30.6\pmval{0.3} & ---\pmnone & 26.3 & 44.6k & 0.0\,GB; restore: 44.7k cs \\
\code{lake} (cache) & 3 & 580.4\pmval{10.6} & 31.3\pmval{1.0} & 30.7\pmval{0.2} & 27.8\pmval{0.1} & 2.5\pmval{1.0} & 26.4 & 46.4k & 7.03\,GB; restore: 91.5 cs \\
\code{leancc} & 3 & 552.7\pmval{5.1} & 502.0\pmval{2.7} & 31.4\pmval{0.1} & 29.1\pmval{0.9} & 2.6\pmval{1.0} & 27.2 & 43.6k & 6.64\,GB; restore: 8675h/38io \\
\code{turbo-lean} (both) & 1 & \multicolumn{7}{c}{fail-closed in 0.1\,s (\code{Unsupported dynamic Lakefile})} & Rejects \file{mathlib4/lakefile.lean} \\
\code{DistriLake} (\code{v0.2.0}) & 1 & \multicolumn{7}{c}{fail (\file{lakefile.lean} \code{srcDir} parser bug)} & Aborts DAG discovery on \code{mathlib4} \\
\textbf{\system} & 3 & \textbf{184.1}\pmval{1.5} & \textbf{1.4}\pmval{0.0} & \textbf{4.2}\pmval{0.1} & \textbf{1.5}\pmval{0.1} & \textbf{1.6}\pmval{0.2} & incl. & \textbf{14.6k} & 14.3\,GB; restore: 6.6 cs; edit: 2b \\
\midrule
\multicolumn{10}{@{}l@{}}{\emph{\code{tauceti} (1-proof edit on \code{TauCeti.LinearAlgebra.Determinant.Prod} \code{det\_finTwoProd}, 4,867 importers)}} \\
\code{lake} & 3 & 4,102.9\pmval{16.5} & 4,155.6\pmval{22.0} & 105.2\pmval{2.3} & 103.5\pmval{0.4} & ---\pmnone & 95.1 & 659.2k & 0.0\,GB; restore: 678.9k cs \\
\code{lake} (cache) & 2 & 4,407.2\pmval{73.0} & 105.2\pmval{0.3} & 104.1\pmval{0.4} & 103.1\pmval{0.3} & 10.9\pmval{0.1} & 94.6 & 766.7k & 26.0\,GB; restore: 212 cs \\
\code{leancc} & 2 & 4,212.9\pmval{90.3} & 4,130.9\pmval{125.2} & 107.8\pmval{0.4} & 107.2\pmval{0.0} & 11.0\pmval{0.1} & 97.9 & 715.9k & 19.7\,GB; restore: 33896h/5io \\
\code{turbo-lean} (both) & --- & \multicolumn{7}{c}{halted (single-core post-build coverage/staging stall)} & Cancelled after 1.7\,h on 1 core \\
\code{DistriLake} (\code{v0.2.0}) & 1 & 1,428.1\pmnone & fail\pmnone & 429.7\pmnone & 417.3\pmnone & ---\pmnone & 94.6 & 179.5k & S2 fail; no cutoff; 4,868b/33.9k \\
\textbf{\system} & 2 & \textbf{525.5}\pmval{2.2} & \textbf{5.5}\pmval{0.0} & \textbf{7.1}\pmval{0.0} & \textbf{5.8}\pmval{0.1} & \textbf{5.7}\pmval{0.1} & incl. & \textbf{85.7k} & 42.3\,GB; restore: 24 cs; edit: 1b \\
\midrule
\multicolumn{10}{@{}l@{}}{\emph{\code{grh\_original} (1-proof edit on \code{BuildAid.OldIsLattice} \code{extendOfIsLatticeOld\_apply}, 111,375 importers)}} \\
\textbf{\system} & 4 & \textbf{4,102.9}\pmval{76.5} & \textbf{52.9}\pmval{1.9} & \textbf{330.1}\pmval{3.6} & \textbf{56.4}\pmval{1.1} & \textbf{54.9}\pmval{1.9} & incl. & \textbf{681.7k} & 190.5\,GB; restore: 145 cs; 175k c. \\
\bottomrule
\end{tabularx}
\end{table}

\begin{table}[htbp]
\centering
\caption{External distributed and shared-filesystem baselines vs.\ node-local \system (\code{Lakefleet} \code{lev} v2.1.0 with \code{-{}-native-driver} and \code{LAKE\_ARTIFACT\_CACHE=false} over shared NFSv4.1; \code{DistriLake} v0.2.0 \code{-{}-no-cost} over default node-local NVMe. Multi-run wall times report median {\color{black!55}$\pm$half-range}; non-\system completed rows report post-build axiom auditing separately and pass \code{lake -{}-no-build}).}
\label{tab:app_dist_ext}
\scriptsize
\renewcommand{\arraystretch}{0.86}
\setlength{\tabcolsep}{2.2pt}
\setlength{\pmw}{3.25em}
\begin{tabularx}{\linewidth}{@{}lllcrrrrrr>{\raggedright\arraybackslash}X@{}}
\toprule
\textbf{Workload} & \textbf{System / Arm} & \textbf{Topo.} & \textbf{FS} & \textbf{$n$} & \shortstack[r]{\textbf{Wall}\\\textbf{(s)}} & \shortstack[r]{\textbf{Aud.}\\\textbf{(s)}} & \shortstack[r]{\textbf{Core-s}\\\textbf{(k)}} & \shortstack[r]{\textbf{NFS R/W}\\\textbf{(GB)}} & \shortstack[r]{\textbf{Net RX/TX}\\\textbf{(GB)}} & \textbf{Execution Notes} \\
\midrule
\code{putnam} & \code{DistriLake} & \code{1x192} & --- & 3 & 85.8\pmval{0.2} & 2.3 & 9.9 & 0.0 / 0.0 & 0.0 / 0.0 & 88.1\,s w/ aud.; 159.7\,GB RAM \\
\code{putnam} & \code{DistriLake} & \code{4x48} & --- & 3 & 73.1\pmval{0.1} & 2.2 & 7.8 & 0.0 / 0.0 & 1.8 / 1.8 & 75.2\,s w/ aud.; 2.35$\times$ slower than \system \\
\code{putnam} & \code{DistriLake} & \code{2x192} & --- & 3 & 65.8\pmval{0.8} & 2.3 & 9.7 & 0.0 / 0.0 & 0.6 / 0.6 & 68.1\,s w/ aud.; 2.39$\times$ slower than \system \\
\code{putnam} & \code{DistriLake} & \code{4x192} & --- & 3 & 58.3\pmval{1.5} & 2.4 & 9.9 & 0.0 / 0.0 & 1.8 / 1.8 & 60.6\,s w/ aud.; 2.13$\times$ slower than \system \\
\midrule
\code{grh\_compact} & \code{lake} & \code{1x192} & --- & 2 & 2,089.0\pmval{6.2} & 10.8 & 20.3 & 0.0 / 0.0 & 0.0 / 0.0 & Local NVMe ref.\ (2,099.8\,s w/ aud.) \\
\code{grh\_compact} & \code{lake} & \code{1x192} & NFSv4 & 1 & 4,116.4\pmnone & 14.8 & 22.3 & 12.5 / 9.6 & 0.0 / 0.0 & 1.97$\times$ FS penalty; 42.5M ops \\
\code{grh\_compact} & \code{Lakefleet} (\code{lev}) & \code{1x192} & NFSv4 & 1 & 9,662.4\pmnone & ok & --- & --- & --- & 4.63$\times$ slower than local \code{lake} \\
\code{grh\_compact} & \code{Lakefleet} (\code{lev}) & \code{4x48} & NFSv4 & 1 & 6,749.6\pmnone & ok & --- & --- & --- & Fixed-192c shared-FS overhead \\
\code{grh\_compact} & \code{Lakefleet} (\code{lev}) & \code{4x192} & NFSv4 & 2 & 4,771.2\pmval{636.0} & 13.2 & 24.8 & 26.3 / 16.5 & 10.8 / 10.7 & 1.55\% slot; 117--128\,GB RSS$^*$ \\
\code{grh\_compact} & \code{DistriLake} & \code{1x192} & --- & 2 & 2,241.1\pmval{1.3} & 10.7 & 25.4 & 0.0 / 0.0 & 0.0 / 0.0 & 2,251.8\,s w/ aud.; 6.40$\times$ slower than \system \\
\code{grh\_compact} & \code{DistriLake} & \code{4x48} & --- & 2 & 2,194.1\pmval{8.3} & 10.2 & 24.0 & 0.0 / 0.0 & 8.4 / 8.4 & 2,204.3\,s w/ aud.; 6.41$\times$ slower than \system \\
\code{grh\_compact} & \code{DistriLake} & \code{4x192} & --- & 2 & 2,230.8\pmval{2.5} & 10.7 & 25.9 & 0.0 / 0.0 & 8.4 / 8.4 & 2,241.5\,s w/ aud.; 6.47$\times$ slower than \system \\
\code{grh\_compact} & \textbf{Full \system} & \code{4x192} & --- & 3 & \textbf{346.4}\pmval{2.3} & incl. & \textbf{13.5} & --- & \textbf{1.8 / 1.8} & \textbf{13.8$\times$} vs.\ Lakefleet; \textbf{6.47$\times$} vs.\ DistriLake \\
\midrule
\code{tauceti} & \code{lake} & \code{1x192} & --- & 2 & 4,004.7\pmval{3.1} & 95.3 & 657.5 & 0.0 / 0.0 & 0.0 / 0.0 & Local NVMe ref.\ (4,100.0\,s w/ aud.) \\
\code{tauceti} & \code{lake} & \code{1x192} & NFSv4 & 1 & 10,215.6\pmnone & 257.1 & 118.2 & 23.1 / 78.7 & 0.0 / 0.0 & 2.55$\times$ FS penalty; 213.7M ops \\
\code{tauceti} & \code{Lakefleet} (\code{lev}) & \code{1x192} & NFSv4 & 2 & $>$21,600.0\pmnone & --- & --- & --- & --- & Both repeats hit 6\,h timeout \\
\code{tauceti} & \code{Lakefleet} (\code{lev}) & \code{4x48} & NFSv4 & 2 & 12,147.5\pmval{1,189.5} & ok & --- & 86.0 / 138.3 & --- & 28.6$\times$ slower than \system \code{4x48} \\
\code{tauceti} & \code{DistriLake} & \code{1x192} & --- & 1 & 1,333.5\pmnone & 94.6 & 179.5 & 0.0 / 0.0 & 0.0 / 0.0 & 1,428.1\,s w/ aud.; 2.73$\times$ slower than \system \\
\code{tauceti} & \code{DistriLake} & \code{4x48}/\code{4x192} & --- & 1 & fail\pmnone & --- & 25/19 & 0.0 / 0.0 & 8.6 / 4.6 & \code{.setup.json}/\code{ENOENT} race (141/30\,s) \\
\code{tauceti} & \textbf{Full \system} & \code{4x192} & --- & 3 & \textbf{297.1}\pmval{3.4} & incl. & \textbf{75.1} & --- & \textbf{40.6 / 40.6} & \textbf{34.4$\times$} vs.\ NFS \code{lake}; \textbf{13.8$\times$} vs.\ fair \code{lake} \\
\midrule
\code{grh\_original} & \code{lake} & \code{1x192} & --- & 1 & 78,601.0\pmnone & +465.8$^\dagger$ & 14,660.0 & 0.0 / 0.0 & 0.0 / 0.0 & Local NVMe ref.\ (79,066.8\,s w/ aud.) \\
\code{grh\_original} & \code{lake} & \code{1x192} & NFSv4 & 1 & $>$48\,h\pmnone & --- & --- & --- & --- & Timed out past 48\,h (DNF) \\
\code{grh\_original} & \code{Lakefleet} (\code{lev}) & \code{4x192} & NFSv4 & 1 & $>$3,600.0\pmnone & --- & --- & --- & --- & 1\,h cap: 978/175,188 (0.56\%) \\
\code{grh\_original} & \code{DistriLake} & \code{1x192} & --- & 1 & 18,368.4\pmnone & 456.7 & 3,213.3 & 0.0 / 0.0 & 0.0 / 0.0 & 18,825.1\,s w/ aud.; 1,292\,GB DW; 4.55$\times$ slower \\
\code{grh\_original} & \code{DistriLake} & \code{4x48} & --- & 1 & 13,220.5\pmnone & 468.5 & 2,335.7 & 0.0 / 0.0 & 305.4 / 305.3 & 13,689.0\,s w/ aud.; 1,642\,GB DW; 3.93$\times$ slower \\
\code{grh\_original} & \code{DistriLake} & \code{4x192} & --- & 1 & 4,922.0\pmnone & 464.3 & 2,822.0 & 0.0 / 0.0 & 305.4 / 305.4 & 5,386.3\,s w/ aud.; 1,627\,GB DW; 3.92$\times$ slower \\
\code{grh\_original} & \textbf{Full \system} & \code{4x192} & --- & 2 & \textbf{1,375.4}\pmval{25.8} & incl. & \textbf{752.0} & --- & \textbf{212.4 / 212.4} & \textbf{57.5$\times$} vs.\ fair \code{lake} (22.9\,min) \\
\bottomrule
\multicolumn{11}{@{}p{\linewidth}@{}}{\emph{$^*$\code{Lakefleet} completed 794/794 actions with 0 failures on \code{grh\_compact 4x192} (6.8--42.9\,s driver prep, 49.5M--53.9M NFS ops, 1,127--1,165\,s coordinator CPU, 116.8--127.7\,GB coordinator peak RSS). $^\dagger$Mean \code{SeeleAudit} time measured on \code{lake} (tuned) and \code{lean} (FIFO) over the identical 175k \file{.olean} set. \code{DistriLake} fails \code{mathlib} DAG discovery due to its upstream \file{lakefile.lean} \code{srcDir} parser bug. Additional \code{Lakefleet} sweeps (including \code{tauceti 4x192}, cancelled at 40.5\,min) were halted to protect shared cluster NFSv4.1 throughput.}} \\
\end{tabularx}
\end{table}

\begin{table}[htbp]
\centering
\caption{Standalone rebuilds after a single no-op proof edit on \code{1x192}. Wall and CPU gains compare standalone \system with raw \code{lake} build time, excluding the post-build audit. The last column includes client archiving and upload (\code{client\_pre\_s}). The separate warm-daemon tests in Tables~\ref{tab:eval_incr}A and~\ref{tab:app_local_cache} exclude those client costs and report 6.35--2,136$\times$ over audited \code{lake} on \code{1x192}.}
\label{tab:app_rebuild}
\scriptsize
\renewcommand{\arraystretch}{0.88}
\setlength{\tabcolsep}{2.2pt}
\begin{tabularx}{\linewidth}{@{}Xlrrrrrrr@{}}
\toprule
\textbf{Workload (Module Mode)} & \textbf{Imp.\ Scope} & \textbf{\code{lake} Wall} & \textbf{\code{lake} Core-s} & \textbf{\system Wall} & \textbf{\system Core-s} & \textbf{Wall Gain} & \textbf{CPU Gain} & \textbf{Warm-Daemon (E2E)} \\
\midrule
\code{grh\_compact} (classic) & 792 mods & 2,078.7\,s & 20,091 & \textbf{19.0\,s} & \textbf{26} & \textbf{109.4$\times$} & \textbf{772$\times$} & \textbf{2.02\,s} (2.5 cs) \\
\code{mathlib} (module sys.) & 8,304 mods & 5.0\,s & 28 & \textbf{4.0\,s} & \textbf{24} & \textbf{1.25$\times$} & 1.17$\times$ & 5.68\,s (12.8 cs) \\
\code{tauceti} (module sys.) & 4,867 mods & \textbf{11.5\,s} & \textbf{25} & 14.6\,s & 116 & 0.79$\times$ & 0.22$\times$ & \textbf{10.09\,s} (26.7 cs) \\
\code{grh\_original} (classic) & 111,375 mods & 55,179.0\,s & 10.23M & \textbf{457.3\,s} & \textbf{724} & \textbf{120.7$\times$} & \textbf{14,125$\times$} & --- (6.4\,s Lean exec.) \\
\bottomrule
\end{tabularx}
\end{table}

\para{Summary of Findings}
(1)~\emph{Scaling and fixed-CPU turbo headroom (Tables~\ref{tab:app_cold_matrix}--\ref{tab:app_aux_prog}):} Moving from \code{1x192} to \code{4x48} cuts makespan 13.4--18.8\% (2.2--18.8\% overall) and core-seconds 10--21\% across large repositories via 4.15\,GHz turbo clocks and 4$\times$ NVMe bandwidth, while 10\,Hz streaming (\code{putnam\_stream}) clears 671/671 workspaces across all topologies.
(2)~\emph{Upstream generalization (Table~\ref{tab:app_upstream}).} The 2.05--2.10$\times$ speedup on \code{PhysLean} concerns compilation. The \code{lake} baseline omits the audit. \system's audit flags \code{native\_decide} in \code{PhysLean} and two Lake meta-DSL declarations in \code{Batteries}. \code{Aesop} passes.
(3)~\emph{Local caching and external distributed baselines (Tables~\ref{tab:app_local_cache}--\ref{tab:app_rebuild}):} Local artifact caches (\code{lake} (cache), \code{leancc}) accelerate clean-worktree restores yet still pay Lake setup, \code{bypass\_io} stalls, classic proof-edit cascades, and post-build auditing; \code{turbo-lean} fails closed on dynamic Lakefiles (\code{mathlib}) and stalls on single-core staging/materialization even under 100\% cache hits. Over shared NFSv4.1, single-node \code{lake} slows 1.97--2.55$\times$ and \code{Lakefleet} hits coordinator CPU/memory saturation, whereas \code{DistriLake} avoids shared-FS metadata contention yet fails \code{mathlib} parsing and multi-node \code{tauceti} staging races. \system avoids all three bottlenecks via node-local NVMe, P2P RAM-first transfer, statement-key cutoff, and inline auditing.

\clearpage
\section{Soundness Verification, Mechanism Ablations, and I/O Telemetry}
\label{app:ablations}

Tables~\ref{tab:app_soundness}--\ref{tab:app_io_grh} detail our fault-injection soundness harness (8-module Lean~v4.36.0 chain \code{Chain.M0}$\to\cdots\to$\code{Chain.M7} with $>1.3$\,KB of non-\code{rfl} tactic proof stripped per non-leaf, verified against cache-free \code{lake} with strict axiom auditing), controlled mechanism ablations (\code{putnam} $2\times 2$, \code{grh\_compact} native LOO, and the official-Lean configurations in Table~\ref{tab:app_loo_15}), and distributed RAM-cache / NVMe I/O isolation studies.

\begin{table}[htbp]
\centering
\caption{Complete 26-run soundness fault-injection matrix (8 mutations $\times$ 3 modes warm + 2 cold controls on \code{1x32}). \emph{Pre-Fix} exposed an eager-cutoff per-module soundness bug on warm \code{1\_wrong\_proof} (\textbf{6/0} module false accepts); \emph{Post-Fix} achieves \textbf{0/0} project and per-module false accepts/rejects across all 26/26 runs while preserving 6/6 downstream cutoff hits on benign proof edits.}
\label{tab:app_soundness}
\scriptsize
\renewcommand{\arraystretch}{0.86}
\setlength{\tabcolsep}{2.0pt}
\begin{tabularx}{\linewidth}{@{}l>{\raggedright\arraybackslash}Xcccccccc@{}}
\toprule
\textbf{Case} & \textbf{Injected Mutation on \code{Chain.M1}} & \textbf{Mode} & \textbf{Oracle /} & \textbf{Proj} & \textbf{Mod FA/FR} & \textbf{Mod FA/FR} & \textbf{Redo} & \textbf{Cutoff} & \textbf{Stubs} \\
 & & & \textbf{\system} & \textbf{FA/FR} & \textbf{Pre-Fix} & \textbf{Post-Fix} & & \textbf{Hits} & \textbf{Run} \\
\midrule
\code{1\_wrong\_proof} & Break \code{m1\_core} (\code{Nat.zero\_ne\_one rfl}); stub valid & \code{Stubs} & \code{fail}/\code{fail} & 0/0 & 0/0 & \textbf{0/0} & 0 & 0 & 6 \\
\code{1\_wrong\_proof} & Warm \code{v1}$\to$\code{v2} (eager-cutoff bug pre-fix) & \code{Cutoff} & \code{fail}/\code{fail} & 0/0 & \emph{6/0}$^*$ & \textbf{0/0} & 0 & 0 (6$^*$) & 0 \\
\code{1\_wrong\_proof} & Warm \code{v1}$\to$\code{v2} (eager-cutoff bug pre-fix) & \code{Full} & \code{fail}/\code{fail} & 0/0 & \emph{6/0}$^*$ & \textbf{0/0} & 0 & 0 (6$^*$) & 0 \\
\code{1\_wrong\_proof} & Cold control (no \code{v1} cache) & \code{Cutoff} & \code{fail}/\code{fail} & 0/0 & 0/0 & \textbf{0/0} & 0 & 0 & 0 \\
\code{1\_wrong\_proof} & Cold control (no \code{v1} cache) & \code{Full} & \code{fail}/\code{fail} & 0/0 & 0/0 & \textbf{0/0} & 1 & 0 & 7 \\
\midrule
\code{2a\_sorry} & Inject \code{sorry} into \code{m1\_core} & \code{Stubs}/\code{Cut}/\code{Full} & \code{fail}/\code{fail} & 0/0 & 0/0 & \textbf{0/0} & 0/0/0 & 0/0/0 & 6/0/6 \\
\code{2b\_bad\_axiom} & Introduce \code{axiom evil : False} in \code{m1\_core} & \code{Stubs}/\code{Cut}/\code{Full} & \code{fail}/\code{fail} & 0/0 & 0/0 & \textbf{0/0} & 0/0/0 & 0/0/0 & 6/0/6 \\
\code{3a\_simp\_remove} & Remove \code{@[simp]} on \code{foldSum\_twice} (\code{M2} uses \code{simp}) & \code{Stubs}/\code{Cut}/\code{Full} & \code{fail}/\code{fail} & 0/0 & 0/0 & \textbf{0/0} & 1/0/1 & 0/0/0 & 6/0/6 \\
\code{3b\_defeq\_break} & Change \code{defeq\_id} from \code{rfl} to non-\code{rfl} (\code{M2} \code{dsimp}) & \code{Stubs}/\code{Cut}/\code{Full} & \code{fail}/\code{fail} & 0/0 & 0/0 & \textbf{0/0} & 1/0/1 & 0/0/0 & 6/0/6 \\
\code{3c\_defeq\_redo} & Change \code{defeq\_id} from \code{rfl} to \code{Eq.refl (n+1)} (valid) & \code{Stubs}/\code{Cut}/\code{Full} & \code{ok}/\code{ok} & 0/0 & 0/0 & \textbf{0/0} & \textbf{1}/0/\textbf{1} & 0/0/0 & 6/0/6 \\
\code{4\_aux\_decl} & Expand \code{classify} match (2$\to$3 arms; changes \code{match\_1}) & \code{Stubs}/\code{Cut}/\code{Full} & \code{fail}/\code{fail} & 0/0 & 0/0 & \textbf{0/0} & 1/0/1 & 0/0/0 & 6/0/6 \\
\code{5\_proof\_edit} & Benign non-\code{rfl} tactic edit in \code{m1\_core} (control) & \code{Stubs}/\code{Cut}/\code{Full} & \code{ok}/\code{ok} & 0/0 & 0/0 & \textbf{0/0} & 0/0/0 & 0/\textbf{6}/\textbf{6} & 6/0/0 \\
\bottomrule
\multicolumn{10}{@{}l@{}}{\emph{$^*$Pre-fix eagerly adopted \code{M2..M7} before \code{M1} finished; the fix defers cutoff adoption until unbuilt imports succeed.}} \\
\end{tabularx}
\end{table}

\begin{table}[htbp]
\centering
\caption{Controlled same-build ablations under the fair backend-audit metric: (A)~3-round interleaved $2\times 2$ factorial of \code{zygote\_all} (CLI switch for Tier~3 header snapshots) $\times$ \code{parproof} on \code{putnam 1x192} (all 12 runs \code{ok=1}, \code{redone=0}); (B)~same-build native leave-one-out on \code{grh\_compact 1x192} (all runs \code{ok=1}, \code{redone=0}).}
\label{tab:app_putnam_2x2}
\scriptsize
\renewcommand{\arraystretch}{0.88}
\setlength{\tabcolsep}{1.7pt}
\begin{tabularx}{\linewidth}{@{}l>{\raggedright\arraybackslash}Xrrrrrr@{}}
\toprule
\textbf{A. Cell} & \textbf{\code{-{}-ablate}} & \textbf{R1 / R2 / R3 (s)} & \textbf{Wall Med. [Range]} & \textbf{Spec} & \textbf{Mod Sum} & \textbf{Core-s Med. [Range]} & \textbf{Extra} \\
\midrule
\code{off\_off} & \code{-zygote\_all,parproof} & 32.3 / 32.6 / 37.1 & \textbf{32.6} [32.3--37.1] & 31.1\,s & 2,576.0\,s & 2,643 [2,642--2,645] & +67 \\
\code{zyg\_only} & \code{-parproof} & 33.1 / 33.1 / 36.0 & 33.1 [33.1--36.0] & 31.7\,s & 2,594.5\,s & \textbf{2,642} [2,619--2,654] & +47 \\
\code{par\_only} & \code{-zygote\_all} & 35.9 / 36.9 / 36.5 & 36.5 [35.9--36.9] & 35.1\,s & 2,656.4\,s & 2,717 [2,712--2,746] & +61 \\
\code{both\_on} & \code{all} & 37.8 / 33.6 / 36.8 & 36.8 [33.6--37.8] & 35.4\,s & 2,662.3\,s & 2,705 [2,692--2,762] & +43 \\
\bottomrule
\end{tabularx}

\vspace{4pt}
\setlength{\tabcolsep}{2.2pt}
\begin{tabularx}{\linewidth}{@{}>{\raggedright\arraybackslash}Xrrrrrrrr@{}}
\toprule
\textbf{B. \code{grh\_compact} Native LOO (\code{1x192})} & \textbf{$n$} & \textbf{Wall Med. [Range] (s)} & \textbf{$\Delta$ / Ratio} & \textbf{Spec (s)} & \textbf{Core-s} & \textbf{Busy} & \textbf{Stubs} & \textbf{RAM (GB)} \\
\midrule
\code{all} (native reference) & 3 & \textbf{352.1} [351.4--353.8] & ref (1.00$\times$) & 348.6 & 17,292 & 47.1 & 649 & 85.1 \\
\code{-numa\_split} (no quiet socket) & 3 & 363.8 [361.1--367.1] & +11.7\,s (1.03$\times$) & 360.2 & 15,093 & 36.9 & 649 & 73.3 \\
\code{-sched\_minstub} (no crit./MinStub) & 3 & 364.0 [359.2--369.8] & +11.9\,s (1.03$\times$) & 360.2 & 15,160 & 38.2 & 773 & 77.7 \\
\code{-native} (official \code{lean} runtime) & 3 & 805.7 [804.5--808.2] & +453.6\,s (2.29$\times$) & 801.4 & 27,351 & 33.2 & 651 & 98.2 \\
\code{-stubs} (no inter-module spec.) & 2 & 954.7 [947.6--961.9] & +602.6\,s (2.71$\times$) & 951.3 & 11,850 & 10.1 & 0 & 50.7 \\
\bottomrule
\end{tabularx}
\end{table}

\begin{table}[htbp]
\centering
\caption{Official Lean ablations (14 individual switches and one all-off configuration on \code{putnam}) ($n\!=\!3$ repeats per row on \code{putnam} \code{1x192}/\code{4x192}; $n\!=\!2$ on \code{grh\_compact} \code{1x192}; \code{-zygote\_all} toggles Tier~3 header snapshots). All runs completed with \code{ok=1/1}.}
\label{tab:app_loo_15}
\scriptsize
\renewcommand{\arraystretch}{0.86}
\setlength{\tabcolsep}{2.0pt}
\begin{tabularx}{\linewidth}{@{}Xrrrrrrrr@{}}
\toprule
\textbf{Ablated Flag} & \textbf{\code{putnam 1x192}} & \textbf{Core-s} & \textbf{Busy} & \textbf{RAM} & \textbf{\code{putnam 4x192}} & \textbf{Core-s} & \textbf{Busy} & \textbf{RAM} \\
 & \textbf{Wall Med. [Range] (s)} & \textbf{(1x)} & \textbf{(1x)} & \textbf{(GB)} & \textbf{Wall Med. [Range] (s)} & \textbf{(4x)} & \textbf{(4x)} & \textbf{(GB)} \\
\midrule
\code{none} (all off, official-Lean DAG) & 72.3 [71.2--72.6] & 4,568 & 64.8 & 136.8 & 56.0 [55.5--56.9] & 4,312 & 78.5 & 142.1 \\
\code{-zygote\_all} (no header snap.) & 62.3 [61.3--66.9] & 4,666 & 74.5 & 153.9 & 45.3 [43.9--45.5] & 5,128 & 110.3 & 145.8 \\
\code{-parproof} (no subgoal fork) & 60.1 [58.9--61.5] & 3,468 & 57.5 & 108.6 & 51.8 [51.4--52.5] & 3,353 & 59.9 & 95.0 \\
\code{-redo\_first} & 63.5 [58.0--63.6] & 3,574 & 57.4 & 112.0 & 44.5 [43.5--44.8] & 4,096 & 93.9 & 98.1 \\
\code{-proofcache} & 62.8 [59.1--63.7] & 3,599 & 57.8 & 115.9 & 47.4 [45.8--47.9] & 4,062 & 86.1 & 98.2 \\
\code{-cutoff} & 59.1 [53.2--61.1] & 3,602 & 61.7 & 110.9 & 44.9 [43.6--44.9] & 4,060 & 91.1 & 95.5 \\
\code{-numa\_split} & 58.3 [55.9--63.3] & 3,638 & 64.0 & 116.8 & 44.5 [43.7--45.0] & 4,099 & 90.7 & 96.1 \\
\code{-critpath} & 58.2 [55.9--58.8] & 3,709 & 64.3 & 116.7 & 44.7 [44.7--45.4] & 4,034 & 90.0 & 91.6 \\
\code{-nice} & 55.8 [52.8--57.7] & 3,676 & 63.6 & 115.8 & 42.8 [42.7--45.4] & 4,074 & 96.1 & 101.3 \\
\code{-ifacebatch} & 55.1 [55.0--56.8] & 3,604 & 65.8 & 108.8 & 43.2 [42.3--43.4] & 4,072 & 91.2 & 96.3 \\
\code{-lane\_room} & 54.5 [53.5--60.1] & 3,620 & 66.2 & 110.6 & 44.5 [43.8--45.7] & 4,078 & 86.6 & 99.4 \\
\code{-stubs} & 54.4 [53.3--59.8] & 3,572 & 66.2 & 113.0 & 44.7 [44.3--48.6] & 4,025 & 86.0 & 97.3 \\
\code{-longest\_first} & 53.5 [52.6--53.9] & 3,648 & 69.2 & 115.5 & 43.9 [43.6--45.9] & 4,067 & 88.7 & 99.6 \\
\code{-minstub} & 53.1 [53.0--58.7] & 3,653 & 68.1 & 112.5 & 45.6 [42.7--46.5] & 4,064 & 91.8 & 98.0 \\
\code{-lanes} & 53.0 [51.4--54.5] & 3,827 & 72.6 & 114.2 & 46.2 [45.7--46.6] & 4,045 & 91.3 & 106.9 \\
\midrule
\multicolumn{9}{@{}l@{}}{\emph{Official-Lean \code{grh\_compact 1x192} ($n\!=\!2$): \code{none} 2,080.5\,s (20.0k cs, 8.7c); \code{-critpath} 1,836.3\,s (38.3k cs, 19.8c); \code{-nice} 1,828.8\,s (38.1k cs, 19.6c).}} \\
\bottomrule
\end{tabularx}
\end{table}

\begin{table}[htbp]
\centering
\caption{Controlled counterbalanced RAM-cache isolation on \code{tauceti 2x192} (33,901 modules, 0 redos across all 4 runs; 192\,GiB default budget vs.\ RAM cache disabled). \emph{MS} denotes makespan-window telemetry; \emph{Full} includes staging.}
\label{tab:app_ram_tauceti}
\scriptsize
\renewcommand{\arraystretch}{0.88}
\setlength{\tabcolsep}{1.6pt}
\begin{tabularx}{\linewidth}{@{}>{\raggedright\arraybackslash}Xrrrrrrrrrrr@{}}
\toprule
\textbf{Run / Mode} & \textbf{Wall} & \textbf{Spec} & \textbf{DW MS} & \textbf{DW Full} & \textbf{\code{du}$\ge$90} & \textbf{Rem.\ \code{lean}\%} & \textbf{\code{files} (s)} & \textbf{\code{keep} (s)} & \textbf{\code{rpc\_q} (s)} & \textbf{Core-s} & \textbf{Peak RAM} \\
 & \textbf{(s)} & \textbf{(s)} & \textbf{(GiB)} & \textbf{(GiB)} & \textbf{MS (\%)} & \textbf{(e2e / job)} & \textbf{mean/p50/p95} & \textbf{mean/p50/p95} & \textbf{mean/p50/p95} & & \textbf{max/mean} \\
\midrule
\code{r1\_ram\_on} & 337.7 & 319.8 & 35.2 & 79.5 & 29.7 & 67.5 / 78.4 & .224/.074/.891 & .123/.092/.356 & .260/.222/.591 & 81,457 & 201.3 / 173.6 \\
\code{r2\_ram\_on} & 326.9 & 307.6 & 35.2 & 79.4 & 30.7 & 65.7 / 76.0 & .173/.042/.780 & .255/.120/.932 & .243/.200/.588 & 81,167 & 205.8 / 188.1 \\
\code{r1\_ram\_off} & 334.5 & 316.5 & 47.5 & 96.2 & 44.9 & 56.8 / 67.7 & .325/.067/1.54 & .208/.158/.663 & .257/.229/.581 & 81,109 & 176.3 / 148.2 \\
\code{r2\_ram\_off} & 337.2 & 318.2 & 49.8 & 98.4 & 48.8 & 49.4 / 54.5 & .729/.127/3.57 & .254/.199/.776 & .207/.091/.697 & 81,059 & 176.5 / 152.7 \\
\midrule
\textbf{Mean \code{ram\_on}} & \textbf{332.3} & \textbf{313.7} & \textbf{35.2} & \textbf{79.4} & \textbf{30.2} & \textbf{66.6 / 77.2} & \textbf{.199/.058/.836} & \textbf{.189/.106/.644} & .252/.211/.590 & 81,312 & 205.8 / 180.8 \\
\textbf{Mean \code{ram\_off}} & 335.9 & 317.4 & 48.6 & 97.3 & 46.9 & 53.1 / 61.1 & .527/.097/2.55 & .231/.178/.720 & .232/.160/.639 & 81,084 & 176.5 / 150.4 \\
\textbf{$\Delta$ (off vs.\ on)} & +3.6\,s & +3.7\,s & \textbf{+38.1\%} & +22.5\% & \textbf{+16.7\,pp} & \textbf{$-$13.5 / $-$16.1\,pp} & \textbf{+165\%} mean & +22.2\% mean & $-$7.9\% mean & $-$0.3\% & $-$30.4\,GB/n \\
\bottomrule
\end{tabularx}
\end{table}

\begin{table}[htbp]
\centering
\caption{Multi-node I/O progression at 175k-module scale (\code{grh\_original 4x192}). Disk-backed storage crosses the NVMe cliff (47 failures, \code{ok=0}); adding RAM-first caching restores \code{ok=1}, and P2P prefetch pruning + GC/GIL fixes slash network traffic 38\% and bring makespan to 1,361.8\,s.}
\label{tab:app_io_grh}
\scriptsize
\renewcommand{\arraystretch}{0.88}
\setlength{\tabcolsep}{1.8pt}
\begin{tabularx}{\linewidth}{@{}>{\raggedright\arraybackslash}Xrrrrrrrrrr@{}}
\toprule
\textbf{Optimization Stage} & \textbf{Wall /} & \textbf{DW MS /} & \textbf{Helper DW} & \textbf{Helper \code{du}$\ge$90} & \textbf{Rem.\ \code{lean}\%} & \textbf{\code{files}/\code{keep}/\code{rpc}} & \textbf{Net RX} & \textbf{Peak RAM} & \textbf{Core-s} & \textbf{ok / Rd /} \\
 & \textbf{Spec (s)} & \textbf{Full (GiB)} & \textbf{MS (GiB/n)} & \textbf{MS (\%)} & \textbf{(e2e / job)} & \textbf{mean (s)} & \textbf{(GB)} & \textbf{max (GB)} & \textbf{(k)} & \textbf{Failed} \\
\midrule
Baseline (no RAM cache) & 2,360.6 / 2,212 & 584.2 / 677.7 & 135.0--135.8 & 35.3--35.6 & 71.0 / 84.9 & .194/.183/.455 & 341.0 & 210.5 & 869.5 & 0 / 18,792 / 47 \\
+ RAM-first cache & 2,044.1 / 1,911 & \textbf{240.1} / 331.1 & \textbf{29.8--39.7} & \textbf{0.9--4.6} & 65.9 / 73.4 & .477/.272/.267 & 344.1 & 295.2 & 770.2 & 1 / 97 / 0 \\
+ P2P pruning \& GC/GIL & \textbf{1,361.8} / 1,256 & 340.3 / 431.0 & 75.8--77.0 & 33.0--33.5 & \textbf{77.5 / 83.6} & .313/\textbf{.120}/\textbf{.160} & \textbf{213.1} & 350.6 & \textbf{751.2} & \textbf{1 / 0 / 0} \\
\bottomrule
\end{tabularx}
\end{table}

\para{Summary of Findings}
(1)~\emph{Soundness (Table~\ref{tab:app_soundness}):} Fault injection caught an eager-cutoff bug on warm \code{1\_wrong\_proof} where downstream \code{M2..M7} were marked \code{cached} before \code{M1} failed; deferring cutoff adoption eliminates all 6 module false accepts while preserving 6/6 cutoff hits on \code{5\_proof\_edit}.
(2)~\emph{Ablations (Tables~\ref{tab:app_putnam_2x2}--\ref{tab:app_loo_15}):} Under \system's native runtime, packed images replace \code{zygote\_all}'s header snapshots (disabled there) and \code{parproof} adds $\sim$2.5--2.8\% CPU (+11--12\% wall time) under full 192-core leaf saturation, whereas under official Lean~4 both levers provide orthogonal CPU and tail gains; on deep \code{grh\_compact}, speculation (\code{-stubs}, 2.71$\times$) and the native runtime (\code{-native}, 2.29$\times$) dominate.
(3)~\emph{RAM cache and distributed I/O (Tables~\ref{tab:app_ram_tauceti}--\ref{tab:app_io_grh}):} Even below the NVMe cliff (\code{tauceti 2x192}), disabling RAM-first caching raises disk writes 38.1\% and slows remote \code{files} staging 2.65$\times$; at 175k modules, RAM-first caching avoids the NVMe collapse cliff (47 failures $\to$ 0) and P2P prefetch pruning cuts network volume 38\%.

\clearpage
\section{Control-Plane Consensus and Live Failover}
\label{app:raft}

Tables~\ref{tab:app_raft_failover}--\ref{tab:app_raft_scale} report the complete control-plane consensus and fault-recovery evaluations. Live failover streams 80 unique Lean~v4.36.0 workspaces (64 passing, 16 intentionally failing) via \code{seele build -{}-json} at concurrency 6 across 3 Managers (\code{m0}, \code{m1}, \code{m2}) and 2 Workers (\code{w0}, \code{w1}).

\begin{table}[htbp]
\centering
\caption{Live mid-stream \code{SIGKILL} fault-recovery breakdown (80 workspaces at concurrency 6, 3 Managers + 2 Workers).}
\label{tab:app_raft_failover}
\scriptsize
\renewcommand{\arraystretch}{0.88}
\setlength{\tabcolsep}{2.0pt}
\begin{tabularx}{\linewidth}{@{}>{\raggedright\arraybackslash}Xrrrrrrl@{}}
\toprule
\textbf{Fault Scenario} & \textbf{Pre-Kill Done} & \textbf{In-Flight} & \textbf{Detect / Elect} & \textbf{Recovery Latency} & \textbf{Lost} & \textbf{Exact Match} & \textbf{State Verification} \\
\midrule
Baseline (no fault) & --- & 6 & --- & 19.80\,s total (1.475\,s/ws) & 0 & 80/80 (100\%) & 64 built, 16 failed, 0 infra err \\
\code{SIGKILL} Leader (\code{m0}, term 1$\to$2) & 22 & 6 & 8.142\,s (\code{m2}) & \textbf{13.627\,s} (1st verdict) & \textbf{0} & \textbf{80/80 (100\%)} & 18/18 pre-kill cached; 88 SQLite rows \\
\code{SIGKILL} Worker (\code{w0}, process group) & 15 & 6 (3 on \code{w0}) & \textbf{0.017\,s} (WS) & \textbf{0.819} / 1.055 / \textbf{1.191\,s}$^\dagger$ & \textbf{0} & \textbf{80/80 (100\%)} & All 6 in-flight recovered on \code{w1}; 0 err \\
\bottomrule
\multicolumn{8}{@{}l@{}}{\emph{$^\dagger$Per-workspace recovery latencies for all 6 in-flight clients after \code{w0} \code{SIGKILL}: 0.819, 1.045, 1.051, 1.055, 1.136, and 1.191\,s.}} \\
\end{tabularx}
\end{table}

\begin{table}[htbp]
\centering
\caption{1,000,000-verdict Raft consensus microbenchmark (A) and per-checkpoint snapshot telemetry (B) (3 Managers + 4th cold joiner \code{m3}; window 200k, burst 2k).}
\label{tab:app_raft_scale}
\scriptsize
\renewcommand{\arraystretch}{0.88}
\begin{minipage}[t]{0.52\linewidth}\vspace{0pt}
\setlength{\tabcolsep}{2.2pt}
\begin{tabularx}{\linewidth}{@{}Xl@{}}
\toprule
\textbf{A. 1M-Verdict Raft \& Joiner Metric} & \textbf{Measured Value} \\
\midrule
Verdicts committed / wall time & 1,000,000 in 53.452\,s (\textbf{18,708.5/s}) \\
Raft log entries / commit index & 501 entries / index 505 (52.72\,MiB log) \\
Leader CPU / peak RSS & \textbf{0.535 cores} (28.62 CPU-s) / 808.17\,MiB \\
Final snapshot (index 439) & 269.11\,MiB written in \textbf{1.85\,s} \\
4th-Manager (\code{m3}) catch-up & \textbf{7.984\,s} (1M mods, 4.33 CPU-s, 539.9\,MiB) \\
\bottomrule
\end{tabularx}
\end{minipage}\hfill
\begin{minipage}[t]{0.46\linewidth}\vspace{0pt}
\setlength{\tabcolsep}{2.2pt}
\begin{tabularx}{\linewidth}{@{}Xrrr@{}}
\toprule
\textbf{B. Leader Snapshot \#} & \textbf{Raft Index} & \textbf{Size (MiB)} & \textbf{Write (s)} \\
\midrule
Snapshot 1 & 89 & 52.09 & 0.78 \\
Snapshot 2 & 179 & 107.91 & 0.22 \\
Snapshot 3 & 268 & 162.97 & 0.49 \\
Snapshot 4 & 349 & 213.42 & 0.97 \\
Snapshot 5 (joiner base) & 439 & \textbf{269.11} & \textbf{1.85} \\
\bottomrule
\end{tabularx}
\end{minipage}
\end{table}

\para{Summary of Findings}
Group-committed Raft sustains 18,708.5 verdicts/s on 0.535 Leader cores with 7.98\,s cold-joiner catch-up over 1M verdicts, while live \code{SIGKILL} of either the Leader or an active Worker recovers 80/80 exact verdicts with 0 lost results (17\,ms worker detection, 0.82--1.19\,s full in-flight recovery).

\clearpage
\section{Full \texorpdfstring{1\,Hz}{1 Hz} Resource Telemetry Curves and Kernel Pressure Profiles}
\label{app:telemetry}

To surface every profiled hardware and kernel signal beyond the headline summaries in Sections~\ref{sec:results}--\ref{sec:analysis}, Figures~\ref{fig:app_tel_core1}--\ref{fig:app_tel_ext} plot 1\,Hz cluster-aggregated time-series curves from Linux \file{/proc} counters (\file{/proc/stat}, \file{/proc/meminfo}, \file{/proc/diskstats}, \file{/proc/net/dev}, and \file{/proc/pressure}) strictly over each run's makespan window $[t_{\mathrm{start}}, t_{\mathrm{end}}]$ across four resource dimensions: active CPU cores, used RAM (GB), storage I/O (disk read+write MB/s), and inter-node network RX (MB/s). Every figure row compares \system{} (solid lines) directly against the node-local \code{lake 1x192} baseline (dashed) across all five core Lean~v4.36.0 benchmarks (\code{putnam}, \code{grh\_compact}, \code{mathlib}, \code{tauceti}, \code{grh\_original}) and all three unmodified upstream repositories (\code{PhysLean}, \code{Aesop}, \code{Batteries}). Table~\ref{tab:app_tel_full} compiles all remaining profiled counters---NUMA socket balance, dirty-page peaks, local \file{/tmp} scratch footprint, disk saturation (\code{du}$\ge$90\%), network ceiling utilization, and Linux Pressure Stall Information (PSI)---across all 43 profiled runs, including RAM-cache isolation and NVMe-cliff runs.

\input{figures/fig_app_tel_core1}

\clearpage
\input{figures/fig_app_tel_core2}
\input{figures/fig_app_tel_ext}

\clearpage
\begin{table}[htbp]
\centering
\caption{Complete 1\,Hz cluster-aggregated hardware telemetry, NUMA socket balance, dirty-page/scratch footprint, I/O saturation, and Linux PSI (\code{cpu}/\code{io}/\code{mem} p95\%) across all 43 profiled runs (strictly over makespan $[t_{\mathrm{start}}, t_{\mathrm{end}}]$). RAM, \file{/tmp}, Disk Write (DW), and Net RX are summed across participating nodes; \emph{Sock 0/1} reports mean active cores per 96-CPU socket on single-node runs.}
\label{tab:app_tel_full}
\scriptsize
\renewcommand{\arraystretch}{0.69}
\setlength{\tabcolsep}{2.1pt}
\begin{tabularx}{\linewidth}{@{}>{\raggedright\arraybackslash}Xlrrrrrrrrrrr@{}}
\toprule
\textbf{Workload / Mode} & \textbf{Topo.} & \textbf{Wall} & \textbf{CPU} & \textbf{Sock} & \textbf{RAM / Dty} & \textbf{\file{/tmp}} & \textbf{DW} & \textbf{DW Pk} & \textbf{\code{du}$\ge$90} & \textbf{Net RX / Pk} & \textbf{Net u.} & \textbf{PSI p95 (\%)} \\
 & & \textbf{(s)} & \textbf{avg/pk} & \textbf{0 / 1} & \textbf{pk (GB)} & \textbf{(GB)} & \textbf{(GiB)} & \textbf{(MB/s)} & \textbf{(\%)} & \textbf{(GB / MB/s)} & \textbf{p95\%} & \textbf{c / io / m} \\
\midrule
\multicolumn{13}{@{}l@{}}{\emph{\code{putnam} (671 modules, wide)}} \\
\code{lake} & \code{1x192} & 233.7 & 152.2/192 & 75.8/76.4 & 58.6/2.1 & 19.5 & 7.0 & 258 & 10.6 & 0.0/0 & 0.0 & 9.4/2.5/0 \\
\system & \code{1x192} & 33.1 & 81.0/190 & 41.8/39.1 & 115.1/1.1 & 23.9 & 0.19 & 126 & 2.9 & 0.0/0 & 0.0 & 34.5/0.1/0 \\
\system & \code{2x96} & 38.6 & 65.1/191 & --- & 137.5/1.9 & 47.6 & 0.21 & 128 & 1.2 & 0.33/34 & 2.3 & 56.3/0.4/0 \\
\system & \code{4x48} & 34.2 & 65.6/190 & --- & 184.7/2.5 & 93.2 & 0.24 & 73 & 0.0 & 1.1/162 & 5.7 & 62.5/1.4/0 \\
\system & \code{2x192} & 29.3 & 88.8/379 & --- & 193.4/0.9 & 46.5 & 0.16 & 86 & 0.0 & 0.0/4 & 0.0 & 39.8/0.1/0 \\
\midrule
\multicolumn{13}{@{}l@{}}{\emph{\code{grh\_compact} (794 modules, deep 51--55 serial chain)}} \\
\code{lake} & \code{1x192} & 2,086.6 & 9.7/50 & 4.9/4.7 & 50.6/1.2 & 22.9 & 10.4 & 235 & 0.1 & 0.0/0 & 0.0 & 1.0/0.1/0 \\
\system (\code{all}) & \code{1x192} & 351.0 & 49.7/126 & \textbf{43.5/6.2} & 86.1/0.9 & 26.9 & 4.1 & 194 & 0.0 & 0.0/0 & 0.0 & 23.3/0.1/0 \\
\system (\code{-numa}) & \code{1x192} & 362.1 & 41.2/140 & 20.7/20.5 & 73.0/0.9 & 26.9 & 4.1 & 183 & 0.0 & 0.0/0 & 0.0 & 0.5/0.1/0 \\
\system & \code{2x96} & 351.0 & 48.6/129 & --- & 111.5/1.3 & 52.1 & 6.5 & 245 & 0.6 & 0.50/17 & 0.5 & 35.0/0.8/0 \\
\system & \code{2x192} & 351.4 & 45.8/126 & --- & 108.0/0.8 & 49.3 & 4.0 & 262 & 0.3 & 0.50/17 & 0.5 & 15.4/0.2/0 \\
\system & \code{4x192} & 346.3 & 38.9/139 & --- & 149.4/1.3 & 95.6 & 5.3 & 188 & 0.1 & 1.8/43 & 1.6 & 1.0/0.4/0 \\
\midrule
\multicolumn{13}{@{}l@{}}{\emph{\code{mathlib} (8,713 modules, module system)}} \\
\code{lake} & \code{1x192} & 540.7 & 80.5/169 & 39.5/40.8 & 61.3/1.1 & 36.2 & 13.2 & 213 & 0.0 & 0.0/0 & 0.0 & 0.7/0.2/0 \\
\system & \code{1x96} & 239.2 & 62.8/94 & --- & 51.2/2.7 & 21.0 & 12.1 & 260 & 21.2 & 0.0/0 & 0.0 & 36.1/0.6/0 \\
\system & \code{1x192} & 183.9 & 78.5/183 & 41.4/37.0 & 72.1/1.9 & 14.6 & 6.2 & 259 & 6.5 & 0.0/0 & 0.0 & 7.0/0.5/0 \\
\system & \code{2x96} & 171.1 & 75.8/173 & --- & 81.8/5.7 & 35.4 & 17.4 & 392 & 23.8 & 6.2/534 & 3.5 & 12.4/3.0/0 \\
\system & \code{4x48} & 170.4 & 70.3/166 & --- & 132.2/9.1 & 61.1 & 27.0 & 600 & 14.3 & 16.1/282 & 5.0 & 13.2/3.4/0 \\
\system & \code{2x192} & 165.7 & 76.4/192 & --- & 103.5/4.2 & 28.8 & 11.3 & 414 & 9.6 & 6.2/590 & 3.4 & 0.9/1.2/0 \\
\midrule
\multicolumn{13}{@{}l@{}}{\emph{\code{tauceti} (33,901 modules, module system) \& RAM-cache isolation (Round 2)}} \\
\code{lake} & \code{1x192} & 3,970.7 & 165.3/191 & 81.9/83.3 & 89.7/1.3 & 102.0 & 87.5 & 240 & 0.1 & 0.0/0 & 0.0 & 7.2/0.1/0 \\
\system & \code{1x96} & 868.7 & 89.3/96 & --- & 123.7/2.3 & 62.9 & 40.4 & 260 & 9.9 & 0.0/0 & 0.0 & 43.2/0.4/0 \\
\system & \code{1x192} & 525.2 & 163.0/190 & 84.2/78.8 & 249.0/1.9 & 43.5 & 21.2 & 256 & 8.0 & 0.0/0 & 0.0 & 34.2/1.4/0 \\
\system & \code{2x96} & 488.9 & 165.4/191 & --- & 223.2/6.4 & 103.2 & 57.2 & 486 & 25.6 & 16.7/142 & 3.5 & 47.4/6.5/0 \\
\system & \code{4x48} & 418.6 & 158.2/191 & --- & 245.7/11.0 & 178.1 & 86.5 & 674 & 21.6 & 45.5/259 & 6.2 & 65.6/18.6/0 \\
\system & \code{2x192} & 336.1 & 243.1/379 & --- & 321.9/6.3 & 80.5 & 35.0 & 412 & 30.4 & 14.9/176 & 6.1 & 33.8/1.0/0 \\
\system (\code{ram\_on}) & \code{2x192} & 326.9 & 247.2/379 & --- & 303.8/\textbf{6.0} & 80.8 & \textbf{35.2} & 384 & 30.7 & 15.2/195 & 6.1 & 38.3/\textbf{1.0}/0 \\
\system (\code{ram\_off}) & \code{2x192} & 337.2 & 239.5/380 & --- & 296.5/17.3 & 101.3 & 49.8 & 468 & 49.0 & 15.1/188 & 4.8 & 42.1/33.1/0 \\
\system & \code{4x192} & 300.5 & 245.8/722 & --- & 446.7/20.9 & 151.9 & 60.6 & 644 & 37.7 & 40.6/846 & 19.7 & 29.4/3.5/0 \\
\midrule
\multicolumn{13}{@{}l@{}}{\emph{\code{grh\_original} (175,188 modules, classic) \& 4-node NVMe-cliff progression}} \\
\code{lake}$^\dagger$ & \code{1x192} & 78,600.8 & 186.5/192 & 93.3/93.2 & 96.8/2.0 & 1,967.1 & 1,836.5 & 267 & 0.5 & 0.0/0 & 0.0 & 3.4/0.1/0.9 \\
\system$^\dagger$ & \code{1x192} & 4,173.9 & 168.1/192 & 77.8/90.3 & 359.7/2.4 & 202.7 & 184.6 & 263 & 11.7 & 0.0/0 & 0.0 & 45.8/1.5/19 \\
\system & \code{2x96} & 3,919.0 & 183.0/192 & --- & 490.3/11.3 & 275.6 & 231.7 & 443 & 3.9 & 71.6/787 & 2.9 & 51.0/0.5/0 \\
\system & \code{4x48} & 3,488.2 & 179.7/191 & --- & 626.7/8.1 & 403.8 & 310.8 & 648 & 2.7 & 172.0/946 & 5.5 & 59.5/1.1/0 \\
\system & \code{2x192} & 2,253.9 & 327.9/383 & --- & 649.8/10.1 & 284.0 & 237.2 & 500 & 22.9 & 86.0/1,268 & 5.1 & 45.6/0.6/0 \\
Pre-RAM & \code{4x192} & 2,359.8 & 367.9/761 & --- & 554.2/39.1 & 692.6 & 584.2 & 804 & 39.7 & 341.4/1,362 & 14.9 & 35.5/36.5/0 \\
+RAM & \code{4x192} & 2,043.1 & 376.4/762 & --- & 990.6/32.5 & 331.4 & \textbf{240.1} & 647 & \textbf{11.7} & 343.8/3,286 & 16.8 & 36.4/39.1/0 \\
\system & \code{4x192} & \textbf{1,361.3} & \textbf{550.5}/765 & --- & 1,051.0/25.8 & 438.9 & 340.3 & 776 & 39.5 & \textbf{212.8}/2,691 & 13.1 & 43.7/\textbf{4.9}/0 \\
\midrule
\multicolumn{13}{@{}l@{}}{\emph{Unmodified upstream repositories (\code{PhysLean}, \code{Aesop}, \code{Batteries})}} \\
\code{PhysLean} \code{lake} & \code{1x192} & 130.3 & 22.6/88 & 11.0/11.5 & 50.9/1.2 & 27.7 & 2.6 & 244 & 8.3 & 0.0/0 & 0.0 & 0.7/24.8/0 \\
\code{PhysLean} \system & \code{1x192} & 63.6 & 23.2/129 & \textbf{18.1/5.0} & 41.2/0.5 & 23.4 & 0.65 & 161 & 1.5 & 0.0/0 & 0.0 & 0.7/0.6/0 \\
\code{PhysLean} \system & \code{2x192} & 62.1 & 22.6/129 & --- & 66.2/0.8 & 46.7 & 1.0 & 185 & 0.8 & 0.48/37 & 1.4 & 0.7/0.7/0 \\
\code{Aesop} \code{lake} & \code{1x192} & 12.1 & 4.2/8 & 2.4/1.7 & 24.6/0.1 & 3.5 & 0.08 & 83 & 0.0 & 0.0/0 & 0.0 & 1.0/0.0/0 \\
\code{Aesop} \system & \code{1x192} & 9.1 & 4.3/10 & 0.2/4.2 & 26.1/0.1 & 7.0 & 0.09 & 90 & 0.0 & 0.0/0 & 0.0 & 1.7/36.4/0 \\
\code{Aesop} \system & \code{2x192} & 9.3 & 4.6/11 & --- & 52.2/0.1 & 13.9 & 0.07 & 74 & 0.0 & 0.0/0 & 0.0 & 1.1/40.4/0 \\
\code{Batteries} \code{lake} & \code{1x192} & 6.8 & 14.9/49 & 7.7/7.2 & 26.4/0.4 & 3.7 & 0.08 & 86 & 0.0 & 0.0/0 & 0.0 & 0.6/3.1/0 \\
\code{Batteries} \system & \code{1x192} & 10.3 & 8.4/49 & 4.6/3.8 & 28.1/0.1 & 4.2 & 0.16 & 131 & 8.3 & 0.0/0 & 0.0 & 0.8/1.9/0 \\
\code{Batteries} \system & \code{2x192} & 10.6 & 8.5/36 & --- & 58.2/0.1 & 8.2 & 0.27 & 248 & 8.3 & 0.0/0 & 0.0 & 0.9/1.0/0 \\
\bottomrule
\multicolumn{13}{@{}p{\linewidth}@{}}{\emph{$^\dagger$\code{swap\_used} = 0.0\,GB across all 43 runs; \code{disk\_read} = 0.0\,GiB on 41/43 runs except single-node \code{grh\_original} (\code{lake 1x192}: 4.0\,GiB read, 0.9\% memory PSI; \system{} \code{1x192}: 6.1\,GiB read, 19.4\% memory PSI, dropping to 0.0\,GiB and 0.0\% PSI on all 2--4 node topologies); node-local NVMe keeps \code{iowait} p95 $\le 0.3\%$ and shared-NFS payload transfer near zero.}} \\
\end{tabularx}
\vspace{-4pt}
\end{table}

\para{Summary of Profiled Telemetry}
(1)~\emph{CPU and NUMA (Figures~\ref{fig:app_tel_core1}--\ref{fig:app_tel_ext}, Table~\ref{tab:app_tel_full}):} \system{} compresses \code{putnam}, \code{tauceti}, and \code{grh\_original} plateaus into short high-utilization bursts while lifting deep \code{grh\_compact} active cores 5.1$\times$ and reserving Socket~0 for critical stubs and recovery.
(2)~\emph{Memory and scratch:} Swap stays 0.0\,GB across all 43 runs; on \code{grh\_original}, \system{} cuts disk writes 5.4--9.9$\times$ vs.\ \code{lake} with zero disk reads and zero memory PSI across all 2--4 node topologies.
(3)~\emph{Storage I/O and network:} RAM-first caching suppresses dirty-page spikes and I/O PSI below the NVMe collapse cliff, while inter-node P2P remains well below 10\,Gbps (p95 $\le$19.7\%) after prefetch pruning cuts \code{grh\_original} RX 38\%.

\end{document}